\documentclass[sts,preprint]{imsart}
\RequirePackage{imsart}

\RequirePackage{amsthm,amsmath,amsfonts,amssymb}
\RequirePackage[authoryear]{natbib}
\RequirePackage{graphicx,algorithm,algpseudocode,booktabs,array,tabularx,multirow,comment,enumitem}
\RequirePackage[table]{xcolor}
\RequirePackage[colorlinks,citecolor=blue,urlcolor=blue]{hyperref}

\definecolor{epssband}{gray}{0.93}

\startlocaldefs
\endlocaldefs

\theoremstyle{plain}
\newtheorem{theorem}{Theorem}

\newtheorem{result}{Result}

\theoremstyle{definition}
\newtheorem{assumptions}{Assumptions}
\newtheorem{remark}{Remark}

\begin{document}

\begin{frontmatter}
\pdfsubject{Bayesian inference and effective prior sample size}

\title{Measuring Prior Impact Through Effective Sample Size}
\runtitle{Measuring Prior Impact}

\begin{aug}
\author[A]{\fnms{Soham}~\snm{Das}\thanksref{umich,equal}%
\orcid{0009-0007-9267-6399}}
\author[A]{\fnms{Fangzhou}~\snm{Cao}\thanksref{umich,equal}%
\orcid{0009-0001-0985-8017}}
\author[A]{\fnms{Yang}~\snm{Chen}\thanksref{umich}%
\orcid{0000-0002-9516-8134}}

\thankstext[1]{umich}{University of Michigan}
\thankstext[*]{equal}{These authors contributed equally to this work
and share first authorship.}
\end{aug}

\begin{abstract}
    In Bayesian modeling, justifying the prior specification for a model parameter can be challenging, especially when the prior significantly affects the posterior. The situation is worse when a prior-likelihood conflict is present. Hence, identifying an appropriate prior distribution is fundamental to posterior inference. Quantifying prior impacts using the Effective Sample Size (ESS) is one established way to assess the influence of priors on inference. Existing approaches can be classified into methods based on information criteria, moment matching, or posterior matching, and we provide a systematic summary of these methods. We discuss existing methods, their objectives and limitations, and compare their performance, focusing on the small-sample, non-asymptotic regime where the prior makes a non-trivial contribution to inference. We also introduce a new ESS estimation method focusing on the credible region of the posterior distribution. The computational cost is on par with other similarly capable methods, but it can run faster for non-conjugate and complex models. We provide numerical comparisons of existing methods and the new approach with a collection of commonly used Bayesian models. Finally, we describe a Python module that practitioners can use to implement all prior ESS methods mentioned and surveyed in this paper.
\end{abstract}
\begin{keyword}
\kwd{Effective prior sample size}
\kwd{prior impact}
\kwd{prior--data conflict}
\kwd{credible interval}
\kwd{predictive sampling}
\kwd{Bayesian inference}
\end{keyword}
\end{frontmatter}

\section{Introduction}\label{sec:introduction}

Bayesian inference combines prior information about unknown model parameters with observed data to obtain a posterior distribution, which serves as the primary basis for statistical inference. A prior can be used to specify findings from previous studies, enforce conjugacy for algebraic formulation, or provide regularization or parameter constraints when the data contain limited information about the parameters \citep{garthwaite2005eliciting,gelman2017prior}. The impact of specifying a prior on a model parameter depends on the sampling model and the empirical information gathered from the observed sample. Although the prior influence may diminish with larger sample sizes, it may still have a substantial impact when the data provide little information about the parameter of interest through the model. To understand this, three aspects of prior impact are described in the literature: prior sensitivity, prior-likelihood conflict, and prior effect through sample size.

If the posterior distribution is sensitive to the prior specification, the posterior inference draws more contribution from the prior than from the empirical contribution from available data. When the assigned prior is ad hoc, we need to check for prior sensitivity. Early works on Bayesian robustness examined how posterior conclusions differ under changes or perturbations to specifications of a chosen prior \citep{berger1990robust,weiss1996sensitivity}. Subsequent developments extend sensitivity analysis to hierarchical models \citep{roos2015sensitivity}, introduce comparisons based on the geometry of probability distributions \citep{kurtek2015sensitivity} and sensitivity diagnostics based on power-scaling the prior and likelihood \citep{kallioinen2024sensitivity}. When the prior concentrates on parameter values that are poorly supported by the observed data, we call this a prior-likelihood conflict \citep{evans2006}. If such conflict is present, a strongly informative prior can pull posterior estimates away from the data likelihood. The existence of prior-likelihood conflict dilutes posterior information, adversely affecting posterior inference. Prior-likelihood conflict diagnostics can address compatibility with the observed data through prior-predictive checks \citep{evans2006}, prior-to-posterior divergences \citep{nott2020conflict} or expansions of the prior family \citep{nott2021expansions}. \citet{evans2010invariant} develop transformation-invariant $P$-values for model checking, including applications to prior--data conflict assessment. An informative prior that aligns with the empirical likelihood can improve estimation quality, but we do not want the prior to be the dominant source of information for posterior inference. Assessing prior influence requires distinguishing contributions from the prior likelihood and the data likelihood.

Prior effect concerns the contribution of prior information to the posterior distribution. \citet{kerman2011neutral} examines neutrality through posterior tail probabilities relative to the maximum likelihood estimate, while \citet{muller2012prior} develops measures of relative prior informativeness that account for interactions between prior and likelihood information. Other approaches compare posterior distributions obtained under different priors, including methods based on Wasserstein distance \citep{ley2017distances,ghaderinezhad2019stein,ghaderinezhad2022}. Such comparisons measure the prior effect relative to a specified alternative prior. The magnitude of the prior effect depends on both the baseline and the observed data used for posterior inference. Jeffreys priors and other objective priors offer possible baseline standards \citep{bernardo1979reference}, although their construction depends on the sampling model and inferential purpose \citep{kass1996selection,consonni2018objective,kerman2011neutral}.

One way to describe prior contribution is through an effective prior sample size (EPSS), which expresses prior information in equivalent units of observations. A related interpretation arises in prior assignment, where a practitioner expresses the existing knowledge through an equivalent hypothetical sample \citep{garthwaite2005eliciting}. In exponential-family models with conjugate priors, such as the normal-normal, beta-binomial, and gamma-Poisson models,  we get sample-size interpretations from the posterior likelihood. Defining the EPSS of a prior requires a criterion for matching information in the prior to a baseline. \citet{clarke1996implications} uses Kullback-Leibler divergence to match a target prior to a posterior obtained by updating a reference prior with hypothetical observations from the model likelihood. \citet{morita2008determining} propose a local curvature-based definition, with subsequent applications to prior sensitivity analysis \citep{morita2010} and extensions to conditionally independent hierarchical models \citep{morita2012}. \citet{neuenschwander2020predictively} introduce a local-information-ratio approach, under which the expected posterior effective sample size equals the EPSS plus the number of observations at hand.

Assessing prior effect becomes more difficult when a model contains multiple parameters connected through the model likelihood. In a hierarchical model, the observed sample provides different amounts of information to the parameters at multiple levels. So a large total sample size does not necessarily mean every parameter is well informed through the observed likelihood. Earlier work examines how information varies across hierarchical levels \citep{goel1983information} and quantifies learning of model parameters by measuring changes in posterior precision via Kullback-Leibler divergence \citep{xie2006learning}. In practice, expert knowledge may be available for some parameters, while the practitioner must specify ad hoc priors for the others, as in the astronomical calibration application of \citet{das2026calibration}. Even conjugate priors that are intended to be non-informative, such as an inverse-gamma prior, can shrink the posterior distributions toward the boundary or the middle of the parameter space, exerting more influence than intended \citep{kerman2011neutral}. In such situations, prior specification becomes more influential to posterior inference. Prior choices can also affect posterior computation. For methods such as Hamiltonian Monte Carlo (HMC), weakly constrained parameters and strong dependence can make posterior exploration difficult \citep{betancourt2013hierarchical}. 

Despite these developments, choosing an appropriate measure of prior influence remains difficult. Many of the earlier works rely on asymptotic behavior of the proposed measures, while assuming normality for large samples. In contrast, prior influence is most complicated in small sample settings, where prior sensitivity, prior-likelihood conflict and prior contribution affect posterior inference simultaneously due to limited information from the observed likelihood. In some situations, we may not readily identify which prior setting is more informative for posterior inference. A signed EPSS estimate can be directly used to identify the correctly informative prior. \citet{reimherr2021prior} develop a framework that compares posterior uncertainty measures between two competing priors to estimate the prior effect for a given number of observations. \citet{jones2022} condition on the observed dataset and compare posterior distributions using Wasserstein distance. In post-data measures with posterior-to-posterior comparison, EPSS can be sensitive to prior-likelihood conflict, capturing the combined effect of prior influence on the posterior. Moreover, a posterior-matching principle appears in \citet{lin2007information}, who use relative entropy to transfer information between models through an additional hypothetical dataset.

This article reviews and compares selected methods for estimating EPSS in finite samples, where asymptotics do not apply. We begin with conjugate models to motivate the sample-size interpretation and then examine the assumptions, computational requirements, and practical limitations of more general methods. We adapt existing approaches for a finite-sample setting. These adaptations include truncating the posterior distributions to their credible intervals to address tail dependence, and sampling from the observed values or the posterior predictive distribution when the true parametric values are unknown. We support these changes through comparative simulation studies. Throughout this article, we assume we are given an observed sample of fixed size.

Given that Bayesian inference focuses on uncertainty estimates rather than purely on moment estimates, we propose a coverage-based posterior matching method that uses posterior-to-posterior comparison to match the coverage probabilities of posterior credible intervals. It estimates prior impact via a signed sample-size equivalence between the observed data and a baseline. The comparison is antisymmetric: interchanging the two priors only reverses the sign, so either baseline yields the same magnitude with the opposite direction. Through numerical examples, we examine how these different definitions affect the assessment of prior influence. %
This method can be sensitive to prior--likelihood conflict when present. It quantifies both the magnitude and direction of the difference in prior contributions to posterior inference, expressed in equivalent units of observations. We consider both joint and marginal posterior targets and examine how their parameterizations affect EPSS.

\section{Motivation and Setup}\label{sec:motivation}

The interpretation of prior information in terms of an equivalent sample size is motivated by classical conjugate Bayesian models. Suppose we have an observed sample of size $N$,
\[\mathcal{X}_N=\{x_1,\cdots,x_N\}.\]
Conditional on $\theta$, the random observations $X_1,\cdots,X_N$ are assumed to be independent, with the common sampling density $f(x\mid\theta)$. Here, $\theta$ is our parameter of interest and belongs to an open set $\Omega\subseteq\mathbb{R}^d$. If we assign a prior $\pi(\theta)$ on the parameter $\theta$, then Bayes' formula gives the posterior distribution $q_\pi(\theta\mid\mathcal{X}_N)$,
\begin{equation}\label{eqn:informative_posterior}
    q_\pi(\theta\mid\mathcal{X}_N)\propto f_N(\mathcal{X}_N\mid\theta)\pi(\theta)=\prod_{i=1}^Nf({x}_i\mid\theta)\pi(\theta).
\end{equation}
The distribution $q_\pi$ is used for posterior inference on parameter $\theta$. To measure the effect of $\pi$ on posterior inference, we assess its information contribution relative to another prior $\pi_b$, defined on the same parameter space $\Omega$. In many exponential-family models, conjugate prior hyperparameters admit a sample size interpretation. Examples include Gaussian-mean model, Poisson-gamma model, etc. We refer to the priors $\pi$ and $\pi_b$ as `target' and `baseline' respectively. Initially, we assume the baseline prior to be less informative than the target prior.

Throughout this article, uppercase letters denote random variables and lowercase letters denote their realized values. We assume that an observed sample, represented by $\mathcal{X}_N=\{x_1,\ldots,x_N\}$, is available throughout our analysis, although not all methods require observed data to estimate the EPSS. We denote additional hypothetical observations by $Y_j,\,j\ge1$, and write $\mathbf{Y}^{(m)}$ for the first $m$ hypothetical observations. Whenever applicable, $m=0$ corresponds to no hypothetical observation, i.e., $\mathbf{Y}^{(0)}=\varnothing$. With conditioning on zero observation the posterior distributions reduce to the priors, $q_\pi(\cdot\mid\mathbf{Y}^{(0)})=\pi(\cdot)$ and $q_b(\cdot\mid\mathbf{Y}^{(0)})=\pi_b(\cdot)$.

\subsection{Effective Sample Size in Parametric Examples}\label{sec:motivation-conjugate}

We begin with a conjugate Gaussian-mean model, where the observations are modeled to independently follow a Gaussian distribution with known variance $\sigma^2$, $X_i\sim\mathcal{N}(\mu,\sigma^2)$. We assign an informative target prior $\pi$ on the mean parameter $\mu$, where $\mu\sim\mathcal{N}(\mu_0,\tau_0^2\sigma^2)$. The posterior distribution corresponding to the target prior conditioned on the observed sample $\mathcal{X}_N$ will be
\begin{equation}\label{eqn:gaussian_mean_inf}
    q_\pi(\mu\mid\mathcal{X}_N)
    =\mathcal{N}\!\left(\frac{N\overline x_N+\tau_0^{-2}\mu_0}{N+\tau_0^{-2}},\frac{\sigma^2}{N+\tau_0^{-2}}\right).
\end{equation}
If we choose the baseline $\pi_b$ to be non-informative such that $\pi_b(\mu)\propto1$, then we get the baseline posterior distribution
\begin{equation}\label{eqn:gaussian_mean_noninf}
    q_b(\mu\mid\mathcal{X}_N) =\mathcal{N}\left(\overline{x}_N,\frac{\sigma^2}{N}\right).
\end{equation}
Since $\tau_0^{-2}>0$, the target posterior distribution $q_\pi$ has smaller variance than the baseline posterior distribution $q_b$. If we update $q_b$ in \eqref{eqn:gaussian_mean_noninf} with $m_0$ additional hypothetical observations equal to the target prior mean $\mu_0$, then for the augmented sample $\{x_1,\ldots,x_N, \mu_0,\ldots,\mu_0\}$, we get
\begin{equation}\label{eqn:gaussian_mean_augmented}
q_b(\mu\mid\mathcal{X}_N\cup\mathbf{Y}^{(m_0)})=\mathcal{N}\!\left(\frac{N\overline{x}_N+m_0\mu_0}{N+m_0},\frac{\sigma^2}{N+m_0}\right).
\end{equation}
If $m_0=\tau_0^{-2}$ is an integer, the baseline posterior distribution in \eqref{eqn:gaussian_mean_augmented} coincides with the target posterior distribution in \eqref{eqn:gaussian_mean_inf}. Thus we interpret the relative information contribution of the informative target prior $\pi$ against the noninformative baseline $\pi_b(\mu)$ to be equivalent to $m_0=\tau_0^{-2}$ additional hypothetical observations. In this sense,
\begin{equation}\label{eqn:gaussian_m0}
    m_0=\tau_0^{-2}
\end{equation}
is termed the equivalent sample size of the target prior $\pi$ against the baseline $\pi_b$.

A similar parametric structure appears in the Poisson-gamma model. For a given set of observed values $\{x_i:1\le i\le N\}$, we assume each observation $X_i$ to be conditionally independent and identically distributed as Poisson$(\lambda)$. In the shape-rate parametrization, an informative target prior $\pi(\lambda)=\mathrm{Gamma}(\alpha_0,\beta_0)$,  yields the posterior distribution
\begin{align}\label{eqn:poisson_gamma_inf}
q_\pi(\lambda\mid\mathcal{X}_N)
&=\mathrm{Gamma}\!\left(\alpha_0+\sum_{i=1}^N x_i,\,\beta_0+N\right).
\end{align}
Therefore, relative to the baseline Jeffreys' prior $\pi_b(\lambda)\propto\lambda^{-1/2}$, the target prior $\pi(\lambda)$ contributes information that is equivalent to $m_0=\beta_0$ observations $\mathbf{y}^{(m_0)}$ provided $\sum_{j=1}^{m_0}y_j=\alpha_0-\frac{1}{2}$. Hence, the effective sample size for the target prior $\pi$ against the baseline $\pi_b$ is considered to be
\begin{equation*}\label{eqn:poisson_m0}
    m_0=\beta_0.
\end{equation*}
Additionally, if the baseline prior is chosen to be informative, i.e., if $\pi_b(\lambda)=\mathrm{Gamma}(\alpha_0,\beta_1)$ where $\beta_0>\beta_1>0$, then only the additional contribution by the target beyond the baseline constitutes the effective sample size,
\begin{equation*}
    m_0=\beta_0-\beta_1,
\end{equation*}

We refer to the effective prior sample size in parametric examples as the nominal EPSS which can be expressed as the hyperparameter difference of the two priors. For a fixed sampling model, the nominal EPSS $m_0$ depends on the target and the baseline prior pair jointly. It is important to note that according to this definition, $m_0$ need not be an integer, based on the respective choice of prior hyperparameter values.

For exponential-family models and conjugate priors, we can derive a generic expression for the nominal EPSS value. Let $\mathcal{X}_N=\{x_1,\ldots,x_N\}$ be the observed sample, where each random observation $X_i$ follows
\[f(x\mid\eta)=h(x)\exp\{\eta^\top T(x)-A(\eta)\},
\qquad \eta\in\Omega\subseteq\mathbb R^d,\]
Here, $\eta$ is the natural parameter, $A$ is the log-partition function, and $T_N=\sum_{i=1}^N T(X_i)$ is a sufficient statistic for $\eta$. We specify a conjugate target prior $\pi(\eta)=g(\eta;\chi,\nu)$, where
\[g(\eta;\chi,\nu)
=\exp\{\chi^\top\eta-\nu A(\eta)-B(\chi,\nu)\},\]
and
\[B(\chi,\nu)
=\log\int_\Omega\exp\{\chi^\top\eta-\nu A(\eta)\}\,d\eta.\]
Let
\[\mathcal{H}=\{(\chi,\nu):B(\chi,\nu)<\infty\}\]
denote the hyperparameter domain of all proper priors. The baseline prior is chosen to be $\pi_b(\eta)=g(\eta;\widetilde\chi,\widetilde\nu)$ such that $\nu>\widetilde{\nu}$. Initially, both hyperparameter vectors are assumed to belong to $\mathcal{H}$. Then the nominal EPSS of the target prior $g(\eta;\chi,\nu)$ relative to the baseline $g(\eta;\widetilde{\chi},\widetilde{\nu})$ will be
\[m_0=\nu-\widetilde{\nu}.\]
This result may hold for some improper baseline priors given that the posterior hyperparameter vector belongs to $\mathcal{H}$.

\begin{figure*}[!tp]
    \centering
    \includegraphics[scale=0.85]{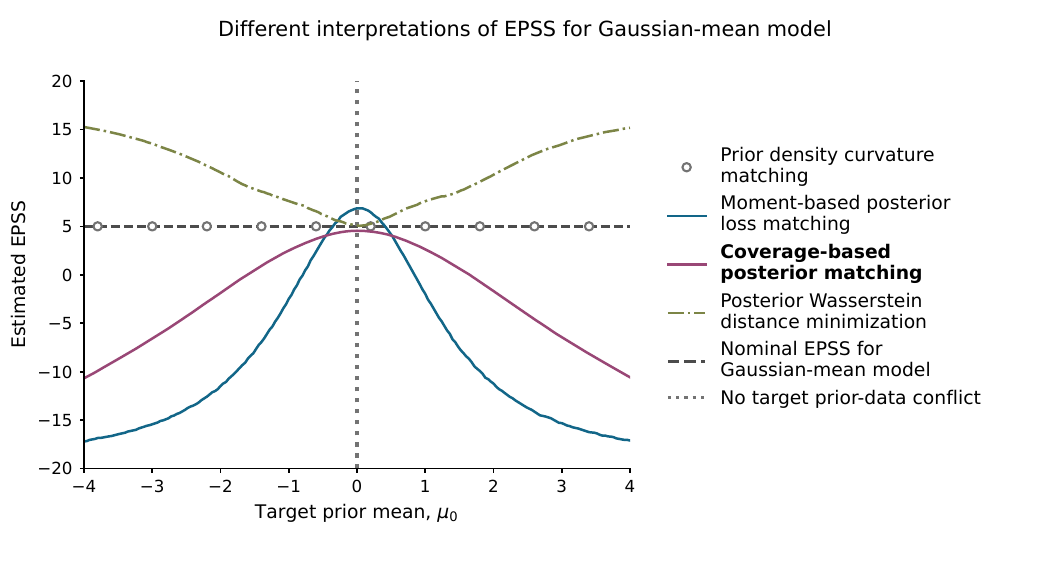}
    \caption{Comparing the estimated EPSS in four methods for the Gaussian-mean model with known variance. Observed data with sample size $N=20$ are generated from the standard Gaussian distribution. We fit the Gaussian-mean model $\mathcal{N}(\mu,1)$ with informative target prior $\pi(\mu):\mathcal{N}(\mu_0,0.2)$ and noninformative baseline $\pi_b(\mu)\propto1$ on $\mu$. For this exponential-conjugate prior family, the local curvature-matching method estimates the nominal EPSS ($m_0=5$) correctly for all prior location values $\mu_0$, whereas the other methods remain sensitive to prior-likelihood mismatch. The coverage-based and moment-based posterior matching methods interpret prior-likelihood discordance as a negative contribution from the target prior. The Wasserstein distance-based method measures the distortion contributed by the target prior; hence, it estimates higher EPSS for prior-likelihood discordance.}
    \label{fig:gaussian_nominal_comparison}
\end{figure*}

\subsection{Beyond The Nominal Equivalent Sample Size}\label{sec:motivation-beyond_theoretical_ess}

The preceding examples motivate equivalent sample size as a measure of prior information. However, the nominal values in those examples reveal some important limitations. In the Gaussian-mean model, for example, $m_0=\tau_0^{-2}$ depends on the prior scale but not its location $\mu_0$. Hence, an estimator that reproduces the nominal EPSS remains insensitive to changes in other hyperparameters; see Figure~\ref{fig:clarke_kl_heatmap}. The nominal EPSS value does not reflect the combined effect of both hyperparameters in the target prior. In a multi-parameter model, the contribution of the prior may vary based on other parameters in the model. Additionally, the nominal EPSS in the above examples does not depend on the observed sample $\mathcal{X}_N$ or its sample size $N$. For these reasons, the nominal equivalent sample sizes in exponential-family models with a conjugate prior should be viewed as motivating benchmarks rather than definitive measures of prior influence.

For our objective, an EPSS estimator should capture the target prior’s effect on posterior inference in a more comprehensive way. At the same time, it should accommodate any discordance of information with the prior while prior-likelihood conflict is present. In Section~\ref{sec:methodology}, we evaluate the existing approaches. Our objective is to assess their EPSS estimation capacity, sensitivity towards prior-likelihood conflict and other factors that can influence posterior inference. We examine the estimation capacity of different methods through simulation studies and real-data applications. Throughout this article, we restrict ourselves to the scenarios where the observed sample size is small, so that the prior can substantially influence the posterior distribution due to limited information from the likelihood. In Figure \ref{fig:gaussian_nominal_comparison}, we present the different interpretations of prior effective sample size for the Gaussian-mean model with known variance. In Section~\ref{sec:coverage_probability}, we propose a new method based on coverage probabilities of the credible regions of the posterior distributions. In Section~\ref{sec:numerical}, we show how our posterior coverage-based method performs against selected existing methods in finite-sample numerical examples. We also compare the computational runtimes of these methods in Table~\ref{tab:merge-runtime}. We conclude this article with a summary and discussion in Section~\ref{sec:conclusion}.

\section{Existing Methodologies}\label{sec:methodology}

In this section, we review several existing methods for estimating effective prior sample size (EPSS) and analyze their behavior in small-sample settings. For ease of understanding, we initially assume that the target prior $\pi$ is more informative than the baseline prior $\pi_b$. In prior-to-posterior matching, the target prior $\pi(\theta)$ is compared with the baseline posterior $q_b(\theta\mid\mathbf{Y}^{(m)})$ obtained from a hypothetical sample $\mathbf{Y}^{(m)}$. In posterior-to-posterior matching, we compare two posteriors, one induced by the target prior and the other by the baseline prior. The number of observations on one or both sides is varied; intuitively, the difference in sample sizes at the best match estimates the effect of the target prior relative to the baseline.

The matching procedures reviewed here primarily differ in three aspects: the choice of discrepancy measure, the procedure for generating hypothetical observations, and how the posterior distributions are conditioned on the observations. Several studies, including \citet{morita2008determining,reimherr2021prior}, discuss variants of the same method, obtained by modifying these choices. We adapt some of the existing methods based on our implementation requirements in small-sample setting. Table~\ref{tab:method-families} summarizes representative versions alongside the coverage-based method introduced in the next section.

\begin{table*}[!tp]
\centering\small
\caption{Overview of the methods discussed in this article}
\label{tab:method-families}
\setlength{\tabcolsep}{4pt}
\renewcommand{\arraystretch}{1.15}
\definecolor{refgray}{gray}{0.35}
\newcommand{\epssband}[1]{\rowcolor{epssband}\multicolumn{3}{@{\hspace{3pt}}l}{\textit{#1}}\\}
\newcommand{\epssfamily}[1]{\multicolumn{3}{@{}l}{\textsc{#1}}\\[-1pt]}
\newcommand{\twoline}[2]{\begin{tabular}[t]{@{}l@{}}#1\\{\footnotesize\color{refgray}#2}\end{tabular}}
\begin{tabularx}{\linewidth}{
  @{}>{\hspace{0.7em}}l
  >{\raggedright\arraybackslash}p{0.22\linewidth}
  >{\raggedright\arraybackslash}X@{}
}
\toprule
\multicolumn{1}{@{}l}{Method and source} & Discrepancy minimized & Hypothetical data \\
\midrule
\epssband{Prior-to-posterior matching}
\epssfamily{KL-based prior matching}
\twoline{\citet{clarke1996implications}}{Algorithm~\ref{alg:clarke_empirical_kl}, Section~\ref{sec:methodology-kl_based}} &
\twoline{Kullback--Leibler divergence}{Eq.~\eqref{eqn:clarke_obj}} &
\textbf{Optimized multisets of $\mathcal{X}_N$.} All multisets of size $m$ drawn with replacement; $q_b(\theta\mid\mathbf{y}^{(m)})$ is matched to $\pi(\theta)$. \\[2pt]
\epssfamily{Pre-data curvature matching}
\twoline{\citet{morita2008determining}}{Section~\ref{sec:methodology-curvature_based}} &
\twoline{Log-density curvature}{Eq.~\eqref{eqn:morita_ess}} &
\textbf{Prior predictive draws.} Expected curvature of $q_b(\theta\mid\mathbf{Y}^{(m)})$ at the prior mean $\theta_0=\mathbb{E}_\pi[\theta]$ is matched to that of $\pi(\theta)$. \\[3pt]
\epssband{Posterior-to-posterior matching}
\epssfamily{Moment-based matching}
\twoline{\citet{reimherr2021prior}}{Algorithm~\ref{alg:reimherr_implementation}, Section~\ref{sec:methodology-posterior_loss}} &
\twoline{Posterior mean squared error}{Eq.~\eqref{eqn:reimherr_obj}} &
\textbf{Resampling of $\mathcal{X}_N$.} Baseline risk $U_b(N+m)$ is matched to target risk $U_\pi(N)$; $m$ is signed. \\[2pt]
\twoline{\citet{wiesenfarth2020quantification}}{ Section~\ref{sec:methodology-posterior_loss}} &
\twoline{Squared error of post.\ mean}{Eq.~\eqref{eqn:wiesenfarth_obj}} &
\textbf{Model likelihood at $\widehat\theta_b$.} Target risk $U_\pi(N-m)$ is matched to baseline risk $U_b(N)$; $m$ is signed. \\[2pt]
\epssfamily{Posterior distribution matching}
\twoline{\citet{lin2007information}}{Algorithm~\ref{alg:lin_predictive_kl}, Section~\ref{sec:methodology-observed_data}} &
\twoline{Kullback--Leibler divergence}{Eq.~\eqref{eqn:lin_obj_new}} &
\textbf{Baseline posterior predictive.} Target posterior on $N-m$ draws is matched to $q_b(\cdot\mid\mathcal{X}_N)$, one path at a time. \\[2pt]
\twoline{\citet{jones2022}}{Algorithm~\ref{alg:jones_mopess}, Section~\ref{sec:methodology-observed_data}} &
\twoline{Wasserstein distance}{Eq.~\eqref{eqn:Jones_eqn}} &
\textbf{Target posterior predictive.} $m$ new draws are appended to the baseline (positive) or target (negative) side. \\[2pt]
\epssfamily{Coverage-based matching}
\twoline{Our proposed method}{Algorithm~\ref{alg:cpess}, Section~\ref{sec:coverage_probability}} &
\twoline{Credible-region overlap}{Eq.~\eqref{eq:cp-loss}} &
\textbf{Nested deletions of $\mathcal{X}_N$.} $k$ observed units are removed from the target (positive) or baseline (negative) side. \\
\bottomrule
\end{tabularx}
\end{table*}

\subsection{KL-Based Prior Matching}\label{sec:methodology-kl_based}

\citet{clarke1996implications} compares the target prior $\pi(\theta)$ to the posterior distribution $q_b(\theta\mid\mathbf{y}^{(m)})$ obtained from the Jeffreys baseline prior $\pi_b$ using a hypothetical dataset $\mathbf{y}^{(m)}$. The method finds the optimal hypothetical dataset $\mathbf{y}^{(m)}$ of size $m$ to approximate the prior $\pi$ by the posterior distribution $q_b$. It minimizes the KL divergence between the baseline posterior and the target prior, $D_{\text{KL}}[q_b(\theta\mid\mathbf{y}^{(m)})\,\|\,\pi(\theta)]$. The minimum divergence achieved by the optimal hypothetical sample of size $m$ is denoted by $d_m$,
\begin{equation}\label{eqn:clarke_obj_original}
    d_m=\min_{\mathbf{y}^{(m)}}\, D_{\text{KL}}\left[q_b\left(\theta\mid\mathbf{y}^{(m)}\right)\,\Big\|\,\pi(\theta)\right].
\end{equation}
Then the method estimates the EPSS of $\pi$ as the sample size for which the baseline posterior most closely matches the target prior $\pi$,
\begin{equation}
\widehat{\text{EPSS}}^{\text{CL}}=\underset{m\ge0}{\arg\min}\,\, d_m.
\end{equation}

The original method optimizes over a hypothetical dataset $\mathbf{y}^{(m)}$ across the entire sample space; it can be computationally expensive without restricting the search domain. For our implementation, we restrict the hypothetical observations to the distinct values in the observed sample $\mathcal{X}_N$, and optimize over all resulting multisets of size $m$,
\begin{equation}\label{eqn:clarke_obj}
    d_m^{\text{emp}}=\min_{\mathbf{y}^{(m)} \in \mathcal{G}_m(\mathcal{X}_N)} D_{\text{KL}} \left[q_b\left(\theta\mid\mathbf{y}^{(m)}\right)\,\Big\|\,\pi(\theta)\right],
\end{equation}
where $\mathcal{G}_m(\mathcal{X}_N)$ denotes the set of all multisets of size $m$.
\begin{align}\label{eqn:multi-sets}
    \mathcal{G}_m(\mathcal{X}_N)&=\Bigl\{\biguplus_{k=1}^K\left\{z_k\right\}^{s_k}: s_k \in \mathbb{Z}_{\geq 0}, \sum_{k=1}^K s_k=m\Bigr\}
\end{align}
for every $m\ge1$, assuming there are $K$ distinct elements $\{z_k\}_{k=1}^K$ available in the observed sample $\mathcal{X}_N$. For a hypothetical sample of size zero, we have $\mathcal{G}_0(\mathcal{X}_N)=\{\varnothing\}$, and the corresponding baseline posterior distribution equals the baseline prior, $q_b(\theta\mid\mathbf{Y}^{(0)})=\pi_b(\theta)$. Throughout, we restrict the minimization to a set $\mathcal{M}$ of admissible sample sizes for which the baseline posterior is proper. We denote the EPSS estimate with empirical resampling by
\begin{equation}\label{eqn:clarke_ess}
\widehat{\text{EPSS}}^{\text{CL}}_{\text{emp}}=\underset{0\le m\le M_{\text{max}}}{\arg\min}\,\, d_m^{\text{emp}}.
\end{equation}

Even with a fixed observed sample, applying this method can be computationally demanding. If we enumerate all unique pseudo-samples out of $K$ distinct observed values in $\mathcal{X}_N$, the optimization in \eqref{eqn:clarke_obj} and \eqref{eqn:clarke_ess} covers a total of $\sum_{m\in\mathcal{M}}\binom{K+m-1}{m}$ multisets to obtain one estimate of EPSS. For example, with $K=20$ and $m=2,\ldots,8$, this requires examining $3{,}108{,}084$ distinct multisets. This combinatorial search is less expensive than a complete grid search, but can still be time-consuming even for modest values of $K$. Hence, a direct implementation of this method is most practical when both the observed sample size and the candidate prior effective sample size are small. For our simulations, we restrict the search by a specified upper limit $m\le M_{\text{max}}=8$, for an observed sample size of $N=20$. If several sample sizes attain the minimum discrepancy, we select the smallest one. The complete empirical procedure based on the observed sample is described in Algorithm~\ref{alg:clarke_empirical_kl}. In Theorem \ref{thm:clarke_exp_family}, we establish that the estimated EPSS closely approximates the nominal EPSS value $m_0$ in exponential-family models with conjugate priors in small-sample settings.

\begin{assumptions}[Exponential family model]
\label{assm:clarke_1}
Data $\mathcal{X}$ follows distribution from exponential family such that $A(\cdot)$ is twice differentiable and strictly convex, i.e., $\nabla_\eta^2A(\eta)=\operatorname{Var}_{X|\theta}(T(X))$ is a positive definite matrix. Conditional on $\theta\in\Theta$, each observation $X_i$ is independent with common density
\begin{align*}
    p(x\mid \theta)=h(x)\exp\left[\eta(\theta)^\top T(x)-A(\eta(\theta))\right]
\end{align*}
such that the map $\eta:\Theta\to\Omega$ is a continuously differentiable bijection, with a continuously differentiable inverse and a non-singular Jacobian.
\end{assumptions}
\begin{assumptions}[Common conjugate family and strict convexity]
\label{assm:clarke_2}
The target and baseline priors belong to the common conjugate family
\[\begin{gathered}
g(\theta;\chi,\nu)
=\left|\det D_\theta\eta(\theta)\right|\\
\exp\left\{
    \eta(\theta)^\top\chi
    -\nu A(\eta(\theta))
    -B(\chi,\nu)
\right\},
\end{gathered}\]
with
\[
\pi(\theta)=g(\theta;\chi,\nu),
\qquad
\pi_b(\theta)=g(\theta;\widetilde\chi,\widetilde\nu).
\]
The function $B$ is differentiable and strictly convex on $\mathcal{H}$. The target and baseline hyperparameters lie in this interior, as do the updated hyperparameters $(\widetilde\chi+T_m(\mathbf{y}^{(m)}),\widetilde\nu+m)$ for every admissible hypothetical dataset considered. Define
\[
T_m(\mathbf{y}^{(m)})
=
\sum_{j=1}^m T(y_j),
\qquad T_0=0.
\]
\end{assumptions}
\begin{theorem}[Finite-sample KL matching]
\label{thm:clarke_exp_family}
Under Assumptions~\ref{assm:clarke_1} and~\ref{assm:clarke_2}, let $k$ be an admissible integer nearest to the nominal EPSS $m_0=\nu-\widetilde{\nu}>0$. Suppose that $B$ is twice continuously differentiable with
\[c_1 I\preceq\nabla^2 B(\zeta)\preceq c_2 I\]
for some positive constants $c_1$ and $c_2$ on the line segments joining the target and all admissible updated baseline hyperparameters. Then the empirical KL-based EPSS estimate satisfies
\[|\widehat m-m_0|\leq\sqrt{\frac{c_2}{c_1}\left\{\varepsilon_k^2+(k-m_0)^2\right\}},\]
where
\[\varepsilon_k=\min_{\mathbf y^{(k)}\in\mathcal G_k(\mathcal X_N)}\|T_k(\mathbf y^{(k)})-(\chi-\widetilde\chi)\|_2.\]
In particular, if $\varepsilon_k^2+(k-m_0)^2\leq c_1/c_2$, then $|\widehat m-m_0|\leq1$.
\end{theorem}

\citet{clarke1996implications} cautions that considering only the optimal sample size $m^\star$ as an estimate of prior effect can be misleading. The author provides an example to show how non-smooth priors or poorly matched tail regions can lead to a misleading interpretation of the EPSS estimate. A practitioner should examine the best-matching baseline posterior and the achieved minimum divergence when interpreting the EPSS estimate. Define the optimal hypothetical dataset, corresponding posterior and minimum discrepancy as follows
\begin{align*}
    m^\star&\in \operatorname*{arg\,min}_{m\in\mathbb{Z},m\ge0} d_m^{\text{emp}},
\\
    \mathbf y^\star&\in \operatorname*{arg\,min}_{\mathbf y\in\mathcal{G}_{m^\star}(\mathcal{X}_N)}
    D_{\mathrm{KL}}\!\left[q_b(\cdot\mid\mathbf y)\,\middle\|\,\pi\right],\\
    q^\star(\theta)&:= q_b(\theta\mid\mathbf y^\star),
\\
    d^\star&:= D_{\mathrm{KL}}\!\left[q^\star\,\middle\|\,\pi\right] =d_{m^\star}^{\text{emp}}.
\end{align*}
The minimization of KL divergence provides the best-matching baseline posterior $q^\star$ to the target prior $\pi$, within the predefined family of distributions. But it does not guarantee that $q^\star$ adequately represents the target prior $\pi$. Similarly, a small or zero matching sample size does not necessarily establish that the target prior is uninformative. Therefore, we should examine the chosen posterior distribution $q^\star$ and the minimum discrepancy $d^\star$, along with the optimal sample size $m^\star$ to assess the similarity between the target $\pi$ and the optimal posterior approximation $q^\star$.

\begin{algorithm}[!tb]
\caption{Empirical KL-based prior matching}
\label{alg:clarke_empirical_kl}
{\raggedright\noindent\textbf{Input:} Observed sample size $N$, observed data $\mathcal{X}_N$, marginal target prior $\pi$, marginal baseline prior $\pi_b$, and upper bound on the candidate effective sample size $M_{\mathrm{max}}$.\par}
{\raggedright\noindent\textbf{Output:} $\widehat{\mathrm{EPSS}}^{\text{CL}}_{\text{emp}}$.\par}
\begin{enumerate}[leftmargin=*, labelsep=0.4em]
    \item Create the set of sample sizes $\mathcal{M}\subseteq\{m\in\mathbb{Z}:0\le m\le M_{\mathrm{max}}\}$, such that the marginal baseline posterior distribution $q_b$ is proper for all multisets in $\mathcal{G}_m(\mathcal{X}_N)$ for every candidate sample size in $\mathcal{M}$.
    \item Extract the distinct observed values
    $\{z_1,\ldots,z_K\}$ from $\mathcal{X}_N$.
    \item \textbf{For each} $m\in\mathcal{M}$:
    \begin{enumerate}[leftmargin=1.3em, labelsep=0.3em]
        \item Initialize $d_m^{\text{emp}} \gets +\infty$.
        \item Construct the set of all multisets $\mathcal{G}_m(\mathcal{X}_N)$ as defined in \eqref{eqn:multi-sets}.
        \item \textbf{For each} $\mathbf{y}^{(m)}\in\mathcal{G}_m(\mathcal{X}_N)$:
        \begin{enumerate}[leftmargin=1.3em, labelsep=0.3em]
            \item Obtain the marginal baseline posterior
            $q_b(\cdot\mid\mathbf y^{(m)})$.
            \item Update
            \[d_m^{\text{emp}} \gets \min\left\{d_m^{\text{emp}},\,D_{\mathrm{KL}}\!\left(q_b(\cdot\mid\mathbf y^{(m)})\,\|\,\pi\right)\right\}.\]
        \end{enumerate}
    \end{enumerate}
    \item Minimize divergence over candidate sample sizes. If multiple sample sizes attain the minimum divergence, then select the smallest one.
    \[\widehat{\mathrm{EPSS}}^{\text{CL}}_{\text{emp}} =\min\left\{\underset{m\in\mathcal{M}}{\arg\min}\;d_m^{\text{emp}}\right\}.\]
\end{enumerate}
\par\smallskip
{\footnotesize\raggedright\textit{Note:} This algorithm describes our adapted implementation of the method of \citet{clarke1996implications}.\par}
\end{algorithm}
\begin{figure*}[!tp]
    \centering
    \includegraphics[scale=0.8]{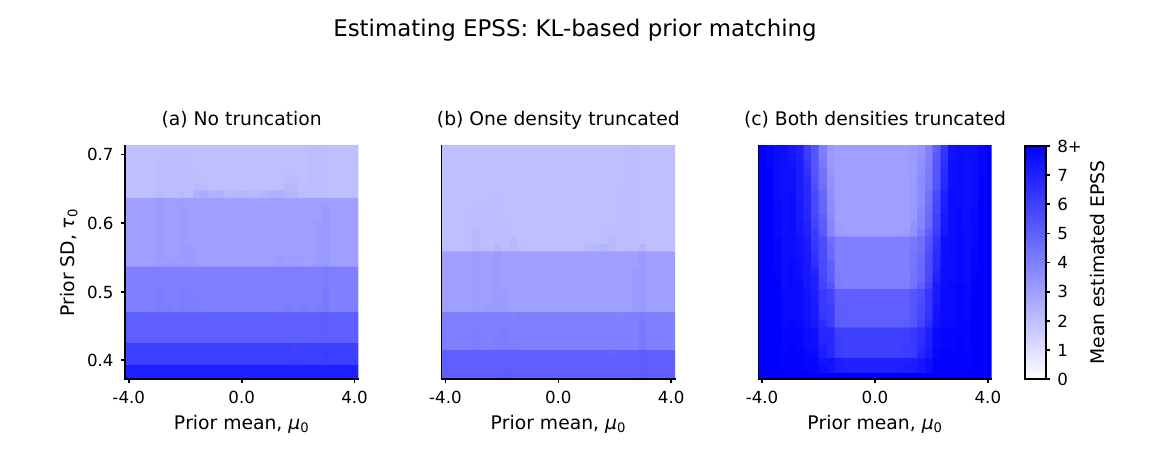}
    \caption{Heatmaps comparing the original and truncated versions of KL-based EPSS estimation based on the empirical multisets for the conjugate Gaussian-mean model. We use $10$ independently generated observed samples of size $N=20$ from $\mathcal{N}(0,1)$. We fit the model $\mathcal{N}(\mu,\sigma^2)$ to the observed dataset and estimate the prior effect of the target prior $\mu\sim\mathcal{N}(\mu_0,\tau_0^2\sigma^2)$ against a non-informative baseline. Each observed dataset produces one estimate, and we plot the mean estimated EPSS across all ten samples. The heatmap in panel (a) shows EPSS estimates based on the untruncated version. The truncated version in panel (b) normalizes only the baseline posterior on its own central 95\% HDR keeping the target prior intact, while both distributions are truncated in panel (c). The search uses the range of $2\le m\le 8$ for estimation, enumerating all distinct multisets from the observed sample $\mathcal{X}_N$. One-sided truncation avoids tail-region dependency in KL divergence estimation. The two-sided truncation makes it sensitive to the prior mean $\mu_0$, but fails to perform when the baseline posterior HDR is not contained inside the target prior HDR.}
\label{fig:clarke_kl_heatmap}
\end{figure*}

\citet{clarke1996implications} justifies the use of KL divergence considering its information comparison interpretation from relative entropy maximization \citep{clarke1994jeffreys} in large samples. This formulation also interprets the Jeffreys prior as minimally informative. Hence the author uses the Jeffreys prior as the baseline and KL divergence as a discrepancy measure to estimate the target EPSS. When a closed-form expression is unavailable, we use Monte Carlo estimation involving the log density ratio $\log\{q_b(\theta)/\pi(\theta)\}$. Such estimates can be numerically unstable in regions where the target prior density is small.

To reduce sensitivity to tail behavior, we consider an $\alpha$-truncated version that restricts only the baseline posterior distribution to the $(1-\alpha)$ highest density region of the baseline posterior, and define
\[\begin{gathered}q_b^\alpha(\theta\mid \mathbf y^{(m)})
=\frac{1}{1-\alpha}\,q_b(\theta\mid \mathbf y^{(m)})\\[-1pt]\mathbb{I}[\,\theta\in \mathcal{C}_{1-\alpha}\{q_b(\theta\mid\mathbf y^{(m)})\}].\end{gathered}\]
We define the truncated KL criterion as
\[d_m^{\text{tr}}
:=\underset{\mathbf{y}^{(m)}\in\mathcal{G}_m(\mathcal{X}_N)}{\min}D_{\text{KL}}\,\,\!\left[q_b^\alpha(\theta\mid \mathbf y^{(m)})
\,\big\|\,\pi(\theta)\right].\]
The effect of truncation depends on which distributions are truncated. We found that restricting only the baseline posterior distribution $q_b$ to its $95\%$ highest density region (HDR) approximately preserves the shape of the EPSS surface obtained with the original method. On the other hand, independently truncating both distributions can yield infinite KL divergence whenever the truncated baseline posterior assigns positive probability outside the target prior’s truncation region; see Figure \ref{fig:clarke_kl_heatmap}.

\begin{remark}\label{rmk:alpha_truncation}
For a continuous posterior distribution $q$, an HDR is a set $\mathcal{C}_{1-\alpha}\{q\}=\{\theta:q(\theta)\ge c_\alpha\}$, with the threshold $c_\alpha$ chosen such that
\[\mathbb{P}_{\theta\sim q}[\,\theta\in\mathcal{C}_{1-\alpha}\{q\}\,]=1-\alpha.\]
\end{remark}
\begin{remark}\label{rmk:improper_sample_size}
    Throughout this article, we restrict the EPSS search to integer values. Since the admissible hypothetical samples must yield proper baseline posteriors and finite values of the chosen discrepancy, we update the sample-size search range according to the requirements of each method. For example, in the Gaussian-mean model with unknown variance, the posterior distribution $q_b(\cdot\mid\mathbf{Y}^{(m)})$ of the baseline $\pi_b(\mu,\sigma)\propto\frac{1}{\sigma^2}$ must be conditioned on at least two distinct hypothetical observations to obtain finite posterior variance. Hence, specific attention is required if the hypothetical data is generated through resampling or if the data likelihood is from a discrete family of distributions.
\end{remark}

\subsection{Pre-Data Curvature Matching}\label{sec:methodology-curvature_based}

Estimating a discrepancy between two distributions over the whole parameter space $\Omega$ using Monte Carlo methods can be numerically unstable or computationally costly. An alternative approach proposed by \citet{morita2008determining} quantifies the prior information through the local log-density curvatures. It compares the target-prior curvature
\begin{equation*}
D_\pi(\theta_0)
=-\frac{d^2}{d\theta^2}\log \pi(\theta)\bigg|_{\theta=\theta_0},
\end{equation*}
with the expected curvature $D_{b}(m,\theta_0)$ of the baseline posterior log-density,
\begin{equation}\label{eqn:morita_curvature}
D_{b}(m,\theta_0)
=\mathbb E_{\mathbf Y^{(m)}}
\left[-\frac{d^2}{d\theta^2}\log q_b(\theta\mid \mathbf Y^{(m)})\right]_{\theta=\theta_0}.
\end{equation}
The authors construct an $\varepsilon$-information baseline prior $\pi_b$, where the two priors are required to have the same mean which is denoted by $\theta_0=\mathbb{E}_{\theta \sim \pi}[\theta]=\mathbb{E}_{\theta \sim \pi_b}[\theta]$.
The $\varepsilon$-informative prior is constructed by adjusting the target prior hyperparameters while preserving the mean, as demonstrated in Remark~\ref{rmk:epsilon-prior_definition}. The EPSS is estimated by minimizing the absolute difference over $m$, at the common prior mean,
\begin{equation}\label{eqn:morita_ess}
    \widehat{\text{EPSS}}^{\mathrm{MR}}
=\underset{m\ge0}{\arg\min}
\left|D_\pi(\theta_0)-D_{b}(m,\theta_0)\right|.
\end{equation}
The authors mention that we can minimize the objective over continuous values of $m$ if an analytic expression exists for the density curvature difference $\delta(m)=D_\pi(\theta_0)-D_b(m,\theta_0)$. In the absence of an analytic expression, we can use interpolation on $\delta(m)$ to estimate a real-valued minimizer.

For a \(J\)-dimensional parameter \(\boldsymbol{\theta}=(\theta_1,\ldots,\theta_J)^\top\), \citet{morita2008determining} define a joint EPSS by aggregating the log-density curvatures across all coordinates,
\begin{align*}
    \widetilde{\delta}(m)&=\left|D_{\pi}(\boldsymbol{\theta}_0)-D_{b}(m,\boldsymbol{\theta}_0)\right|\\
    &=\biggl|\operatorname{tr}\left\{H_\pi\left(\boldsymbol{\theta}_0\right)\right\}\\
    &\hspace{1cm}-\mathbb{E}_{\mathbf{Y}(m)}\left[\operatorname{tr}\left\{H_b\left(\boldsymbol{\theta}_0 \mid \mathbf{Y}^{(m)}\right)\right\}\right]\biggr|,
\end{align*}
where $H_\pi$ and $H_b$ denote the negative Hessian matrices of the target log-prior density and the baseline log-posterior density respectively. This definition is useful when we estimate EPSS jointly for multiple parameters. If $\boldsymbol{\theta}$ is partitioned into $K$ blocks $\boldsymbol{\theta}_1, \ldots, \boldsymbol{\theta}_K$, and let $\gamma_k$ denote the set of coordinate indices belonging to the $k$-th block. Then the EPSS is estimated separately for each block,
\begin{align*}
\widetilde{\delta}_k(m)&=\Biggl|\bigg[\sum_{j \in \gamma_k} D_{\pi, j}({\theta}_{k,j})\\
&\hspace{5mm}-\sum_{j \in \gamma_k} \mathbb{E}_{\mathbf{Y}^{(m)}} D_{q_b, j}\left(m, \theta_{k,j}, \mathbf{Y}^{(m)}\right)\bigg]_{\boldsymbol{\theta}=\boldsymbol{\theta}_{0}}\Biggr|,
\end{align*}
and
\[\widehat{m}_k=\underset{m}{\arg\min}\,\,\widetilde{\delta}_k(m).\]
This definition is used by \citet{morita2010} to assess the impact of a prior specification on parameters for a range of biostatistical models. The EPSS estimates were used to calibrate prior hyperparameters to achieve the intended sample size effect on those parameters. \citet{morita2012} extend the framework to conditionally independent hierarchical models, distinguishing information in the marginalized prior for group-specific parameters from information in the hyper-prior.

\begin{figure*}[!tp]
    \centering
    \includegraphics[scale=0.85]{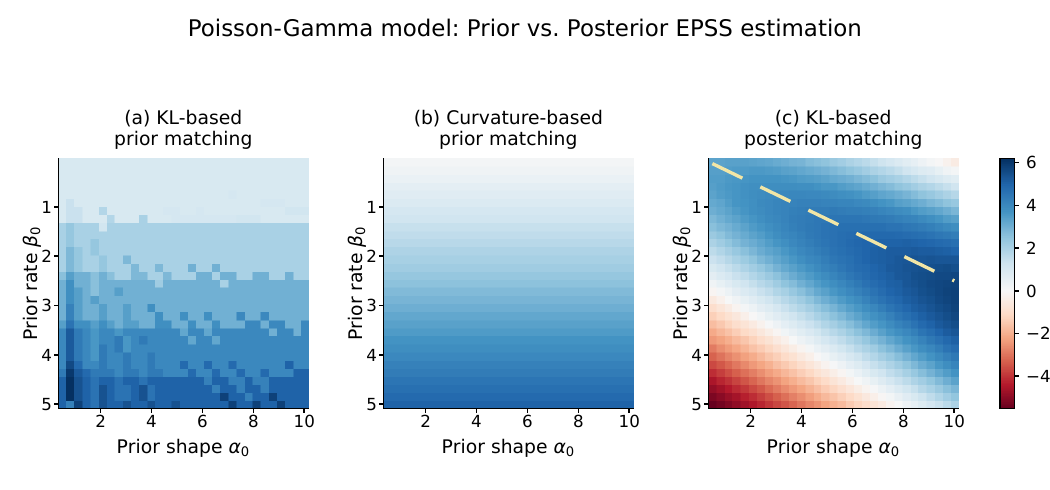}
    \caption{Heatmaps of average EPSS estimates for the Poisson-Gamma conjugate-prior example over $10$ independently generated observed datasets of size $N=20$. We estimate the effect of the target prior $\pi=\text{Gamma}(\alpha_0,\beta_0)$, in shape-rate parametrization, against the baseline Jeffreys prior $\pi_b\propto\lambda^{-\frac{1}{2}}$ (in KL-based methods) and weakly informative prior $\pi_b=\text{Gamma}(\alpha_0/c,\beta_0/c)$, $c=10^6$ (in curvature-based method). The two prior-to-posterior comparison methods (a) KL-based prior matching and (b) curvature-matching do not show substantial variation over the shape parameter $\alpha_0$. Here, curvature-matching method obtains analytic form of EPSS estimate independent of the observed sample $\mathcal{X}_N$. In panel (c), we use the KL divergence-based posterior-to-posterior matching method as described in Section~\ref{sec:methodology-observed_data}. This method yields negative EPSS estimates in regions of substantial prior–likelihood conflict. The EPSS estimates peak along the dashed straight line $\alpha_0-4\beta_0=0$, where the target prior mean equals the mean of data-generating distribution $\text{Poisson}(4)$.}
\label{fig:poisson_comparison}
\end{figure*}

The hypothetical sample $\mathbf{Y}^{(m)}$ is drawn from the marginal target prior predictive distribution
\[p(\mathbf{y}^{(m)} \mid\,\pi)=\int_\Omega f_m(\mathbf{y}^{(m)} \mid\,\theta) \,\pi(\theta)\,d\theta.\]
The authors selected the local curvature as the discrepancy criterion and the target prior predictive sampling for generating the hypothetical sample after comparing alternatives by their agreement with nominal EPSS values in standard parametric examples. Hence, for conjugate priors in exponential-family models, we can derive a closed-form expression involving only the prior hyperparameters for the EPSS that matches the nominal value $m_0$; see Result~\ref{thm:morita_exponential}. The estimated curvature-based EPSS for the Poisson-gamma model is not sensitive to the prior shape parameter $\alpha_0$; see panel (b) in Figure~\ref{fig:poisson_comparison}. Since the criterion averages over the target prior predictive distribution, it measures the prior information before observing the data.

\begin{result}
\label{thm:morita_exponential}
Suppose Assumptions~\ref{assm:clarke_1} and~\ref{assm:clarke_2} hold. Assume that $\eta(\theta)$ is three times continuously differentiable, that the sufficient statistic $T(\cdot)$ for $\eta(\theta)$ satisfies $\mathbb{E}_{\theta\sim\pi}\mathbb{E}_{Y\mid\theta}[\|T(Y)\|]<\infty$, that $\nu>\widetilde{\nu}$, and that
\[
\mathbb{E}_{\theta\sim\pi}
[\nabla_\eta A(\eta(\theta))]
=\nabla_\eta A(\eta(\theta_0))
=\frac{\chi-\widetilde{\chi}}{\nu-\widetilde{\nu}},
\]
where $\theta_0$ is the common prior mean $\theta_0=\mathbb{E}_{\pi}[\theta]
=\mathbb{E}_{\pi_b}[\theta]$ inside the parameter space $\Omega$. Then the curvature discrepancy admits an analytic expression whose continuous extension to $m\geq0$ is minimized at the nominal EPSS $m_0=\nu-\widetilde{\nu}$. When the optimization is restricted to nonnegative integers, the minimizer is an integer nearest to $m_0$. For continuous scale optimization, the derived curvature discrepancy extends naturally to nonnegative real values of $m$.
\end{result}

The criterion $\delta(m)$ is inexpensive to evaluate when the expected curvature can be derived analytically. The method is also computationally efficient when the expected curvature \eqref{eqn:morita_curvature} is estimated by Monte Carlo. It does not involve time-consuming discrepancy calculation or posterior moment estimation. By using local log-density derivatives, it avoids comparing densities over the entire parameter space, and makes it flexible for applications across a range of models and parameterizations, provided the log-density derivatives and a well-defined prior mean are available.

\begin{remark}\label{rmk:epsilon-prior_definition}
    An $\varepsilon$-informative prior is a proper baseline prior intended to have little influence on the posterior. It can be constructed from the informative target prior by simply increasing the dispersion to a higher value, so that it does not contain any significant information to distort the posterior distribution. For example, if the target prior is Beta$(\alpha,\beta)$, then we can create an $\varepsilon$-informative prior Beta$(\alpha/c,\beta/c)$, for a large value of $c$. However, increasing the prior variance does not necessarily ensure negligible prior influence on posterior inference \citep{kerman2011neutral}.
\end{remark}
\begin{remark}\label{rmk:joint _vs_marginal}
    In a multi-parameter model, when our interest lies in estimating the prior effect on a single parameter, then we follow the convention of using the marginal prior and posterior distributions in this article. To estimate EPSS of the prior $\pi$ on parameter $\theta_1$ in a model $f(x\mid\theta_1,\theta_2)$, we consider the marginal prior
    \[\pi(\theta_1)=\int\pi(\theta_1,\theta_2)\,d\theta_2\]
    and the marginal posterior
    \[q_\pi(\theta_1\mid\mathbf{Y})=\int q_\pi(\theta_1,\theta_2\mid\mathbf{Y})\,d\theta_2\]
    with analogous expressions for the baseline prior and posterior, whenever applicable. As illustrated by \citet{muller2012prior}, the prior assigned to a nuisance parameter can affect posterior inference on the parameter of interest. Through simulations, we confirmed that when the auxiliary parameters are integrated out, the methods can efficiently capture the difference between the target and the baseline prior information. Note that even after marginalizing the auxiliary parameter $\theta_2$, the estimated EPSS remains sensitive to the prior assigned to the auxiliary parameters.
\end{remark}

\subsection{Moment-Based Posterior Matching}\label{sec:methodology-posterior_loss}

In prior-to-posterior matching, we measure the information contained in the target prior by approximating it with a baseline posterior. Our interest also lies in assessing how the target prior affects posterior inference in the presence of likelihood information and an observed sample. Posterior-to-posterior matching allows us to measure this effect by comparing the posterior distributions obtained under the target and baseline priors. The relative contribution of the target prior may vary with the sample size and the agreement between the prior and the likelihood. Moreover, allowing a signed sample-size adjustment enables us to account for situations where the target prior adversely affects posterior inference under the chosen loss criterion.

\citet{reimherr2021prior} propose a general formulation based on expected posterior loss to quantify the effect of the target prior relative to the baseline in terms of an equivalent sample size. Let $\mathcal{P}$ be a set of distributions defined on the parameter space $\Omega$, and let $\mathcal{D}:\mathcal{P}\to[0,\infty)$ be an uncertainty measure or a loss function. For a hypothetical dataset $\mathbf{Y}^{(k)}\sim f_k(\cdot\mid\theta_{\text{true}})$ of size $k$, we define the expected posterior loss under the target prior $\pi$ as
\begin{equation}\label{eqn:reimherr_risk}
U_\pi(k)=\mathbb{E}_{\mathbf{Y}^{(k)}}\mathcal{D}\{q_\pi(\cdot\mid\mathbf{Y}^{(k)})\}.
\end{equation}
The corresponding baseline expected posterior loss for a hypothetical sample of size \(k+m(k)\) is
\[U_b(k+m(k))=\mathbb{E}_{\mathbf{Y}^{(k+m(k))}}\mathcal{D}\{q_b(\theta\mid\mathbf{Y}^{(k+m(k))})\}.\]
Then we estimate $m(k)$ by equating these two risks,
\begin{equation}\label{eqn:reimherr_equality}
    U_\pi(k)=U_b(k+m(k)).
\end{equation}
The sample-size adjustment $m(k)$ is interpreted as the contribution of the prior $\pi$ to the posterior $q_\pi$ with $k$ observations, relative to the baseline $\pi_b$.

\begin{figure}[!tp]
    \centering
    \includegraphics[width=\columnwidth]{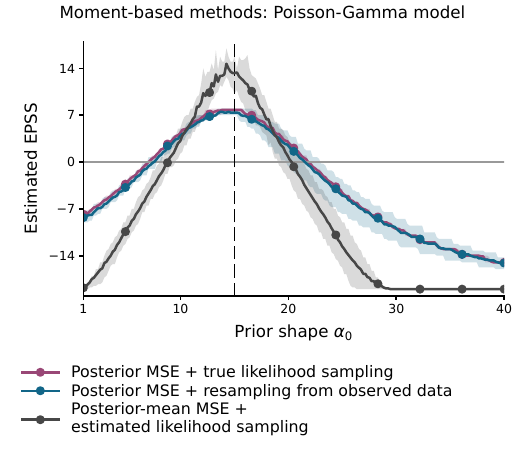}
    \caption{Comparing performances of posterior moment-based methods using posterior MSE (adapted from \citet{reimherr2021prior}) and posterior-mean MSE (following \citet{wiesenfarth2020quantification}). We generate data from Poisson distribution $\text{Poi}(3)$, and fit the Poisson-Gamma model $\text{Poi}(\lambda)$, to the observed data $\mathcal{X}_N$ with sample size $N=20$. We estimate the prior effect of the target $\pi:\lambda\sim\text{Ga}(\alpha_0,5)$ against the Jeffreys baseline prior $\pi_b(\lambda)\propto1/\sqrt{\lambda}$. Multiple replications of the observed sample $\mathcal{X}_N$ are considered to get the mean estimate (bold line in the middle) and the central 50\% region (the lighter-shaded region). The posterior MSE-based method yields similar EPSS estimates when using the true parameter value and when using the baseline posterior mean with empirical resampling, as described in Algorithm~\ref{alg:reimherr_implementation}. The posterior-mean MSE-based method exhibits greater sensitivity to prior-likelihood conflict in this example.}
    \label{fig:moment-based_methods}
\end{figure}

The functional $\mathcal{D}$ evaluates a single posterior distribution. The general definition permits multiple choices for the loss functional $\mathcal{D}$. Possible choices include posterior variance, credible interval length, or posterior mean-squared error (MSE) relative to a fixed reference value. Following \citet{reimherr2021prior}, we use posterior MSE, which incorporates both the posterior mean and variance. The expected posterior MSE is
\begin{align}
    U^{\text{MSE}}_\pi(k)
&=\mathbb{E}_{\mathbf{Y}^{(k)}}\mathbb{E}_{\theta\sim q_\pi(\cdot\mid\mathbf{Y}^{(k)})}\,[(\theta-\theta^\star)^2\mid\mathbf{Y}^{(k)}]\nonumber\\
&=\underbrace{\mathbb{E}_{\mathbf{Y}^{(k)}} \left[\text{Var}_{q_\pi}\,(\theta\mid \mathbf{Y}^{(k)})\right]}_{V_\pi(k)}\nonumber\\
&\hspace{1cm}+\underbrace{\mathbb{E}_{\mathbf{Y}^{(k)}}\left[\left(\mathbb{E}_{q_\pi}(\theta \mid\mathbf{Y}^{(k)})-\theta^\star\right)^2\right]}_{M_\pi^2(k)}.\label{eqn:reimherr_loss}
\end{align}
For a vector-valued posterior target, we replace the squared error by the squared Euclidean norm, so that the posterior MSE is the sum of the coordinate-wise posterior MSEs. If the true parameter value is available, we set it as the reference value $\theta^\star=\theta_{\text{true}}$, and generate the new observations $Y_j$ from the sampling model $f(\cdot\mid\theta_{\text{true}})$. When the true value of $\theta$ is unknown, we replace it with the baseline posterior mean $\widehat{\theta}_b=\mathbb{E}_{\theta\sim q_b(\cdot\mid\mathcal{X}_N)}[\theta\mid\mathcal{X}_N]$ and generate $Y_j$ by resampling with replacement from the observed sample $\mathcal{X}_N$. This plug-in choice of baseline posterior mean as the reference value allows us to incorporate information from the observed sample while avoiding direct dependence on the target prior specification. Algorithm~\ref{alg:reimherr_implementation} summarizes our implementation, which averages the posterior MSE over bootstrap samples before selecting the signed EPSS. Figure~\ref{fig:moment-based_methods} shows how this observed-sample oriented choice produces EPSS estimates similar to those obtained when the true value $\theta_{\text{true}}$ is known.

\begin{figure}[!tp]
    \centering
    \includegraphics[width=\columnwidth]{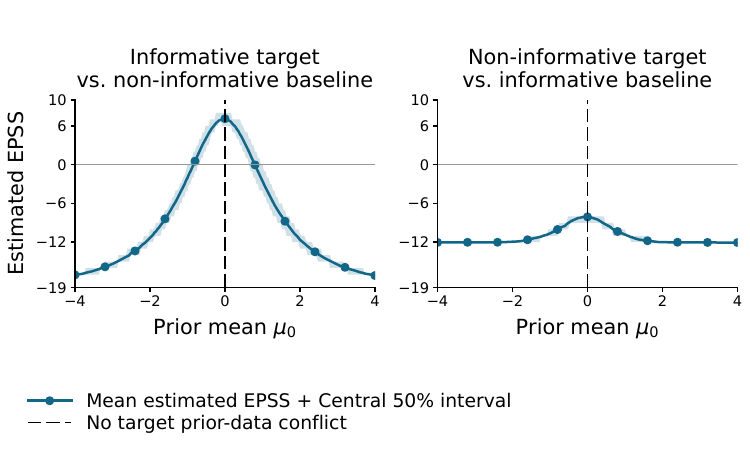}
    \caption{Illustrating the interpretation of signed EPSS estimates from the posterior MSE-based method in \citep{reimherr2021prior}. In the left panel, we assign an informative prior as the target and a flat prior as the baseline; on the right panel we have swapped the priors. When the target is more informative than the baseline, a negative EPSS estimate may indicate prior-likelihood conflict. But if the target is less informative than the baseline, it can be negative too. Hence, we should not look at the estimated EPSS as a single value; instead we should consider a range of hyperparameters and observe the variation of the estimated EPSS before drawing conclusions about prior-likelihood conflict. For this figure, we fix the data-generating distribution $\mathcal{N}(0,1)$, and we fit the Gaussian-mean model $\mathcal{N}(\mu,1)$, with known variance, to the observed data $\mathcal{X}_N$, with sample size $N=20$. We estimate the prior effect of target $\pi:\mu\sim\mathcal{N}(\mu_0,0.2)$ against the non-informative baseline $\pi_b(\mu)\propto1$. Multiple replications of the observed sample $\mathcal{X}_N$ are taken to get the mean estimate (bold line in the middle) and the central 50\% region (the light-shaded region).}
    \label{fig:reimherr_comparison}
\end{figure}

The number of hypothetical observations $m$ required to match the posterior risks in \eqref{eqn:reimherr_equality} is not restricted to positive values. Allowing signed EPSS estimates is useful for assessing prior-likelihood mismatch. In the presence of prior-likelihood conflict, the target prior may shift the posterior mean away from the reference value $\theta^\star$. If the increase in squared error outweighs the reduction in posterior variance, the expected posterior MSE under the target prior increases relative to the baseline. This can yield a negative EPSS estimate. It is important to note that a negative EPSS estimate may also arise when the baseline prior is more informative than the target prior. Thus, a negative EPSS estimate alone does not establish prior-likelihood mismatch. Instead, we should evaluate EPSS of a family of target priors over a range of hyperparameter values to understand how the estimated EPSS changes with prior specification. In Figure~\ref{fig:reimherr_comparison}, we have shown how a method based on posterior risk can yield similar negative EPSS estimates in different settings.

For the finite-sample procedure, \citet{reimherr2021prior} express the empirical risk as an average over all subsamples of size $k$ and use bootstrap resampling in their numerical experiments. In our implementation, we fix the target sample size at $k=N$ to assess prior impact at the observed sample size. We minimize the absolute difference between the target and baseline risk estimates over a finite set of signed sample-size adjustments $\mathcal M$,
\begin{equation}\label{eqn:reimherr_obj}
\widehat{\mathrm{EPSS}}^{\mathrm{RH}}_{\mathrm{emp}}
    = \underset{m\in\mathcal{M}}{\arg\min}\,
      \left|\widehat{U}_\pi^{\text{MSE}}(N)-\widehat{U}_b^{\text{MSE}}(N+m)\right|.
\end{equation}
The candidate set $\mathcal{M}$ is chosen so that all required posterior moments exist. For comparability across the moment-based methods in Figures~\ref{fig:moment-based_methods} and~\ref{fig:reimherr_comparison}, we restrict the search to $-N<m<N$.

The use of the baseline posterior mean as the reference value is motivated by the methodology used in \cite{wiesenfarth2020quantification}. The expected mean square error described in \eqref{eqn:reimherr_loss} can be viewed as a sum of two expectations involving both the first and second moments of the posterior distributions. \citet{wiesenfarth2020quantification} redefine the information quantification by choosing the MSE of the posterior mean around the reference value,
\begin{align}\label{eqn:wiesenfarth_loss}
    U_\pi^{\text{WF}}(k)
&={\mathbb{E}_{\mathbf{Y}^{(k)}}\left[\left(\mathbb{E}_{\theta\sim q_\pi(\cdot\mid\mathbf{Y}^{(k)})}[\theta]-\widehat{\theta}_b\right)^2\right]},
\end{align}
where $\widehat{\theta}_b=\mathbb{E}_{\theta\sim q_b}[\,\theta\mid\mathcal{X}_N]$ is the baseline posterior mean and $Y_j\stackrel{iid}{\sim}f(\cdot\mid\widehat{\theta}_b)$. This method is developed for applications in clinical trial design. The loss $U_\pi^{\text{WF}}$ relates to the second term $M_\pi^2$ of the posterior loss in \eqref{eqn:reimherr_loss}. This choice makes the estimated EPSS more sensitive to the prior-likelihood conflict, by prioritizing the squared-error loss for the posterior mean. To estimate the EPSS, the authors vary the count of the simulated samples on the target posterior,
\begin{equation}\label{eqn:wiesenfarth_obj}
\widehat{\mathrm{EPSS}}^{\mathrm{WF}}
=\underset{m\in\mathcal{M}}{\arg\min}
\left|\widehat U_\pi^{\mathrm{WF}}(N-m)
      -\widehat U_b^{\mathrm{WF}}(N)\right|.
\end{equation}
Thus, the fewer observations required under the target prior to match the baseline risk, the larger the estimated EPSS.Figure~\ref{fig:moment-based_methods} compares the performance of the two posterior moment-based methods. 

\begin{algorithm}[!tbp]
\caption{Moment-based posterior MSE matching EPSS}
\label{alg:reimherr_implementation}
{\raggedright\noindent\textbf{Input:} Observed sample size $N$, observed data $\mathcal{X}_N$, target prior $\pi$, baseline prior $\pi_b$, number of replications $R$, and candidate signed sample-size adjustments $\mathcal{M}$ such that all required posterior distributions have finite second moments. \par}
{\raggedright\noindent\textbf{Output:}
$\widehat{\mathrm{EPSS}}^{\mathrm{RH}}_{\mathrm{emp}}$.\par}
\begin{enumerate}[leftmargin=*, labelsep=0.4em]
    \item Fix $\displaystyle\theta^\star\gets\widehat\theta_b=\mathbb E_b[\theta\mid\mathcal{X}_N]$.
    \item For each replication $r=1,\ldots,R$:
    \begin{itemize}[leftmargin=1.3em, labelsep=0.3em]
        \item Generate $\mathbf{Y}_r^{(N)}=\{Y_{r,1},\ldots,Y_{r,N}\}$ by resampling with replacement, 
        $Y_{r,j} \stackrel{\mathrm{iid}}{\sim}\widehat{P}_N=\frac{1}{N}\sum_{i=1}^N\delta_{x_i},\,\,\text{where}\,\, j=1,\cdots,N.$
        \item Calculate the posterior MSE 
        \[U_{\pi,r}(N)=\mathbb{E}_{\theta\sim q_\pi(\theta\mid\mathbf{Y}_r^{(N)})} \left[(\theta-\theta^\star)^2\mid\mathbf{Y}_r^{(N)}\right].\]
    \end{itemize}
    \item Compute $\widehat U_\pi(N)=\frac{1}{R}\sum_{r=1}^{R}U_{\pi,r}(N)$.
    \item For each $m\in\mathcal{M}$:
    \begin{enumerate}[leftmargin=1.3em, labelsep=0.3em]
        \item For each replication $r=1,\ldots,R$:
        \begin{itemize}[leftmargin=1.3em, labelsep=0.3em]
            \item Generate $\widetilde{\mathbf{Y}}_r^{(N+m)}=\{\widetilde{Y}_{r,1},\ldots,\widetilde{Y}_{r,N+m}\}$ by resampling from the observed sample $\mathcal{X}_N$,
            \[\begin{gathered}\widetilde{Y}_{r,j'} \stackrel{\mathrm{iid}}{\sim}\widehat{P}_N=\frac{1}{N}\sum_{i=1}^N\delta_{x_i},\,\text{where}\,\,j'=1,\ldots,N+m.\end{gathered}\]
            \item  Calculate the posterior MSE
            \begin{equation*}
                \hspace{-0.5cm}U_{b,r}(N+m)=\mathbb{E}_{\theta\sim q_b(\theta\mid\widetilde{\mathbf{Y}}_r^{(N+m)})}\left[(\theta-\theta^\star)^2\mid\widetilde{\mathbf{Y}}_r^{(N+m)}\right].
            \end{equation*}
        \end{itemize}
        \item Take the average
        \[\widehat{U}_b(N+m)=\frac{1}{R}\sum_{r=1}^R U_{b,r}(N+m).\]
    \end{enumerate}
    \item Minimize
    \[\widehat{\mathrm{EPSS}}^{\text{RH}}_{\text{emp}}
    =\underset{m\in\mathcal{M}}{\arg\min}\,\,\left|\widehat{U}_\pi(N)-\widehat{U}_b(N+m)\right|.\]
    In the event of a tie, select the minimizer with the smallest absolute value. If two equally close minimizers of opposite signs remain, report zero.
\end{enumerate}
\par\smallskip
{\footnotesize\raggedright\textit{Note:} This algorithm describes our adapted implementation of the method of \citet{reimherr2021prior}.\par}
\end{algorithm}

In both moment-based matching methods, we are required to estimate the first and second posterior moments of the parameter $\theta$. If the closed-form expression for posterior moments are unavailable, estimating them by Monte Carlo can be time-consuming. Also, the relevant posterior distributions should have finite posterior moments. Often we encounter non-finite posterior moments when the baseline is non-informative or improper. In such situations, we may use an $\varepsilon$-informative prior as a baseline, or switch to a truncated version; see Remark~\ref{rmk:epsilon-prior_definition}.

Even when the required posterior moments are available, matching posterior risks does not imply that the posteriors themselves agree. The corresponding moment-based loss functions can be non-injective, meaning two priors with different effects on the posterior can have equal loss. A prior with zero impact relative to the baseline does not imply a zero-information prior.
\[U^{\text{MSE}}_{\pi}(k)=U_{b}^{\text{MSE}}(k)\quad\not\Rightarrow\quad
q_{\pi}(\cdot\mid\mathcal{X}_k)
=q_{b}(\cdot\mid\mathcal{X}_k).\]
\cite{reimherr2021prior} explicitly acknowledge this distinction through their zero-impact prior example. For this reason, a distance-based loss function between two posterior distributions comparing the full distributions can be more appropriate. The next subsection discusses two observed sample-based EPSS estimation procedures that use 2-Wasserstein distance and KL divergence as discrepancy measures for directly comparing two posterior distributions.

\subsection{Posterior Distribution Matching}\label{sec:methodology-observed_data}

Moment-based matching uses posterior summaries. Posterior distribution matching compares the distributions directly. For distributional comparison, using KL divergence or Wasserstein distance has shown promising results. \citet{lin2007information} use posterior distribution matching to quantify the information contained in an observed sample under one statistical model in terms of an equivalent virtual sample under another model. Let $q_1(\theta\mid\mathcal{X}_N)$ be the posterior distribution under the first model based on the observed sample $\mathcal{X}_N$. For a given sample size $m$, they seek a virtual dataset $\mathbf{y}^{(m)}$ under the second model whose posterior distribution is closest to the observed-data posterior in Kullback-Leibler divergence. The optimal virtual dataset and its sample size are obtained by minimizing the KL divergence
\begin{equation}\label{eqn:lin_obj}
  \min_{m,\,\mathbf{y}^{(m)}}
    D_{\mathrm{KL}}\!\left[
      q_1(\theta\mid\mathcal{X}_N)
      \,\big\|\,
      q_2(\theta\mid\mathbf{y}^{(m)})
    \right],
\end{equation}
jointly for the virtual dataset and its sample size. If the virtual dataset $\mathbf{Y}^{(m)}$ is simulated from the predictive distribution under the second model $p_2$, then the expected divergence is minimized over the sample size.
\begin{equation}\label{eqn:lin_obj_expected}
  \min_{k}\,\mathbb{E}_{\mathbf{Y}^{(k)}\sim p_2}
    D_{\mathrm{KL}}\!\left[
      q_1(\theta\mid\mathcal{X}_N)
      \,\big\|\,
      q_2(\theta\mid\mathbf{Y}^{(k)})
    \right],
\end{equation}
where the expectation is over virtual samples generated from the predictive distribution corresponding to the second model. The optimal virtual sample under the second model provides information about $\theta$ comparable to that contained in the observed sample under the first model.

The validity of this methodology is justified through asymptotic behavior, which assumes normality for large sample size to quantify information contained in the posterior. Instead of optimizing the loss over sample space, we prefer optimization over the sample size for our implementation of EPSS estimation, while we retain the same sampling model and compare posteriors obtained under the target and baseline priors. Specifically, we compare the baseline posterior conditioned on the observed sample $\mathcal{X}_N$ to the target posterior conditioned on the virtual sample $\mathbf{Y}^{(N-m)}$. For each candidate $m$, the expected divergence will be
\begin{equation}\label{eqn:lin_obj_new}
\mathbb{E}_{\mathbf{Y}^{(N-m)}\sim p_b(\cdot\mid\mathcal{X}_N)}
  \left[
    D_{\mathrm{KL}}\!\left(
      q_b(\cdot\mid\mathcal{X}_N)
      \,\big\|\,
      q_\pi(\cdot\mid\mathbf{Y}^{(N-m)})
    \right)
  \right].
\end{equation}
The virtual observations $Y_j$'s are accordingly generated from the baseline posterior predictive distribution  $p_b(\cdot\mid\mathcal{X}_N)$. We choose conditioning of the target posterior distribution on the simulated dataset $\mathbf{Y}^{(N-m)}$, because it removes the complication due to improper posteriors. By varying the sample size on the target posterior distribution, for any integer value of $m\le N$, the candidate posterior distributions remain proper.

\begin{figure*}[!tbp]
\centering
\includegraphics[width=\linewidth]{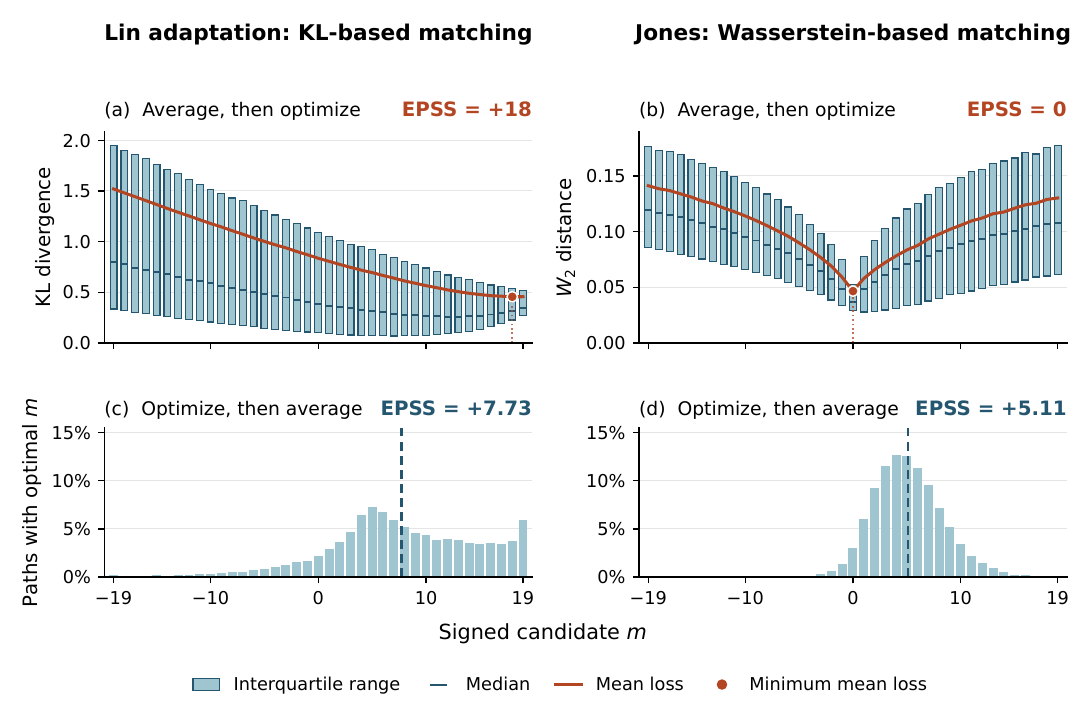}
\caption{Order of averaging and optimization in KL-based (left) and Wasserstein-based (right) posterior matching. We generate 50 datasets of size 20 from $\mathcal N(0,1)$ with known unit variance, a flat baseline prior for $\mu$, and a target prior $\mu\sim\mathcal N(0,0.2)$. Each dataset contributes 500 posterior predictive paths. Top: average, then optimize. At each signed candidate $m$, the box shows the interquartile range of loss across all 25,000 paths and the horizontal bar marks the median. The red curve shows the mean loss; the dot marks its minimum. Bottom: optimize, then average. Bars show the proportion of paths on which each $m$ is optimal; the dashed line marks the mean of the pathwise optima.}
\label{fig:aggregation-order}
\end{figure*}

For a simulated virtual sample, \citet{lin2007information} averages the KL divergence between two competing posteriors in \eqref{eqn:lin_obj_new} by simulating multiple batches of hypothetical samples $\mathbf{Y}^{(m)}$; then the optimization over sample sizes $\mathcal{M}$ is applied to the average. The authors mention that the optimization for this expected divergence would produce the optimum at the extremities. In our simulation studies for small-sample examples, we observe that considering the sample size optimization based on a single hypothetical sample works better for distribution matching. We demonstrate this behavior in Figure~\ref{fig:aggregation-order} for small-sample setting. In panels (a) and (c) for KL-based matching, the path-wise selections average to $+7.73$, whereas the mean divergence is smallest at $m=+18$. Hence, we update the procedure by optimizing the KL divergence based on one sampling path,
\begin{align}
    \text{ess}_{\text{adapt}}=\underset{m\in\mathcal{M}}{\arg\min}\,
    D_{\mathrm{KL}}\!\left(
      q_b(\cdot\mid\mathcal{X}_N)
      \,\big\|\,
      q_\pi(\cdot\mid\mathbf{Y}^{(N-m)})
    \right).\nonumber
\end{align}

An alternative approach is to generate hypothetical observations independently from $f(\cdot\mid\widehat{\theta}_b)$, where $\widehat{\theta}_b$ is a plug-in estimate obtained from the baseline posterior. However, as discussed by \citet{bayarri2007rejoinder}, plug-in prediction ignores uncertainty in parameter estimation and leads to a more concentrated predictive distribution. To account for uncertainty from sampling of $\theta^{(s)}$, we first draw $\theta^{(s)}$ from $q_b(\cdot\mid\mathcal{X}_N)$ then generate the hypothetical sample from $f(\cdot\mid\theta^{(s)})$,
\[\theta^{(s)}\sim q_b(\cdot\mid\mathcal{X}_N),\qquad
Y_j^{(s)}\mid\theta^{(s)}\overset{\mathrm{iid}}{\sim}f(\cdot\mid\theta^{(s)}).\]
For each candidate $m$, we use the first $N-m$ observations $\mathbf{Y}^{(N-m)}$ from the same predictive path to evaluate the KL divergence. We obtain an EPSS estimate $\widehat{e}^{(s)}$ for each path and average these estimates over $S$ independent replications,
\begin{align}
\widehat{\text{EPSS}}^{\text{Lin}}_{\text{adapt}}
=\frac{1}{S}\sum_{s=1}^S\widehat{e}^{(s)}.
\end{align}
Algorithm~\ref{alg:lin_predictive_kl} summarizes the full procedure for estimating EPSS by KL-based posterior matching. In Figure~\ref{fig:poisson_comparison} panel (c), we have shown that for the Poisson-gamma model the estimated EPSS is sensitive to the prior-likelihood conflict and estimates a higher EPSS value while the conflict is lower.

\begin{algorithm}[!tbp]
\caption{KL-based posterior matching EPSS}
\label{alg:lin_predictive_kl}
{\raggedright\noindent\textbf{Input:} Observed sample size $N$, observed data $\mathcal{X}_N$, sampling model $f(\cdot\mid\theta)$, target prior $\pi$, baseline prior $\pi_b$, number of posterior-predictive replications $S$, EPSS candidate $\mathcal{M}=\{m\in\mathbb{Z}:-N<m<N\}$.\par}
{\raggedright\noindent\textbf{Output:}
$\widehat{\mathrm{EPSS}}^{\mathrm{Lin}}_{\mathrm{adapt}}=\frac{1}{S}\sum_{s=1}^Se_s$.\par}
\begin{enumerate}[leftmargin=*, labelsep=0.4em]
    \item Obtain the baseline posterior using the observed data, $q_b(\theta\mid\mathcal{X}_N)$.
    \item For each $m\in\mathcal{M}$, the corresponding predictive sample size is $N-m$. Require the baseline posterior and all target posteriors used below to be proper.
    \item \textbf{For each} $s=1,\ldots,S$:
    \begin{enumerate}[leftmargin=1.3em, labelsep=0.3em]
        \item Draw a parameter value from the baseline posterior:
        \[\theta_s^\star\sim q_b(\cdot\mid\mathcal{X}_N).\]
        \item Conditional on $\theta_s^\star$, generate a predictive sequence: \[Y_{s,1},\ldots,Y_{s,2N-1}\overset{\mathrm{iid}}{\sim}f(\cdot\mid\theta_s^\star).\]
        \item \textbf{For each} $m\in\mathcal{M}$:
        \begin{enumerate}[leftmargin=1.3em, labelsep=0.3em]
            \item Take the first $N-m$ predictive observations from the generated sequence: $\mathbf{Y}_s^{(N-m)}=(Y_{s,1},\ldots,Y_{s,N-m})$.
            \item Obtain the KL divergence:
            \begin{align*}
                d_{s,m} &\gets
                D_{\mathrm{KL}}\!\left(
                    q_b(\cdot\mid\mathcal{X}_N)
                    \,\|\,
                    q_{\pi}
                    (\cdot\mid\mathbf{Y}_s^{(N-m)})
                \right).
            \end{align*}
        \end{enumerate}
    \item Minimize the KL divergence over candidate EPSS values. In the event of a tie, select the minimizer with the smallest absolute value. If two equally close minimizers of opposite signs remain, report zero.
    \[e_s
    =\underset{m\in\mathcal{M}}{\arg\min}\;d_{s,m}.\]
    \end{enumerate}
\end{enumerate}
\par\smallskip
{\footnotesize\raggedright\textit{Note:} This algorithm describes our adapted implementation of the method of \citet{lin2007information}.\par}
\end{algorithm}

When both normalized posterior densities are readily available, the KL divergence for a given simulated dataset can be estimated directly by Monte Carlo averaging under the baseline posterior. If only posterior draws or unnormalized densities are available, additional computation, such as density ratio estimation, may be required to evaluate the KL divergence. KL divergence is a natural choice of discrepancy measure due to its information-theoretic interpretation. However, its numerical estimation can be unstable when the two posterior distributions have limited overlap. Moreover, the KL divergence is infinite whenever the baseline posterior assigns positive probability to a region where the target posterior density vanishes. Independent truncation of the two posterior distributions can therefore yield infinite KL divergence even when their truncation regions partially overlap.

\begin{algorithm}[!tbp]
\caption{Wasserstein-based matching EPSS}
\label{alg:jones_mopess}
{\raggedright\noindent\textbf{Input:} Observed sample size $N$, observed data $\mathcal{X}_N$, sampling model $f(\cdot\mid\theta)$, target prior $\pi$, baseline prior $\pi_b$, number of posterior-predictive replications $S$, candidate augmentation sizes $\mathcal{M}$, e.g. $\{0,\ldots,N\}$.\par}
{\raggedright\noindent\textbf{Output:} $\widehat{\mathrm{mOPESS}}$\par}
\begin{enumerate}[leftmargin=*, labelsep=0.4em]
    \item Fix the observed-data posteriors $P=q_\pi(\cdot\mid\mathcal{X}_N)$, $Q=q_b(\cdot\mid\mathcal{X}_N)$. 
    \item \textbf{For each} $s=1,\ldots,S$:
    \begin{enumerate}[leftmargin=1.3em, labelsep=0.3em]
        \item Draw one parameter vector $\theta_s^\star\sim P$ from the full
        target posterior. Use this draw for both directions and all candidate sizes.
        \item For each $m\in\mathcal{M}$, generate two samples
        $\mathbf{Y}^+_{s,m}$ and $\mathbf{Y}^-_{s,m}$, each of $m$ new
        observations from the sampling model given $\theta_s^\star$.
        Conditional on this draw, generate fresh samples independently for
        every size and direction; do not reuse prefixes.
        \item Augment the baseline side for the positive direction and
        the target side for the negative direction. For each $m$, compute
        \begin{align*}
          w_s(m) &= W_2\bigl(q_b(\cdot\mid\mathcal{X}_N,\mathbf{Y}^+_{s,m}),\,P\bigr),\\
          \widetilde w_s(m) &= W_2\bigl(q_\pi(\cdot\mid\mathcal{X}_N,\mathbf{Y}^-_{s,m}),\,Q\bigr).
        \end{align*}
        \item Let $m_+$ and $m_-$ be the smallest minimizers of $w_s(m)$
        and $\widetilde w_s(m)$, respectively. Record the signed EPSS:
        \begin{equation}\label{eqn:Jones_eqn}
          e_s =
          \begin{cases}
            m_+, & w_s(m_+)\leq \widetilde w_s(m_-),\\
            -m_-, & \text{otherwise}.
          \end{cases}
        \end{equation}
    \end{enumerate}
    \item Return $\widehat{\mathrm{mOPESS}}=S^{-1}\sum_{s=1}^S e_s$, the mean of the signed EPSS values selected within replications.
\end{enumerate}
\par\smallskip
{\footnotesize\raggedright
\textit{Note:} This algorithm follows the procedure of \citet{jones2022}.\par}
\end{algorithm}

\citet{jones2022} quantify the observed prior impact by minimizing the 2-Wasserstein distance between two candidate posterior distributions, where both are conditioned on the full observed sample $\mathcal{X}_N$. A distinctive feature of the method of \citet{jones2022} is its two-arm formulation. The two-arm design allows the priors to be compared directly, without specifying in advance which side is less informative. It augments the observed sample with hypothetical observations under each prior separately and compares them with the posterior distribution under the competing prior in each arm. One side compares $q_\pi(\theta\mid\mathcal{X}_N)$ and $q_b(\theta\mid\mathcal{X}_N,\mathbf{Y}^{(m)})$, the other side compares  $q_\pi(\theta\mid\mathcal{X}_N,\mathbf{Y}^{(m)})$ and $q_b(\theta\mid\mathcal{X}_N)$. By augmenting one side at a time while retaining $\mathcal{X}_N$ on both sides, the method assesses how the target prior affects posterior inference for the dataset actually observed. To estimate EPSS, the method combines both directions of sample augmentation and chooses the one that gives the closest match. Finally, the optimal sample size is averaged across multiple replications, which they call the mOPESS. We summarize the complete method in Algorithm~\ref{alg:jones_mopess}.

For a fixed observed dataset, the number of additional observations needed to achieve the closest posterior match depends on the future observations that might be collected. The resulting distribution of signed EPSS values therefore reflects uncertainty about these future observations. \citet{jones2022} summarize this distribution by its mean.

Figure~\ref{fig:aggregation-order} illustrates how the order of optimization and averaging affects EPSS estimates by pooling predictive paths across 50 Gaussian datasets. For Wasserstein-based matching, the signed sample sizes selected on individual paths average to $+5.11$ observations (panel~(d)), which aligns with the nominal EPSS of $5$ in this example. Yet if one augmentation size and direction must be chosen for all paths, adding no observations gives the smallest mean distance (panel~(b)). 

Suppose two researchers analyze the same data using different priors. The two-arm design lets them compare their priors directly, without assuming that either is noninformative or introducing a third prior as a common baseline. However, they must still choose a target prior, whose posterior predictive distribution supplies the hypothetical observations for both arms. In the Gaussian example at $\mu_0=1.3$, the mean Wasserstein-based EPSS is about $+8.1$ observations when the normal prior is the target and the flat prior is the baseline, but is close to zero ($-0.4$) when their roles are reversed (Figure~\ref{fig:prior-swap}, left). Thus, interchanging the target and baseline priors need not simply reverse the sign of the estimated EPSS.

The 2-Wasserstein distance can be estimated directly from posterior draws, even when the posteriors have no Lebesgue densities. This avoids the need to evaluate a density ratio when computing the KL divergence directly. Comparing panels (c) and (d) of Figure~\ref{fig:aggregation-order}, we observe that the Wasserstein-based procedure produces less dispersed path-wise EPSS estimates than the KL-based procedure in this Gaussian example. It can also accommodate distributions with non-overlapping supports, subject to the relevant moment conditions \citep{arjovsky2017wasserstein,peyre2019computational}. Hence, we can use truncated densities with a Wasserstein-based method to avoid sensitivity to tail behavior of the posterior distributions. Closed-form expressions for the 2-Wasserstein distance are available for only a few families of distributions, and computing it numerically for each candidate posterior pair can be costly, especially for multivariate targets. For the bivariate targets in our study, we use the sliced 2-Wasserstein distance. Its numerical approximation depends on the choice of projection directions, and using $K_P$ directions requires $K_P$ one-dimensional quantile comparisons per posterior pair (Section~\ref{sec:computational-cost}).

Both KL divergence and Wasserstein distance compare posterior distributions over the entire parameter space. For the practical purpose of estimating prior contribution and sensitivity towards prior-likelihood conflict, we are particularly interested in regions where the posterior probability is concentrated. In the next section, we propose a method that compares two posterior distributions by evaluating the probability each assigns to a credible region of the other. We consider both central credible regions and highest posterior density regions.

\section{Coverage-Based Posterior Matching}\label{sec:coverage_probability}

We propose estimating EPSS by matching posterior distributions through their credible regions. The method compares the probabilities that each posterior assigns to a credible region of the other. To express this match in units of observations, we retain the two-arm comparison of \citet{jones2022} but sequentially remove observed units from one side while holding the other at the full sample size.

We first define the coverage probabilities of both distributions. Let $P$ and $Q$ denote two posterior distributions for the parameter $\theta$, and let $\mathcal{C}_c(P)$ and $\mathcal{C}_c(Q)$ be credible regions of posterior probability $c=1-\alpha$. The credible regions may be central regions or highest density regions, depending on the inferential objective. Highest density regions for continuous distributions are defined in Remark~\ref{rmk:alpha_truncation}. Each posterior assigns probability $c$ to its own region. We assess agreement by evaluating the probability that each posterior assigns to the other’s credible region. We call these quantities the reciprocal coverage probabilities.
\begin{align*}
    r_1 &= P\{\mathcal{C}_c(Q)\}
         = \mathbb{P}_{\theta\sim P}\{\theta\in \mathcal{C}_c(Q)\},\\
    r_2 &= Q\{\mathcal{C}_c(P)\}
         = \mathbb{P}_{\theta\sim Q}\{\theta\in \mathcal{C}_c(P)\}.
\end{align*}

We combine the reciprocal coverage probabilities into a loss that measures their agreement and proximity to the nominal level $c$. Both reciprocal coverage probabilities are needed to assess agreement. If the central interval under $P$ lies inside a much wider interval under $Q$, then $P$ may assign high probability to $Q$’s interval while $Q$ assigns little probability to $P$’s interval. Agreement between the two coverage probabilities alone is also insufficient, since two well-separated posterior distributions may assign equally small probabilities to each other's credible regions. We therefore define the coverage loss as
\begin{equation}\label{eq:cp-loss}
L_c(P,Q)
=(r_1-r_2)^2+\bigl[c-\min\{r_1,r_2\}\bigr]^2.
\end{equation}

The loss accommodates a trade-off between agreement of the reciprocal coverage probabilities and their individual proximity to the maximum coverage level. The first term penalizes disagreement between the reciprocal coverages, while the second penalizes deviations of the smaller coverage from the nominal level $c$. A smaller loss indicates a closer match in reciprocal coverage at the chosen level. The loss is zero precisely when \(r_1=r_2=c\), but this does not imply equality of the posterior distributions. For example, two posteriors with the same central 95\% interval have reciprocal coverages equal to \(0.95\), even if their densities differ within or outside that interval. For a fixed region, a draw outside it contributes zero to its estimated coverage, regardless of its distance from the region. The criterion is therefore suited to comparisons focused on selected credible regions. Reciprocal coverage remains well defined for disjoint credible regions, although very small coverages can make candidate comparisons difficult to distinguish.

We use this loss to determine which deletion size and direction give the best match. Each deletion path specifies a random order in which the observed units are removed without replacement. For each deletion size $k$, we evaluate the loss in both deletion arms using the same retained subset. We compare the subset-based target posterior with the full-data baseline posterior, and the subset-based baseline posterior with the full-data target posterior. At zero deletion, both posteriors are based on the full observed data. We select a signed deletion size on each path according to the minimum losses in the two arms, then average these selections to estimate EPSS.

Each deletion path, read in reverse, represents a possible collection order of the observed units. When the target-deletion arm has the smaller minimum loss at size $k$, the target-prior analysis achieves the selected match using $N-k$ observations, giving a pathwise EPSS of $+k$. A selection in the baseline-deletion arm gives $-k$. If several candidates attain the minimum loss, we select the smallest deletion size among them. If both arms remain tied at that size, we assign a pathwise EPSS of zero. Randomizing the deletion order gives a distribution of signed EPSS values for the observed dataset. As in \citet{jones2022}, we report its mean. Their mean averages over possible future observations; ours averages over possible collection orders of the observations already in hand. Algorithm~\ref{alg:cpess} summarizes the procedure.

\begin{algorithm}[!tbp]
\caption{Coverage-based matching EPSS}
\label{alg:cpess}
{\raggedright\noindent\textbf{Input:} Observed data $\mathcal{X}_N$ of size $N$, sampling model $f(\cdot\mid\theta)$, target prior $\pi$, baseline prior $\pi_b$, credible-region rule $\mathcal{C}_c$ at level $c=1-\alpha$, number of deletion paths $S$, and the set of candidate deletion sizes $\mathcal{M}\subseteq\{0,\ldots,N\}$ containing $0$. Every deletion size in $\mathcal{M}$ must yield proper posteriors and well-defined credible regions for every subset evaluated.\par}
{\raggedright\noindent\textbf{Output:} $\widehat{\mathrm{EPSS}}$.\par}
\begin{enumerate}[leftmargin=*, labelsep=0.4em]
    \item Fit the full-data posteriors $P=q_\pi(\cdot\mid\mathcal{X}_N)$ and $Q=q_b(\cdot\mid\mathcal{X}_N)$ and compute $L_c(P,Q)$ once. For each posterior pair, use Algorithm~\ref{alg:reciprocal-coverage} to estimate the reciprocal coverages from draws when needed, then evaluate the loss in \eqref{eq:cp-loss}.

    \item \textbf{For each} $s=1,\ldots,S$:
    \begin{enumerate}[leftmargin=1.3em, labelsep=0.3em]
        \item Draw a uniformly random ordering of the $N$ observed units. For each $k\in\mathcal{M}$, let $\mathcal{X}_{s,-k}$ be the data remaining after deleting the first $k$ units in this order. Thus $\mathcal{X}_{s,-0}=\mathcal{X}_N$, and the retained subsets are nested along the path.

        \item Set $d_s(0)=\widetilde d_s(0)=L_c(P,Q)$. For each positive $k\in\mathcal{M}$, delete from the target side for $d_s(k)$ and from the baseline side for $\widetilde d_s(k)$, using the same retained subset:
        \begin{align*}
            d_s(k) &= L_c\bigl(q_\pi(\cdot\mid\mathcal{X}_{s,-k}),\,Q\bigr),\\
            \widetilde d_s(k) &= L_c\bigl(P,\,q_b(\cdot\mid\mathcal{X}_{s,-k})\bigr).
        \end{align*}

        \item Let $k_s$ be the smallest deletion size attaining
        the minimum loss across both arms and all candidate sizes.
        Set
        \[
        e_s=
        \begin{cases}
        +k_s, & d_s(k_s)<\widetilde d_s(k_s),\\
        -k_s, & d_s(k_s)>\widetilde d_s(k_s),\\
        0,    & d_s(k_s)=\widetilde d_s(k_s).
        \end{cases}
        \]
    \end{enumerate}
    \item Return $\widehat{\mathrm{EPSS}}=S^{-1}\sum_{s=1}^S e_s$, the mean signed EPSS across deletion paths.
\end{enumerate}
\end{algorithm}

\begin{figure}[!tbp]
\centering
\includegraphics[width=\columnwidth]{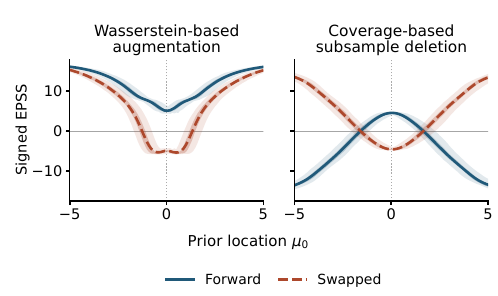}
\caption{Effect of interchanging the target and baseline priors in the Gaussian mean example. The forward comparison uses a flat baseline prior and a target prior $\mathcal{N}(\mu_0,0.2)$. Solid and dashed curves show the mean EPSS before and after interchanging the priors, respectively, across 50 datasets of size 20 generated from $\mathcal{N}(0,1)$ with known unit variance. Dark and light bands show the pointwise interquartile and central 95\% ranges of the dataset-level EPSS estimates, respectively. Vertical dotted lines mark the generating mean. For coverage-based deletion, the two curves are reflections
of each other about zero.}
\label{fig:prior-swap}
\end{figure}

Returning to the comparison between two researchers' priors discussed in Section~\ref{sec:methodology-observed_data}, suppose each takes their own prior as the target. In Wasserstein-based augmentation, this choice changes the distribution of the future observations. In coverage-based deletion, the observed data and the retained subsets stay the same; interchanging the priors simply exchanges the two arms.
To make this explicit, write \(d_s(k;\pi,\pi_b)\) and \(\widetilde d_s(k;\pi,\pi_b)\) for the losses in Algorithm~\ref{alg:cpess}, with the target prior listed first. By symmetry of the coverage loss,
\[
d_s(k;\pi,\pi_b)=\widetilde d_s(k;\pi_b,\pi).
\]
With the same deletion paths, candidate set and symmetric tie rule, the selected EPSS therefore changes sign on every path while retaining its magnitude. Consequently,
\[
\widehat{\mathrm{EPSS}}(\pi,\pi_b)
=
-\widehat{\mathrm{EPSS}}(\pi_b,\pi).
\]
To preserve this identity in numerical calculations, we use exact loss evaluations or consistently reuse posterior draws and estimated regions. Figure~\ref{fig:prior-swap} illustrates this distinction. For coverage-based deletion (right), the forward and swapped curves are reflections of each other about zero. The two Wasserstein-based augmentation curves (left) do not have this symmetry.

As discussed in Section~\ref{sec:methodology-posterior_loss}, a negative EPSS alone need not indicate prior-likelihood conflict; the baseline prior may itself be more informative. When the aim is to compare two priors directly, we would like EPSS to express their difference in posterior influence in units of observations. The size of that difference should not depend on which prior is called the baseline. Coverage-based deletion has this property: two researchers can compare their priors without introducing a third prior as a common baseline, and they obtain estimates of equal magnitude and opposite sign when they exchange the target and baseline roles.

When analytic coverage probabilities are unavailable, we estimate reciprocal coverage using posterior draws. The construction of the credible regions determines the additional computation required. We can estimate $r_1$ by the proportion of draws from $P$ that fall in $\mathcal{C}_c(Q)$, and $r_2$ by reversing the roles of $P$ and $Q$. Algorithm~\ref{alg:reciprocal-coverage} summarizes how we estimate both reciprocal coverages from posterior draws for each region rule.

For a given posterior distribution $Q$, let $\theta_Q^{(1)},\ldots,\theta_Q^{(n_Q)}$ be draws from $Q$, and let $q$ denote its density up to a normalizing constant. Rank the posterior density values in decreasing order and let $\widehat t_{Q,c}$ be the value at rank $\lceil cn_Q\rceil$. The estimated HDR is
\[
\widehat{\mathcal C}_c(Q)
=\{\theta:q(\theta)\ge\widehat t_{Q,c}\}.
\]
This region contains at least a proportion $c$ of the draws from $Q$, with ties at the threshold retained. We estimate $r_1$ by the proportion of draws from $P$ satisfying $q(\theta)\ge\widehat t_{Q,c}$. Reversing the roles of $P$ and $Q$ yields an estimate of $r_2$.

For a marginal target, this calculation requires the marginal posterior density. For example, if the target is $\mu$ in a model with unknown variance, retaining the $\mu$ coordinate of each joint draw gives draws from the marginal posterior. Ranking those draws for a marginal HDR, however, requires evaluating
\[
    q_\pi(\mu\mid\mathcal X_N)
    = \int_0^\infty q_\pi(\mu,\sigma^2\mid\mathcal X_N)\,d\sigma^2.
\]
When this integral is unavailable in closed form, an HDR requires numerical integration or density estimation.

In our numerical examples, we use equal-tailed intervals for scalar targets and central rectangles for bivariate targets. A central interval can be obtained directly from the empirical \(\alpha/2\) and \(1-\alpha/2\) quantiles of the marginal draws. For a bivariate target, we use a common tail probability for the two marginal intervals and choose the largest value for which the resulting rectangle contains at least a proportion \(c\) of the joint posterior draws.

\begin{algorithm}[!tbp]
\caption{Estimating reciprocal coverage from posterior draws}
\label{alg:reciprocal-coverage}
{\raggedright\noindent\textbf{Input:} Posterior draws $\theta_1^P,\ldots,\theta_{n_P}^P$
from $P$ and $\theta_1^Q,\ldots,\theta_{n_Q}^Q$ from $Q$,
coverage level $c=1-\alpha$, and a common credible-region rule. For the HDR rule, evaluable posterior densities up to normalizing constants are additionally required.\par}
{\raggedright\noindent\textbf{Output:} Reciprocal coverages $\widehat r_1$ and $\widehat r_2$.\par}
\begin{enumerate}[leftmargin=*, labelsep=0.4em]
    \item Construct $\widehat{\mathcal C}_c(Q)$ from the draws under $Q$ using the chosen rule.
    \begin{itemize}[leftmargin=1.3em, labelsep=0.3em]
        \item \emph{HDR, any dimension.}
        Rank the $n_Q$ draws by decreasing posterior density
        $\tilde q(\theta_i^Q)$, where $\tilde q$ may be unnormalized.
        Let $\widehat t_{Q,c}$ be the density of the draw at rank
        $\lceil c\cdot n_Q\rceil$. Set
        \[
            \widehat{\mathcal C}_c(Q)
            = \{\theta:\tilde q(\theta)\ge \widehat t_{Q,c}\}.
        \]

        \item \emph{Central interval, $d=1$.}
        Use the empirical $\alpha/2$ and $1-\alpha/2$ quantiles
        of the draws as the interval endpoints.

        \item \emph{Central rectangle, $d>1$.}
        For each coordinate, form the interval between its empirical
        $u$ and $1-u$ quantiles. Choose the largest $u\in[0,1/2]$
        for which at least $\lceil c\cdot n_Q\rceil$ of the joint draws
        lie in the resulting rectangle.
    \end{itemize}

    \item Estimate $r_1=P\{\mathcal C_c(Q)\}$ by the fraction
    of draws from $P$ that fall in this region:
    \[
        \widehat r_1
        = \frac{1}{n_P}\sum_{i=1}^{n_P}
          \mathbf{1}\{\theta_i^P\in \widehat{\mathcal C}_c(Q)\}.
    \]

    \item Interchange $P$ and $Q$ in steps 1 and 2 to obtain estimate $\widehat{r}_2$ for
    $r_2=Q\{\mathcal C_c(P)\}$.
\end{enumerate}
\end{algorithm}

\begin{remark}\label{rmk:coverage-invariance}
For continuous posterior distributions, coverage-based matching using equal-tailed intervals or central rectangles is invariant under coordinate-wise strictly monotone transformations. Such transformations preserve membership in the corresponding credible regions and hence both reciprocal coverage probabilities. This property does not generally hold for HDRs, since posterior density rankings can change under reparameterization.
\end{remark}

For both central intervals and central rectangles, the posterior draws used to construct the regions also suffice to estimate their reciprocal coverages. This draw-based calculation avoids the posterior density evaluations used in our direct Monte Carlo calculation of KL divergence. For bivariate targets, it also avoids the repeated projections used in our sliced 2-Wasserstein calculation. Section~\ref{sec:computational-cost} compares the computational costs of these methods. For simplicity, Algorithm~\ref{alg:reciprocal-coverage} assumes equally weighted posterior draws. With importance sampling, empirical probabilities and quantiles are computed using normalized importance weights.

\section{Numerical Examples}
\label{sec:numerical}

We use four examples to examine how prior information can be measured in units of observations. We begin by asking whether decreasing $\epsilon$ makes an $\operatorname{IG}(\epsilon,\epsilon)$ prior less influential, both for the between-school variance in the Eight Schools model and for the observation variance in a Gaussian model. The next two examples examine how EPSS depends on the posterior quantity being matched and its parameterization. The midge wing-length example compares the joint EPSS for $(\mu,\sigma^2)$ with the marginal EPSS for $\mu$, and the Eight Schools example examines the effect of expressing between-school heterogeneity as $\log(\tau/10)$ or as $\tau/10$. Finally, the lupus example compares the information in a slope prior before the outcomes are observed with its effect on inference once they are known.

As discussed in Sections~\ref{sec:methodology-posterior_loss} and~\ref{sec:coverage_probability}, a negative EPSS may arise from prior--likelihood conflict or from the baseline prior being more informative than the target prior. Consequently, the sign of EPSS alone is insufficient to characterize prior influence. We therefore examine EPSS over a range of target prior hyperparameters. Its magnitude relative to the observed sample size shows how much the sample size needs to change to achieve the best match, while its variation across prior specifications helps identify when and how prior influence changes.

We focus on posterior-to-posterior matching because our primary interest is how the choice of prior affects posterior inference for a given dataset. We select one representative method from each of the three posterior-to-posterior matching families in Table~\ref{tab:method-families}. For moment-based matching, we use our adaptation of \citet{reimherr2021prior}. For posterior distribution matching, we use the Wasserstein-based method of \citet{jones2022}. Coverage-based matching (Section~\ref{sec:coverage_probability}) uses central 95\% credible regions. In the logistic regression example, we also report pre-data curvature matching \citep{morita2008determining} to contrast prior-to-posterior with posterior-to-posterior matching. For Eight Schools, we consider the hierarchical extension of \citet{morita2012} in Appendix~B. 

Within each simulation setting, the posterior-matching methods use the same datasets. We conclude this section with a comparison of the computational costs of these methods. Appendix~B also examines the sensitivity of EPSS to the choice of baseline prior.

\subsection{Does the \texorpdfstring{$\operatorname{IG}(\epsilon,\epsilon)$}{IG(epsilon, epsilon)} prior become noninformative as \texorpdfstring{$\epsilon$}{epsilon} decreases?}
\label{sec:merge-ig}

Some well-known non-informative densities with very low hyperparameters can heap information close to the boundary of the parameter space \citet{kerman2011neutral}. For example in multiplicative log-normal model of \cite{das2026calibration}, authors use an inverse-gamma prior on the variance parameter that is intended to be noninformative but places substantial prior mass near zero. \citet{gelman2006prior} notes that an inverse-gamma prior with small hyperparameters can affect inference on a hierarchical variance when the data allow little between-group variation. He suggests a half-$t$ prior on the between-group standard deviation as a weakly informative alternative, particularly when there are few groups. To see whether EPSS captures this sensitivity, we compare two settings: the Eight Schools model, where the variance describes differences in true effects across schools, and a Gaussian model, where it describes variation among individual observations.

The Eight Schools data come from randomized studies of SAT coaching in eight high schools \citep{rubin1981schools}. The estimated coaching effects on verbal scores range from $-3$ to $28$ points, with standard errors of $9$ to $18$ points (see the \hyperref[supp:schools-data]{school-level data in the appendix}). In school $j$, $y_j$ denotes the estimated effect, $s_j$ its reported standard error, and $\theta_j$ the school's true effect. Conditional on the population mean $\mu$ and the between-school standard deviation $\tau$, the schools are independent, with
\[\begin{gathered}
  y_j\mid\theta_j\sim\mathcal{N}(\theta_j,s_j^2),\\
  \theta_j\mid\mu,\tau\sim\mathcal{N}(\mu,\tau^2),\qquad j=1,\ldots,8.
\end{gathered}\]
Integrating out the school effects gives the marginal likelihood for $(\mu,\tau)$,
\[
L(\mu,\tau;y)=\prod_{j=1}^{8}\phi(y_j;\mu,s_j^2+\tau^2),
\]
where $\phi(\,\cdot\,;a,v)$ denotes the normal density with mean $a$ and variance $v$. At $\tau=0$ all schools have the same true effect $\mu$, but their estimates can still differ because $s_j>0$. In the comparison model, $X_1,\ldots,X_{20}$ are independent $\mathcal{N}(\mu,\sigma^2)$ observations: here $\sigma$ describes the spread of the observations themselves. Accordingly, EPSS is measured in schools for the hierarchical model and in individual observations for the Gaussian model. 

Write $s=\tau$ in Eight Schools and $s=\sigma$ in the Gaussian model. In both models, we estimate EPSS on the scale parameter alone, using its marginal posterior under each prior. Here we compare $\pi_\epsilon:s^2\sim\operatorname{IG}(\epsilon,\epsilon)$ with $\pi_b:s\sim\text{half-}t_4(1000)$ and independently assign $\mu\sim{\cal N}(0,25^2)$ under both priors. On the standard-deviation scale, the half-$t_4(1000)$ density is nearly flat over $0\leq s\leq 100$, whereas the density induced by the inverse-gamma prior peaks progressively closer to zero as $\epsilon$ decreases (Figure~\ref{fig:draft-priors}). 

The influence of the inverse-gamma prior depends on the behavior of the likelihood near zero. Under the prior $s^2\sim\operatorname{IG}(\epsilon,\epsilon)$, the induced prior density on the standard deviation has kernel
\[
    \pi_\epsilon(s)\propto
    s^{-2\epsilon-1}\exp(-\epsilon/s^2).
\]
As $\epsilon$ decreases to zero, this kernel converges pointwise to $1/s$ for $s>0$, which is not integrable near zero. In the Gaussian model, the likelihood vanishes exponentially fast as $\sigma$ approaches zero whenever the observations are not all identical, yielding a proper posterior under the limiting prior. In Eight Schools, however, the likelihood remains positive at $\tau=0$ because the school-specific sampling variances $s_j^2$ are positive. Consequently, the limiting prior yields an improper posterior \citep{gelman2006prior}. 

\begin{figure*}[!tp]
\centering
\includegraphics[width=\linewidth]{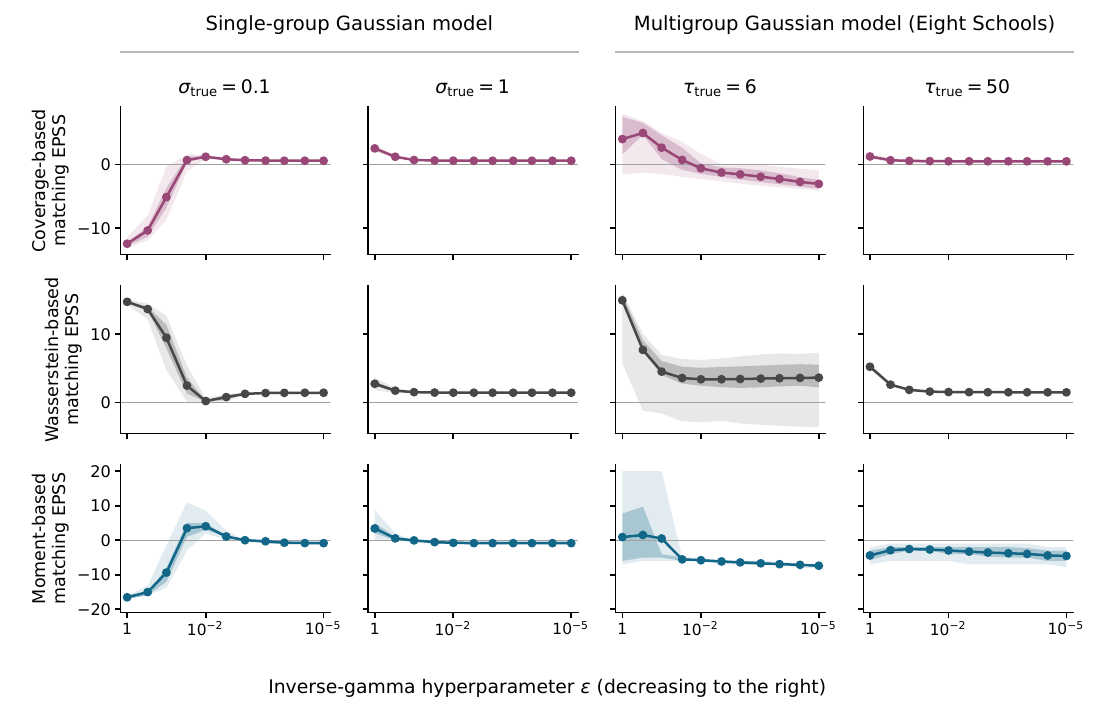}
\caption{EPSS for the inverse-gamma prior relative to the half-$t$ baseline. The left two columns vary the within-group standard deviation $\sigma$ in a single-group Gaussian model; the right two vary the between-school standard deviation $\tau$ in the hierarchical Eight Schools model. Each point is the mean over 50 datasets at one of 11 tested values of $\epsilon$. Dark and light bands give the interquartile and central 95\% empirical ranges. Gray lines mark zero EPSS; vertical scales are shared within rows.}
\label{fig:draft-epss}
\end{figure*}

For each setting in Figure~\ref{fig:draft-epss}, we generate 50 independent datasets and evaluate all three methods on the same datasets at 11 values of $\epsilon$ ranging from $10^{-5}$ to $1$. In the Gaussian model, we set $\mu_{\rm true}=0$ and $\sigma_{\rm true}\in\{0.1,1\}$. Despite the tenfold difference in the generating standard deviations, the mean EPSS approaches nearly the same small plateau within each method, although smaller $\epsilon$ is needed to reach it when $\sigma_{\rm true}=0.1$.

In Eight Schools, we simulate school effects at $\mu_{\rm true}=8$ and $\tau_{\rm true}\in\{6,50\}$, retaining the observed school-specific standard errors. When $\tau_{\rm true}=50$, coverage- and Wasserstein-based EPSS also level off at relatively small values. At this level of heterogeneity, the differences among schools generally provide strong evidence against values of $\tau$ near zero, limiting the influence of changes in the prior density near the boundary. Moment-based EPSS, however, continues to decrease and shows greater variability across datasets. Even under substantial heterogeneity, bootstrap samples of eight schools can exhibit little between-school variation, making their posterior MSE particularly sensitive to the prior behavior near zero.

When $\tau_{\rm true}=6$, the data are more compatible with near-zero heterogeneity. As $\epsilon$ decreases below $0.01$, mean coverage- and moment-based EPSS become increasingly negative, whereas mean Wasserstein-based EPSS rises modestly. At $\epsilon=10^{-5}$, the mean EPSS estimates are $-3.04$, $+3.65$ and $-7.38$ schools for coverage-, Wasserstein- and moment-based matching, respectively. Although the three methods disagree on the direction of the sample-size adjustment, all three estimates are substantial in magnitude relative to the eight observed schools. This disagreement illustrates how the sign of EPSS can depend on both the aspect of posterior inference being matched and the construction of the hypothetical samples. For small $\epsilon$, coverage- and Wasserstein-based EPSS also exhibit greater between-dataset variability in this setting than in the other three settings, particularly for Wasserstein-based matching. These findings are consistent with the warning of \citet{gelman2006prior} that decreasing $\epsilon$ does not necessarily make the inverse-gamma prior less influential.

\begin{figure*}[!tp]
\centering
\includegraphics[width=\linewidth]{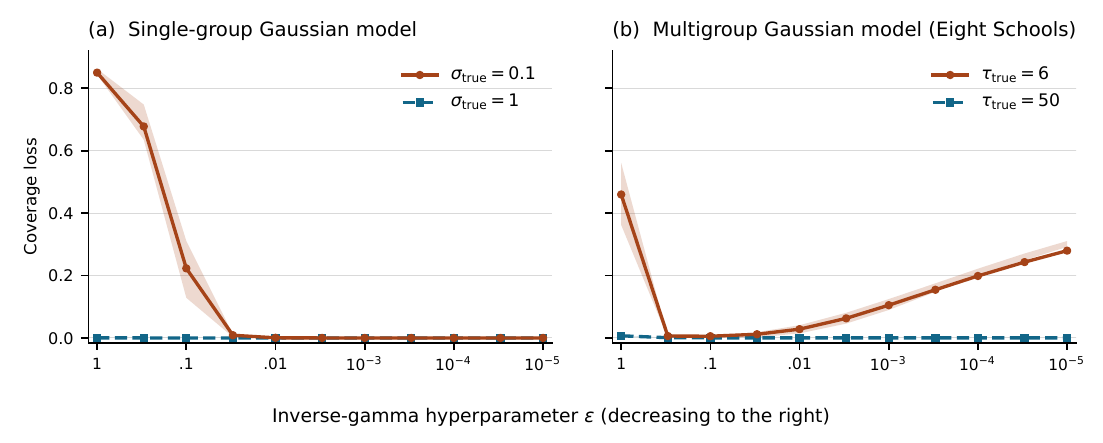}
\caption{Minimum coverage loss after two-arm subsample deletion. Solid and dashed curves show the smaller and larger generating standard deviations: within-group $\sigma$ in (a) and between-school $\tau$ in (b). We minimize loss over deletion size and direction on each path, then average within each dataset. Lines show means across 50 datasets; ribbons show interquartile ranges. Lower loss indicates closer agreement in reciprocal coverage.}
\label{fig:draft-coverage}
\end{figure*}

The estimated EPSS describes the difference in sample sizes that gives the closest match, but it does not indicate how close that match is. We therefore examine the minimum coverage loss attained along each deletion path (Figure~\ref{fig:draft-coverage}). At small $\epsilon$, the loss levels off at nearly the same value for both Gaussian generating scales. In Eight Schools, by contrast, the loss rises as $\epsilon$ decreases below $0.01$ when $\tau_{\rm true}=6$: even the best deletion yields a progressively poorer coverage match. Thus, a smaller $\epsilon$ does not by itself make the inverse-gamma prior noninformative. When the data support little between-school variation, the effect of the prior also becomes increasingly difficult to represent through an equivalent number of observations. We further examine the sensitivity of these results to the choice of baseline prior in Figure~\ref{fig:ig-baseline-sensitivity}.

\subsection{How does the choice of posterior target affect EPSS?}
\label{sec:merge-normal}
In a multiparameter model, the impact of a prior on a particular parameter may differ from its impact on the joint posterior. Consider a Gaussian model with unknown mean and variance. As the prior location for $\mu$ moves away from the sample mean, is prior--likelihood conflict as apparent in the joint EPSS for $(\mu,\sigma^2)$ as it is in the marginal EPSS for $\mu$?

We examine this distinction with wing lengths from nine midges of a single species and a simulation on the same scale. \citet[pp.~72--76]{hoff2009} attributes the measurements to Grogan and Wirth (1981) and uses studies of other populations to set the prior location for mean wing length at $1.9$~mm. The observed lengths average $1.804$~mm and are listed in the \hyperref[supp:midge-data]{appendix}. To approximate their location and spread, we generate 50 independent datasets of size nine from $\mathcal{N}(1.80,0.13^2)$. For both the simulated and observed data, we compare Hoff's conjugate prior with the reference baseline:
\[\begin{gathered}
 \pi:\quad \mu\mid\sigma^2\sim\mathcal{N}(\mu_0,\sigma^2),\qquad
 \sigma^2\sim\operatorname{IG}(0.5,0.005),\\
 \pi_b(\mu,\sigma^2)\propto(\sigma^2)^{-1}.
\end{gathered}\]
Holding each dataset fixed, we vary only $\mu_0$ from $1.3$ to $2.3$~mm. Although the marginal prior for $\sigma^2$ remains unchanged, its posterior also depends on the discrepancy between $\mu_0$ and the sample mean. We therefore examine the joint EPSS for $(\mu,\sigma^2)$ and the marginal EPSS for each parameter. For joint matching, we use the scaled parameters $(\mu/0.1,\sigma^2/0.01)$ and retain the same scaling for each marginal.

\begin{figure*}[!tp]
\centering
\includegraphics[width=\linewidth]{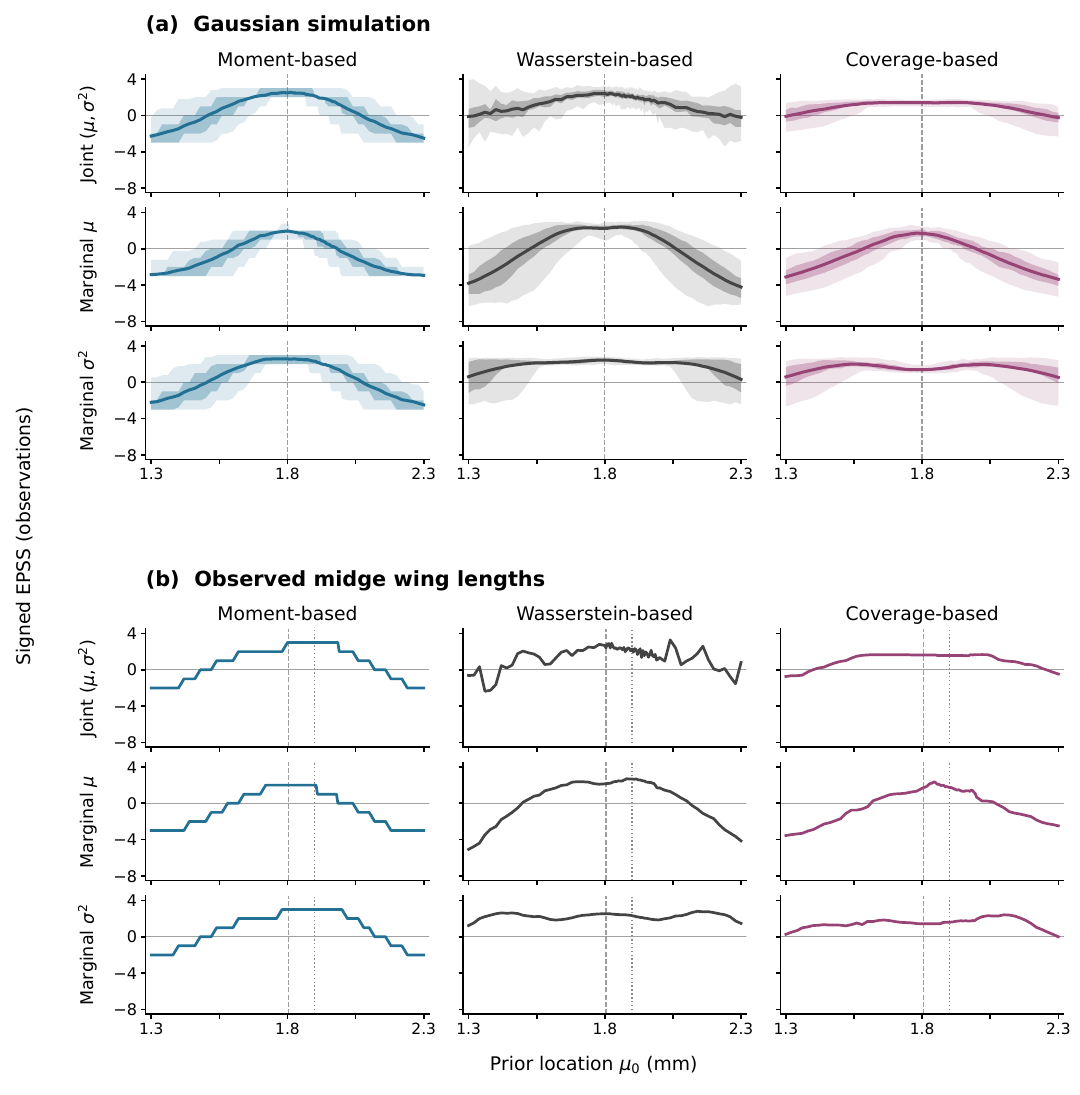}
\caption{Joint and marginal EPSS as the prior location $\mu_0$ varies. (a) Midge-style Gaussian simulation. Lines are means over 50 datasets; dark and light bands show the interquartile and central 95\% empirical ranges. (b) Curves for the nine observed midge wing lengths. The vertical dashed line marks the generating mean in (a) and the sample mean in (b); the dotted line marks Hoff's prior location of $1.9$~mm. All panels share the same vertical scale to facilitate comparisons across posterior targets and methods.}
\label{fig:merge-normal-combined}
\end{figure*}

In the simulation, the marginal EPSS for $\mu$ is more sensitive to changes in the prior location than the joint EPSS under all three methods (Figure~\ref{fig:merge-normal-combined}a). As $\mu_0$ moves away from the generating mean, the average marginal EPSS for $\mu$ turns negative before the average joint EPSS does. Under Wasserstein- and coverage-based matching, the average marginal EPSS for $\sigma^2$ is less sensitive to changes in $\mu_0$ than that for $\mu$. For the joint posterior, coverage-based matching generally shows less variability across datasets than the other two methods.

For the observed wing lengths, all three methods yield positive joint and marginal EPSS at Hoff's prior location of $1.90$~mm (Figure~\ref{fig:merge-normal-combined}b). Across the three methods, the marginal EPSS for $\mu$ ranges from $1.7$ to $2.7$ observations, a substantial contribution relative to the sample size of nine. As the prior location moves away from the sample mean, the distinction between joint and marginal matching becomes more apparent. For example, at $\mu_0=2.14$~mm, all three methods yield a nonnegative joint EPSS but a negative marginal EPSS for $\mu$. Under coverage-based matching, the two estimates are $+0.9$ and $-1.1$ observations, respectively.

These results illustrate that a nonnegative joint EPSS can mask a negative marginal EPSS for a parameter of interest. When inference concerns a particular parameter, examining its marginal EPSS over a range of prior specifications can reveal sensitivity to the prior that is less apparent in the joint comparison.

\subsection{Eight Schools: Does EPSS depend on the parameterization?}
\label{sec:merge-schools}

Section~\ref{sec:merge-normal} illustrates how EPSS can depend on the posterior quantity being matched. Even when the quantity of interest is fixed, does its parameterization affect the resulting EPSS? For example, in the Eight Schools model, the between-school standard deviation $\tau$ and its logarithm describe the same underlying heterogeneity. A change between these two scales leaves the statistical information in the posterior unchanged, but it may affect how two posteriors are compared.

We return to the Eight Schools model introduced in Section~\ref{sec:merge-ig}, this time using half-$t$ distributions for both priors:
\[
  \pi: \tau\sim\operatorname{half\text{-}t}_4(\tau_0),
  \qquad
  \pi_b: \tau\sim\operatorname{half\text{-}t}_4(25).
\]
Under both priors, $\mu\sim\mathcal{N}(0,25^2)$ independently of $\tau$. The prior scale $\tau_0$ ranges from $0.25$ to $20$. We apply each method to the eight observed school estimates and to 50 datasets generated at $\mu_{\rm true}=8$ and $\tau_{\rm true}=6$, with the standard errors fixed at their observed values. 

Within each dataset we use the same posteriors for all four targets: $\log(\tau/10)$ and $\tau/10$, each considered alone or jointly with $\mu/10$. Taking the logarithm emphasizes differences near zero, whereas the natural scale preserves absolute differences. %

\begin{figure*}[!tp]
\centering
\includegraphics[width=\linewidth]{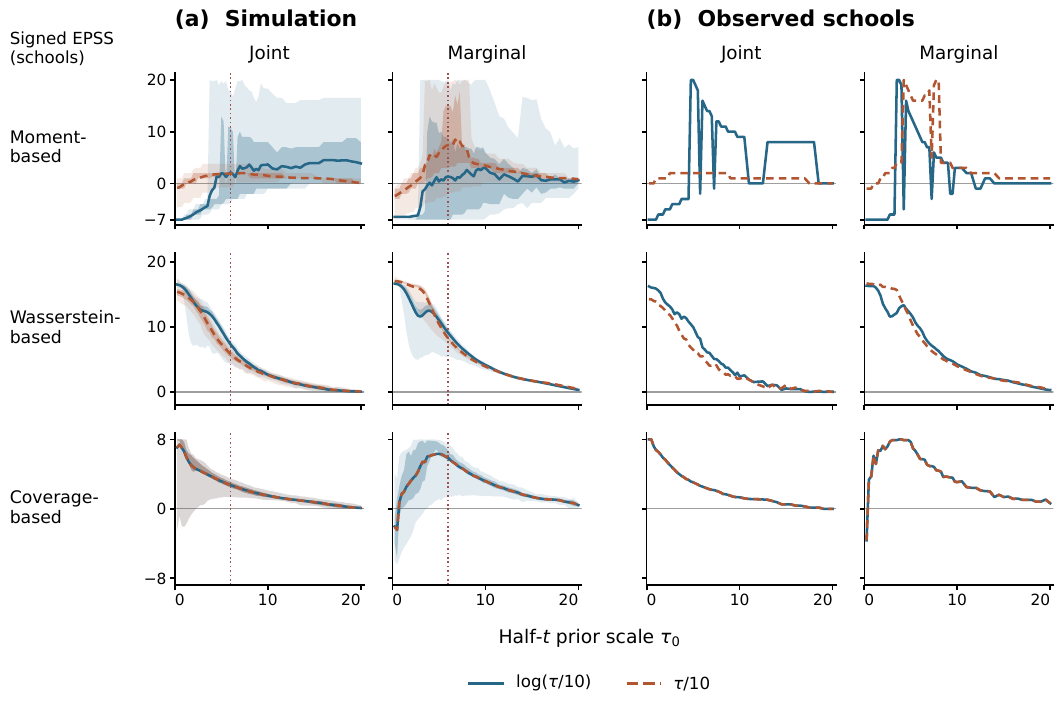}
\caption{Joint and marginal EPSS in Eight Schools as the half-$t_4$ prior scale $\tau_0$ varies. Within each panel, the left column shows joint matching with $\mu$ and the right column shows marginal matching for heterogeneity alone. Solid blue and dashed orange curves give estimates using $\log(\tau/10)$ and $\tau/10$, respectively. In (a), curves are means over 50 simulated datasets; dark and light bands show the interquartile and central 95\% empirical ranges. The dotted vertical line marks $\tau_{\rm true}=6$. Panel~(b) shows estimates for the eight observed schools. Vertical scales are shared within each method row.}
\label{fig:schools-layout-c}
\end{figure*}

In the simulation, the choice of parameterization can change even the sign of moment-based EPSS (Figure~\ref{fig:schools-layout-c}). For example, at $\tau_0=3$, the mean marginal EPSS across simulated datasets is $-4.58$ schools on the log scale and $+1.08$ on the natural scale. For the observed schools, the corresponding estimates are $-6$ and $+3$ schools. Moment-based EPSS also shows substantial between-dataset variability, particularly on the log scale. Wasserstein-based EPSS exhibits similar overall trends under the two parameterizations, although the estimates can differ noticeably in magnitude. Both posterior MSE and Wasserstein distance depend on the numerical distances between parameter values, which change under a nonlinear transformation.

Sensitivity to parameterization also arises in pre-data EPSS. Figure~\ref{fig:schools-curvature} in Appendix~B illustrates this sensitivity using our adaptation of the hierarchical approach of \citet{morita2012}, for which the construction of the $\varepsilon$-information prior also depends on the chosen parameterization.

For coverage-based matching, the two curves coincide throughout, for both marginal and joint comparisons and for both simulated and observed data. This agreement follows from the construction of the central credible regions in Section~\ref{sec:coverage_probability}. A strictly monotone transformation of $\tau$ maps each central interval to the corresponding interval on the transformed scale. The same property holds for central rectangles constructed from marginal quantiles. Consequently, both reciprocal coverage probabilities, and hence the coverage loss on each deletion path, remain unchanged. The resulting EPSS is therefore invariant to these coordinate-wise transformations.

Although coverage-based EPSS is invariant to the two parameterizations, it remains sensitive to the choice of prior. As $\tau_0$ decreases, the half-$t_4(\tau_0)$ prior places increasingly more mass near zero, favoring smaller differences among schools. The marginal coverage-based EPSS initially increases as the prior becomes more concentrated, but eventually decreases and becomes negative. At $\tau_0 = 6$ and $0.25$, the mean marginal EPSS is $+5.86$ and $-2.04$ schools in the simulation, and the corresponding estimates for the observed schools are $+5.75$ and $-3.65$. Thus, a more concentrated prior need not contribute more effective observations relative to the same baseline. At $\tau_0=0.25$, the joint coverage-based EPSS for the observed schools reaches the upper search boundary of $+8$ schools, even though the marginal EPSS for heterogeneity is negative.

Together with Section~\ref{sec:merge-normal}, these results highlight two distinct choices in assessing prior impact: the posterior quantity of interest and the scale on which it is compared. Coverage-based matching with central credible regions preserves the distinction between joint and marginal inference while remaining invariant to the coordinate-wise monotone transformations considered here.

\subsection{Logistic regression: How do pre-data and posterior-matching EPSS compare?}
\label{sec:merge-lupus}

Having examined how EPSS depends on the posterior target and its parameterization, we now fix both and compare posterior matching with pre-data curvature matching in a logistic regression model. At the design stage of a study, pre-data curvature matching can help investigators calibrate prior distributions before outcomes are observed \citep{morita2008determining,morita2010}. If many patients are needed to match the local curvature of a slope prior at this stage, does posterior matching also give a large positive EPSS once the outcomes are known?

We use the lupus nephritis data reported by \citet[Table~1]{reimherr2021prior}. The original study examined the association between the difference in IgG3 and IgG4 levels and the presence of class~V lupus nephritis. Of the 55 patients, 18 had class~V lupus nephritis. Let $Y_i$ indicate whether patient $i$ had class~V disease and let $x_i$ denote the difference between the patient's IgG3 and IgG4 levels. The predictor takes five distinct values from 0 to 2, with patient counts given in \hyperref[supp:lupus-data]{Appendix~B.1}. We standardize the predictor as $x_i^\star=(x_i-\bar x)/(2s_x)$, where $\bar x$ and $s_x$ are its sample mean and standard deviation, and use the logistic regression model
\[
  Y_i\mid\beta_0,\beta_1\sim\operatorname{Bernoulli}(p_i),
  \qquad
  \operatorname{logit}(p_i)=\beta_0+\beta_1x_i^\star.
\]

Under both priors, $\beta_0\sim t_7(0,10)$ independently of $\beta_1$. For posterior matching, we compare
\[
  \pi:\quad \beta_1\sim t_7(\mu_{\beta_1},2.5),
  \qquad
  \pi_b:\quad \beta_1\sim t_7(0,1000),
\]
where the second argument denotes scale. We vary the target prior location $\mu_{\beta_1}$ from $-5$ to $11$ in increments of $0.5$, keeping its scale fixed. For pre-data curvature matching, we use the same target prior and construct the $\varepsilon$-information prior by preserving its mean and inflating its variance by a factor of $10^4$. 

The maximum likelihood estimate of the slope in the observed data is $\widehat\beta_1=2.86$. To complement the observed-data analysis, we generate 25 independent datasets under $(\beta_0,\beta_1)=(-1,3)$, keeping the 55 observed predictor values fixed. All three posterior-matching methods use the marginal posterior of $\beta_1$, with one EPSS unit corresponding to one patient. Following \citet[Section~4.3]{reimherr2021prior}, we use the median of the posterior MSE across bootstrap samples in moment-based matching to reduce the influence of unstable fits in small samples.

\begin{figure*}[!tp]
\centering
\includegraphics[width=\linewidth]{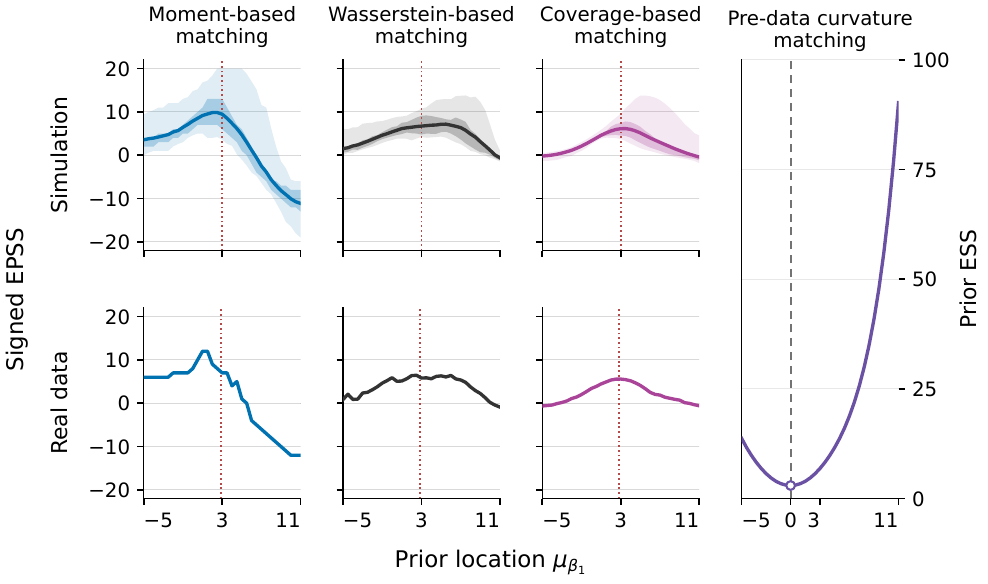}
\caption{EPSS for the logistic regression slope $\beta_1$ as the prior location $\mu_{\beta_1}$ varies. The first three columns show signed EPSS for the simulated data (top) and the observed lupus data (bottom). In the top row, curves are means over 25 simulated datasets, and dark and light bands show the interquartile and central 95\% empirical ranges. Red dotted lines mark the generating slope of $3$ (top) and the observed maximum likelihood estimate of $2.86$ (bottom). The right panel shows pre-data curvature EPSS on a separate vertical scale. The same curve applies to both analyses because the predictor values are fixed. The dashed line and open circle mark the minimum at $\mu_{\beta_1}=0$.}
\label{fig:merge-lupus}
\end{figure*}

In the simulation, all three posterior-matching methods give positive mean EPSS when the prior is centered at the generating slope of $3$ (Figure~\ref{fig:merge-lupus}, top row). Moving the prior center to $11$ lowers the mean EPSS for all three methods, although the magnitude of the change differs. Moment-based EPSS falls from about $+9.5$ to $-11$ patients, whereas Wasserstein- and coverage-based EPSS fall to just below zero. The observed data show a similar overall pattern (bottom row). In both analyses, coverage-based EPSS varies smoothly with the prior location, reaching its maximum near the generating slope in the simulation and near the maximum likelihood estimate in the observed data. Wasserstein-based EPSS remains relatively flat over a wider range of prior locations, whereas moment-based EPSS exhibits greater variation across simulated datasets.

Pre-data curvature matching gives a markedly different pattern (Figure~\ref{fig:merge-lupus}, right panel). For the observed data, moving the prior center from $3$ to $11$ lowers coverage-based EPSS from $+5.57$ to $-0.59$ patients. Over the same shift, pre-data curvature EPSS increases from about $7$ to $90$ patients. Shifting the prior location leaves its curvature at its own center unchanged. What changes is the likelihood curvature against which it is matched. Let $\ell_i(\beta_0,\beta_1)$ denote the log likelihood for patient $i$. At the prior mean $(\beta_0,\beta_1)=(0,b)$, the average likelihood curvature in the slope direction is
\[
\begin{aligned}
  J_{11}(b)
  &= -\frac{1}{55}\sum_{i=1}^{55}
     \left.
     \frac{\partial^2\ell_i}{\partial\beta_1^2}
     \right|_{(0,b)}\\
  &= \frac{1}{55}\sum_{i=1}^{55}
     (x_i^\star)^2 p_i(b)\{1-p_i(b)\},
\end{aligned}
\]
where $p_i(b)=\operatorname{logit}^{-1}(b x_i^\star)$. This quantity depends on the predictor values but not on the observed outcomes. It is maximized at $b=0$, where $p_i(b)=1/2$ for every patient, and decreases as $|b|$ increases. Consequently, pre-data curvature EPSS is symmetric about zero and attains its minimum there. As $b$ increases from $3$ to $11$, the average slope information per patient falls from $0.0266$ to $0.0020$, so matching the same prior curvature requires about 13 times as many patients.

A large pre-data curvature EPSS therefore need not translate into a large positive posterior-matching EPSS. The two approaches serve complementary purposes. At the design stage, pre-data curvature matching can help investigators judge whether the information assigned to a prior is reasonable relative to the planned sample size. Once the outcomes are observed, posterior matching can help assess how much the chosen prior influences inference about the parameter of interest for the particular dataset at hand.

\subsection{Computational cost of EPSS estimation}
\label{sec:computational-cost}

How much computation is needed to express a prior's effect in units of observations? Posterior matching involves two main steps: obtaining the posteriors under the target and baseline priors and computing the discrepancy between them. The relative cost of these two steps depends on the model. In the conjugate Gaussian example, the posteriors are available in closed form and are updated through sufficient statistics, so computing the discrepancy can take longer than obtaining the posteriors. In the Eight Schools model, the school effects and the population mean can be integrated out analytically, leaving a one-dimensional quadrature over $\tau$. We use this quadrature to compute posterior moments and to generate posterior draws when required. In the logistic example, the posterior has no closed form. We use importance sampling to produce $K_Q$ weighted draws of $(\beta_0,\beta_1)$ for each posterior fit. Although the computational effort required to obtain the posteriors varies considerably across these models, the same matching criteria can be applied using posterior draws or summaries.

The matching rule determines how many posterior fits are required and how the resulting posteriors are compared. For each candidate size, moment-based matching evaluates posterior risk over $B$ resampled datasets, whereas Wasserstein- and coverage-based matching each consider two directions on $S$ paths. If a single posterior fit costs $F$, the corresponding fitting costs are of order $BF$ and $2SF$, before accounting for the reuse of posterior fits. The cost of computing the discrepancy also depends on the matching rule and the dimension of the posterior target. For example, joint matching using the sliced 2-Wasserstein distance requires quantile comparisons along $K_P$ projection directions, whereas coverage-based matching evaluates the probability that each posterior assigns to the other's credible region.

To examine these costs when posterior fitting is computationally demanding, we return to the lupus regression example in Section~\ref{sec:merge-lupus}.
Table~\ref{tab:merge-runtime} reports the computational complexity and observed CPU times for two posterior targets, the slope $\beta_1$ and the coefficient pair $(\beta_0,\beta_1)$. Within each posterior-matching method, both targets use the same draws from the joint posterior, allowing us to isolate the additional cost of comparing higher-dimensional posterior distributions.

\begin{table*}[!tp]
\centering
\small
\caption[Computational cost of EPSS estimation]{\raggedright Computational cost of EPSS estimation for the slope and the joint regression coefficients in the observed lupus data ($N=55$). Computational complexity is reported per prior setting and candidate sample size. CPU times are reported in minutes for all 33 prior locations and the full candidate grid, using $K_Q=2^{15}$ weighted draws per posterior fit. The search considers 41 signed sample-size differences for moment-based matching, 21 candidate sizes in each arm for Wasserstein- and coverage-based matching, and 401 candidate sizes for pre-data curvature matching. The \# Fits column reports the number of posterior fits actually performed after accounting for reuse. Fitting and Method report the CPU time spent obtaining the posteriors and performing all other numerical computations, including discrepancy evaluation, respectively. Total is the sum of the two. One CPU-minute corresponds to 60 seconds of processing time on a single CPU core. Within each posterior-matching method, the two posterior targets share the same fits, so their total CPU times are not additive.}
\label{tab:merge-runtime}
\setlength{\tabcolsep}{3pt}
\begin{tabular*}{\linewidth}{@{\extracolsep{\fill}}lccrrrr@{}}
\toprule
& \multicolumn{2}{c}{Per-candidate complexity}
& \multicolumn{4}{c}{Observed lupus data: full prior grid} \\
\cmidrule(lr){2-3}\cmidrule(l){4-7}
Matching rule & Posterior fitting & Discrepancy
& \# Fits & Fitting & Method & Total \\
\midrule
\multicolumn{7}{@{}l}{\textit{Slope, $\beta_1$ (1D)}} \\[2pt]
Moment-based
& $O(BF)$ & $O(BK_Q)$
& 73,730 & 130.373 & 0.728 & 131.101 \\
Wasserstein-based
& $O(2SF)$ & $O\!\left(2S[K_Q\log K_Q+J]\right)$
& 234,646 & 404.561 & 5.736 & 410.297 \\
Coverage-based (central)
& $O(2SF)$ & $O(2S K_Q\log K_Q)$
& 186,218 & 319.379 & 6.138 & 325.516 \\
Pre-data curvature
& $0$ & $O(B_cH)$
& 0 & 0 & $<0.001$ & $<0.001$ \\
\midrule
\multicolumn{7}{@{}l}{\textit{Joint coefficients, $(\beta_0,\beta_1)$ (2D)}} \\[2pt]
Moment-based
& $O(BF)$ & $O(BK_Q)$
& 73,730 & 130.373 & 1.627 & 132.000 \\
Wasserstein-based
& $O(2SF)$ & $O\!\left(2S K_P[K_Q\log K_Q+J]\right)$
& 234,646 & 404.561 & 127.766 & 532.327 \\
Coverage-based (central)
& $O(2SF)$ & $O\!\left(2S[K_Q\log K_Q+I K_Q]\right)$
& 186,218 & 319.379 & 82.660 & 402.039 \\
Coverage-based (HDR)
& $O(2SF)$ & $O\!\left(2S[K_Q\log K_Q+K_Q L]\right)$
& 186,218 & 319.379 & 244.438 & 563.817 \\
Pre-data curvature
& $0$ & $O(B_cH)$
& 0 & 0 & $<0.001$ & $<0.001$ \\
\bottomrule
\end{tabular*}
\end{table*}

We use $B=1000$ bootstrap samples for moment-based matching and $S=500$ paths for Wasserstein- and coverage-based matching. Although $B=2S$, the three methods require substantially different numbers of posterior fits because they differ in the extent to which these fits can be reused. For moment-based matching, the baseline posteriors for each bootstrap sample can be shared across prior settings, while the target posterior at sample size $N$ can be shared across candidate sizes. For coverage-based matching, the retained subsets are independent of the prior specification, allowing the baseline posterior for each subset to be reused across prior settings. For Wasserstein-based matching, the additional observations are generated from the posterior predictive distribution under the target prior, limiting the reuse of augmented-data posterior fits across prior settings. Since a single posterior fit takes approximately $0.1$ CPU seconds for all three methods, the total fitting time is largely determined by the number of posterior fits.

The cost of evaluating the discrepancy depends on the operations used on the posterior draws. Moment-based matching computes the posterior MSE as a weighted average over $K_Q$ draws, requiring only linear time in $K_Q$. Aggregating the resulting estimates across bootstrap samples requires an additional $O(B)$ operations. Wasserstein-based matching requires sorting the posterior draws to obtain weighted quantiles and comparing them at $J=256$ probability levels. For the joint target, this calculation is repeated along each of $K_P=32$ projection directions. Coverage-based matching with central credible regions also requires sorting to obtain marginal quantiles. For the joint target, calibrating the central rectangle requires $I=52$ bisection steps, each evaluating region membership for $K_Q$ draws. For HDR-based matching, posterior densities must be evaluated both to determine the HDR cutoffs and to assess whether draws from one posterior fall within the HDR of the other. Here $L$ denotes the cost of evaluating the log posterior density at a single point. For pre-data curvature matching, $B_c$ denotes the number of prior predictive samples and $H$ the cost of a curvature evaluation. In the logistic regression example, the expected curvature is available analytically, so no predictive sampling is required.

We next consider the computational costs of the remaining methods reviewed in Section~\ref{sec:methodology}. The approach of \citet{wiesenfarth2020quantification} has computational requirements similar to those of \citet{reimherr2021prior}, but offers fewer opportunities to reuse posterior fits across prior settings because the sample size varies under the target prior. For the KL-based posterior matching approach of \citet{lin2007information}, estimating the KL divergence can be computationally demanding when normalized posterior densities are not readily available. For example, a $k$-nearest-neighbor estimator requires repeated nearest-neighbor searches among posterior draws for each candidate posterior pair. The empirical implementation of \citet{clarke1996implications} presents a different challenge. For each candidate sample size $m$, an exhaustive search over $\binom{N+m-1}{m}$ multisets is computationally prohibitive even for moderate values of $N$ and $m$.

In the lupus example, posterior fitting accounts for more than 98\% of the total CPU time for all three posterior-matching methods when only the slope is considered (Table~\ref{tab:merge-runtime}). Extending the comparison to both regression coefficients has little effect on the total cost of moment-based matching but substantially increases the cost of evaluating Wasserstein distances and reciprocal coverage probabilities. The choice of credible region also matters. For the joint target, HDR-based matching requires approximately three times as much non-fitting CPU time as matching based on central rectangles. Overall, our coverage-based method with central credible regions requires approximately 21\% less total CPU time than the Wasserstein-based method of \citet{jones2022} for the slope alone and 25\% less for the joint target. This computational advantage reflects both the greater reuse of posterior fits and, for the joint target, the lower cost of comparing posterior distributions in our implementation.

\section{Conclusions and Discussion}
\label{sec:conclusion}

Effective prior sample size (EPSS) provides an interpretable way to quantify the contribution of prior information in equivalent units of observations. Earlier approaches primarily assessed prior information relative to a sampling model, whereas later developments incorporated the observed sample size and data to characterize its contribution to posterior inference. This update can capture the prior’s compatibility with the data concentration. Methods that account for prior--likelihood conflict can therefore yield smaller or even negative EPSS estimates when such conflict is present. Despite these developments, several practical challenges remain. These include numerical instability in evaluating KL divergence, sensitivity to tail behavior of the distributions being compared, and substantial computational cost. Many existing articles explore the asymptotic properties of prior effects, but in data analysis, assessing prior effects is particularly important when empirical information is limited. In this situation, incorporating the observed data can provide a more practical approach to estimating prior contribution. Our numerical examples illustrate that even within posterior-to-posterior matching, the estimated EPSS can depend substantially on the posterior quantity of interest, its parameterization, and the matching criterion. These differences have important implications for choosing and interpreting an EPSS measure. Table~\ref{tab:method-comparison} summarizes the main strengths and limitations of each method to guide practitioners in selecting an approach suited to their inferential objectives.

\begin{table*}[!tp]
\centering
\small
\caption{Choosing an EPSS method. The comparisons apply to the formulations and adaptations in Sections~\ref{sec:methodology} and~\ref{sec:coverage_probability}.}
\label{tab:method-comparison}
\setlength{\tabcolsep}{4pt}
\renewcommand{\arraystretch}{1.13}
\hypersetup{citecolor=black,linkcolor=black}
\newcommand{\epssgroup}[1]{%
  \rowcolor{epssband}\multicolumn{3}{@{\hspace{3pt}}l}{\textit{#1}}\\}
\newcommand{\epssentry}[2]{\textbf{#1}\par{\footnotesize #2\par}}
\begin{tabularx}{\linewidth}{@{}
  >{\raggedright\arraybackslash}p{0.26\linewidth}
  >{\raggedright\arraybackslash}X
  >{\raggedright\arraybackslash}X@{}}
\toprule
Method & Strengths & Limitations \\
\midrule
\epssgroup{Prior-to-posterior matching}
\addlinespace[3pt]
\epssentry{KL-based prior matching}{\citet{clarke1996implications}}
& Identifies both the sample size and the hypothetical observations that best represent the target prior.
& The search can be computationally prohibitive. Restricting the hypothetical observations to the empirical support can affect the estimated EPSS. \\
\addlinespace[5pt]
\epssentry{Pre-data curvature}{\citet{morita2008determining,morita2010,morita2012}}
& Supports prior calibration at the study design stage. Admits closed-form solutions in many standard models.
& Cannot reflect conflict with observed outcomes. Local curvature may miss differences in distributional shape and depends on the parameterization. \\
\addlinespace[3pt]
\epssgroup{Posterior-to-posterior matching}
\addlinespace[3pt]
\epssentry{Posterior MSE}{\citet{reimherr2021prior}}
& Combines posterior variance and squared error of the posterior mean in a single risk measure. Inexpensive to evaluate from posterior draws.
& Requires finite second moments and depends on the reference value and parameterization. Changes in posterior variance and squared error can offset each other. \\
\addlinespace[5pt]
\epssentry{MSE of posterior mean}{\citet{wiesenfarth2020quantification}}
& Directly assesses the accuracy of the posterior mean without requiring a finite posterior variance.
& Can miss substantial changes in posterior spread when the mean changes little. Depends on the reference value and parameterization.\\
\addlinespace[5pt]
\epssentry{Posterior KL divergence}{\citet{lin2007information}}
& Captures differences in the entire posterior distribution. KL divergence is invariant under smooth one-to-one reparameterizations.
& KL divergence can be infinite under support mismatch and difficult to estimate accurately from posterior draws. \\
\addlinespace[5pt]
\epssentry{Wasserstein distance}{\citet{jones2022}}
& Expresses prior impact in terms of additional future observations. Can compare posteriors with disjoint supports when second moments are finite.
& Depends on the predictive distribution and the scale of the parameters. Multivariate Wasserstein distances can be computationally expensive.\\
\addlinespace[5pt]
\epssentry{Reciprocal coverage}{Proposed in Section~\ref{sec:coverage_probability}}
& Interchanging priors reverses the sign. Central-region matching is invariant under coordinate-wise strictly monotone transformations and requires neither density evaluations nor finite posterior moments.
& EPSS is bounded by $\pm N$ and depends on the credible-region rule and probability level. Matching at one credibility level may overlook other distributional differences. \\
\bottomrule
\end{tabularx}
\end{table*}

When reporting EPSS, we recommend specifying the baseline prior, the posterior quantity of interest, its parameterization, and the matching criterion. Since the sign of EPSS alone can be misleading, particular attention should be paid to its magnitude relative to the observed sample size and how it changes across plausible prior specifications. When different methods yield conflicting EPSS estimates, the disagreement can reveal which aspects of posterior inference are most affected by the prior.

Our coverage-based approach measures prior influence by comparing posterior credible regions through their cross-coverage probabilities. The procedure uses information from the observed sample that is reflected in measuring the contribution of the target prior at the posterior level. By focusing on credible region, it avoids integrating a discrepancy over the entire parameter space. Its Monte Carlo implementation evaluates whether posterior draws fall within the other distribution's credible region, without requiring density ratios or explicit exploration of low-density tails. The construction does not require conjugate priors and applies when the relevant posteriors are proper. Within the proposed matching procedure, a reduced EPSS can indicate prior-likelihood conflict that diminishes information from the target prior towards posterior inference. The two-arm formulation allows practitioners to assess whether two priors have similar effects on posterior inference and to quantify differences in their impact in units of observations. By antisymmetry, interchanging the target and baseline priors reverses the sign of the estimated EPSS while preserving its magnitude.

A limitation common to matching-based EPSS methods is that even the best available match can be poor, as illustrated by the minimum coverage loss in Figure~\ref{fig:draft-coverage}. In such cases, the effect of the prior on posterior inference may be inadequately captured by a change in sample size alone. The estimated EPSS depends on the choice of baseline prior, the construction of the credible regions, and their probability level. Cross-coverage probabilities may be small or zero even when the posterior distributions have common support. Adequate posterior sampling is therefore needed to distinguish small coverage probabilities from zeros caused by a finite Monte Carlo sample, particularly when overlap is limited.

Our Python package \texttt{PriorLens} provides a common interface for estimating EPSS with all methods above. Users can choose from built-in sampling models or supply their own Stan models, specify the priors and parameters of interest, and compare EPSS estimates across methods and prior specifications. A single call then returns the EPSS for each prior setting. The package and worked examples are available at \url{https://github.com/cfzark/PriorLens}.

\section*{Appendix A: Proofs and Derivations}

\begin{proof}[Proof of Theorem \ref{thm:clarke_exp_family}]\label{appx:clarke_proof}

For a given observed sample $\mathcal{X}_N=\{X_1,\ldots,X_N\}$, we assume the sampling model $f(\cdot\mid\theta)$ belongs to an exponential family of distributions,
\begin{align*}
f(x\mid \theta)&\propto\exp\left[\eta(\theta)^\top T(x)-A(\eta(\theta))\right].
\end{align*}
The target conjugate prior $\pi$ has density function $g(\chi,\nu)$, where
\[g(\chi,\nu)=\exp[\chi^\top\eta(\theta)-\nu A(\eta(\theta))-B(\chi,\nu)]\]
Let $T_m=T(\mathbf{Y}^{(m)})$. The baseline prior $\pi_b$ has density $g(\widetilde{\chi},\widetilde{\nu})$, and the corresponding posterior density for hypothetical sample $\mathbf{Y}^{(m)}$ is $g(\widetilde{\chi}+T_m,\widetilde{\nu}+m)$ with KL divergence
\begin{align*}
&\hspace{-3mm}D_{KL}\bigl[q_b(\theta \mid \mathbf{Y}^{(m)})\,\|\,\pi(\theta)\bigr]
\\
&=\mathbb{E}_{\theta\sim q_b}\left[\log {q_b(\theta \mid \mathbf{Y}^{(m)})}-\log{\pi(\theta)}\right]\\
&=\mathbb{E}_{q_b}\Bigl[\eta(\theta)^\top (\widetilde{\chi}+T_m-\chi) -(\widetilde{\nu}+m-\nu) A(\eta(\theta))\\
&\hspace{2cm} -B(\widetilde{\chi}+T_m,\widetilde{\nu}+m)+B(\chi,\nu)\Bigr]\\
&=(T_m+\widetilde\chi-{\chi})^\top \mathbb{E}_{q_b}[\eta(\theta)]\\
&\hspace{2cm}-(m+\widetilde\nu-{\nu})\mathbb{E}_{q_b}[A(\eta(\theta))]\\
&\hspace{2cm} -B(\widetilde{\chi}+T_m,\widetilde{\nu}+m)+B(\chi,\nu).
\end{align*}
From the log-normalizing function of the conjugate
family, we obtain the following identities
\[\begin{gathered}\mathbb{E}_{q_b}[\eta(\theta)]=\nabla_{\chi} B(\widetilde\chi+T_m,\widetilde\nu+m),
\\\mathbb{E}_{q_b}[A(\eta(\theta))]=-\frac{\partial}{\partial \nu} B(\widetilde\chi+T_m,\widetilde\nu+m).\end{gathered}\]

\noindent\textit{Existence of minima.} Define $\xi=(\chi,\nu)^\top$ and $\widetilde\xi_m=(\widetilde{\chi}+T_m,\widetilde{\nu}+m)^\top$. Substituting the above identities, we get
\begin{align}
&
D_{KL}\bigl[q_b(\theta \mid \mathbf{Y}^{(m)})\,\|\,\pi(\theta)\bigr]
\nonumber\\
&=(\widetilde{\chi}+T_m-\chi)^\top\nabla_{\chi} B(\widetilde{\chi}+T_m,\widetilde\nu+m)
\nonumber\\ &\quad
+(\widetilde{\nu}+m-\nu)\frac{\partial}{\partial \nu} B(\widetilde\chi+T_m,\widetilde\nu+m)\nonumber\\
&\quad-B(\widetilde{\chi}+T_m,\widetilde{\nu}+m)+B(\chi,\nu)\nonumber\\
&=(\widetilde\xi_m-\xi)^\top\nabla B(\widetilde\xi_m)-B(\widetilde\xi_m)+B(\xi)\label{eqn:appx-bregman_div}
\end{align}
Here,
\[\widetilde{\xi}_m-\xi
=\begin{pmatrix}
T_m-\Delta\chi\\
m-m_0
\end{pmatrix}.\]
The last expression in \eqref{eqn:appx-bregman_div} is the \textit{Bregman divergence} generated by $B$. Under strict convexity of $B$, the divergence is zero when the posterior and target hyperparameters coincide, i.e., $m^\star=\Delta\nu\in\mathbb{Z}$ and $\Delta\chi=T(\mathbf{y}^{m^\star})$ for some $y^{m^\star}\in\mathcal{G}_{m^\star}(\mathcal{X}_N)$.

\vspace{0.3cm}

\noindent\textit{Optimization over empirical multisets.}
By Taylor's theorem, expanding $B(\xi)$ around
$\widetilde{\xi}_m$, we obtain
\begin{align*}
B(\xi)
&=B(\widetilde{\xi}_m)
+(\xi-\widetilde{\xi}_m)^\top
\nabla B(\widetilde{\xi}_m)\\
&\quad+\frac{1}{2}
(\xi-\widetilde{\xi}_m)^\top
\nabla^2B(\zeta_m)
(\xi-\widetilde{\xi}_m),
\end{align*}
where $\zeta_m$ lies on the line segment
joining $\xi$ and $\widetilde{\xi}_m$.
Substituting into
\eqref{eqn:appx-bregman_div}, we get
\begin{align*}
&D_{\mathrm{KL}}\bigl[
q_b(\theta\mid\mathbf{y}^{(m)})
\,\|\,\pi(\theta)\bigr]\\
&=\frac{1}{2}
(\widetilde{\xi}_m-\xi)^\top
\nabla^2B(\zeta_m)
(\widetilde{\xi}_m-\xi).
\end{align*}

Suppose that $B$ is twice continuously differentiable
and that, for some positive constants $c_1$ and $c_2$
with $0<c_1\leq c_2<\infty$,
\[
c_1 I\preceq\nabla^2 B(\zeta)\preceq c_2 I
\]
for every $\zeta$ on the line segments joining
the target hyperparameter vector $(\chi,\nu)$
to the updated baseline hyperparameter vectors
$(\widetilde{\chi}+T_m(\mathbf{y}^{(m)}),
\widetilde{\nu}+m)$ corresponding to all
admissible empirical multisets. Since
\[
\|\widetilde{\xi}_m-\xi\|_2^2
=\|T_m-\Delta\chi\|_2^2+(m-m_0)^2,
\]
minimizing over all empirical multisets of
size $m$, we obtain
\begin{align}
\frac{c_1}{2}(m-m_0)^2
&\leq d_m^{\mathrm{emp}}\leq\frac{c_2}{2}
\left[\varepsilon_m^2+(m-m_0)^2\right],
\label{eqn:clarke_kl_bounds}
\end{align}
where
\[
\varepsilon_m=
\min_{\mathbf{y}^{(m)}\in\mathcal{G}_m(\mathcal{X}_N)}
\left\|T_m(\mathbf{y}^{(m)})-\Delta\chi\right\|_2.
\]

Let $k$ be an integer nearest to $m_0$ such that
$k\in\mathcal{M}$. Since
$\widehat{m}$ minimizes the empirical KL divergence
over $\mathcal{M}$, we have
\[
d_{\widehat{m}}^{\mathrm{emp}}
\leq d_k^{\mathrm{emp}}.
\]
Therefore, using \eqref{eqn:clarke_kl_bounds},
\begin{align*}
\frac{c_1}{2}(\widehat{m}-m_0)^2
&\leq d_{\widehat{m}}^{\mathrm{emp}}\leq d_k^{\mathrm{emp}}\leq\frac{c_2}{2}
\left\{\varepsilon_k^2+(k-m_0)^2\right\}.
\end{align*}
Hence,
\[|\widehat{m}-m_0|
\leq\sqrt{\frac{c_2}{c_1}
\left\{\varepsilon_k^2+(k-m_0)^2\right\}}.\]
In particular, when
\[\varepsilon_k^2+(k-m_0)^2\leq\frac{c_1}{c_2},\]
we obtain
\[|\widehat{m}-(\nu-\widetilde{\nu})|\leq1.\]
\end{proof}

\begin{proof}[Proof of Result \ref{thm:morita_exponential}]\label{appx:morita_proof}
\leavevmode\par
Let $J_\eta(\theta)=D_\theta\eta(\theta)$ denote the Jacobian matrix of the natural parameter transformation, and let
\[H_r(\theta_0) =\nabla_\theta^2\eta_r(\theta)\big|_{\theta=\theta_0},\qquad r=1,\ldots,d.\]
Under the exponential-family assumptions, we calculate the target prior curvature
\begin{align}\label{eqn:morita_3}
    D_\pi(\theta_0)
    &=-\nabla^2_\theta\log\pi(\theta) \Big|_{\theta=\theta_0}
\nonumber\\ &
    =\nu\,\left[J_\eta(\theta_0)\right]^\top \nabla_\eta^2A(\eta(\theta_0))\left[J_\eta(\theta_0)\right]
\nonumber\\ &\quad
    -\left.\nabla^2_\theta\log|\det J_\eta(\theta)|\right|_{\theta=\theta_0}\nonumber\\
    &\quad-\sum_{r=1}^d\left[\chi_r-\nu\{\nabla_\eta A(\eta(\theta_0))\}_r\right]H_r(\theta_0).
\end{align}
and the expected baseline posterior curvature
\begin{align}
    D_b(m,\,\theta_0)
    &=\mathbb{E}_{\mathbf{Y}^{(m)}}\left[-\nabla^2_\theta\log q_b(\theta\mid\mathbf{Y}^{(m)})\right]\Big|_{\theta=\theta_0}\nonumber\\
    &=\left(\widetilde{\nu}+m\right)\,\left[J_\eta(\theta_0)\right]^\top \nabla_\eta^2A(\eta(\theta_0))\left[J_\eta(\theta_0)\right]\nonumber\\ &\quad -\left.\nabla^2_\theta\log|\det J_\eta(\theta)|\right|_{\theta=\theta_0}\nonumber\\
    &\quad-\sum_{r=1}^d\Bigl[\widetilde{\chi}_r+\mathbb{E}_{\mathbf{Y}^{(m)}}\{T_m(\mathbf{Y}^{(m)})\}_r\nonumber\\
    &\qquad-(\widetilde{\nu}+m)\{\nabla_\eta A(\eta(\theta_0))\}_r\Bigr]H_r(\theta_0).\label{eqn:morita_4}
\end{align}
Since the hypothetical observations $Y_j$'s are conditionally independent and identically distributed given $\theta$, under the target prior predictive distribution, we have
\begin{align*}
\mathbb{E}_{\mathbf{Y}^{(m)}}
[T_m(\mathbf{Y}^{(m)})]
&=m\,\mathbb{E}_{\theta\sim\pi}
\left[\mathbb{E}_{Y\mid\theta}
[T(Y)\mid\theta]\right]\\
&=m\,\mathbb{E}_{\theta\sim\pi}
[\nabla_\eta A(\eta(\theta))]\\
&=m\,\nabla_\eta A(\eta(\theta_0)),
\end{align*}
where the last equality follows from the additional assumption in Result~\ref{thm:morita_exponential}. Then taking the difference, we obtain
\begin{align}
&D_\pi(\theta_0)-D_b(m,\theta_0)
\nonumber\\
&=(\nu-\widetilde{\nu}-m)
J_\eta(\theta_0)^\top
\nabla_\eta^2 A(\eta(\theta_0))
J_\eta(\theta_0)
\nonumber\\
&\quad-\sum_{r=1}^d
\Bigl[\chi_r-\widetilde{\chi}_r
-(\nu-\widetilde{\nu})
\{\nabla_\eta A(\eta(\theta_0))\}_r
\Bigr]H_r(\theta_0).\label{eqn:morita_2}
\end{align}

By assumption,
\[\chi-\widetilde{\chi}
=(\nu-\widetilde{\nu})\nabla_\eta A(\eta(\theta_0)).\]
Hence, the second term in \eqref{eqn:morita_2} vanishes. Therefore, the curvature discrepancy can be expressed as
\begin{align*}
\delta(m)
&=\left|\operatorname{tr}\left\{D_\pi(\theta_0)-D_b(m,\theta_0)\right\}\right|\\
&=|\nu-\widetilde{\nu}-m|\\
&\quad\times\operatorname{tr}\left\{J_\eta(\theta_0)^\top\nabla_\eta^2 A(\eta(\theta_0))J_\eta(\theta_0)\right\}.
\end{align*}
Since $\nabla_\eta^2 A(\eta(\theta_0))$ is positive definite and $J_\eta(\theta_0)$ is non-singular, the trace in the above expression is strictly positive and independent of $m$. Hence,
\[\widehat{m}
=\underset{m\geq0}{\arg\min}\,\delta(m)
=\underset{m\geq0}{\arg\min}\,|\nu-\widetilde{\nu}-m|
=\nu-\widetilde{\nu}.\]
If the optimization is restricted to nonnegative integers, the minimizer is an integer nearest to $\nu-\widetilde{\nu}$.
\end{proof}

\section*{Appendix B: Data and Additional Numerical Analyses}
\subsection*{B.1 Observed data}
\subsubsection*{Eight Schools: observed coaching effects}
\label{supp:schools-data}
Each column gives one school's estimated coaching effect and its standard error, both in SAT verbal score points \citep{rubin1981schools}. The simulations retain these standard errors and generate new effects and observations.
\begin{center}
\setlength{\tabcolsep}{3pt}
\begin{tabular}{@{}lrrrrrrrr@{}}
\toprule
School & A & B & C & D & E & F & G & H\\
\midrule
Estimated effect $y_j$ & 28 & 8 & $-3$ & 7 & $-1$ & 1 & 18 & 12\\
Standard error $s_j$   & 15 & 10 & 16 & 11 & 9 & 11 & 10 & 18\\
\bottomrule
\end{tabular}
\end{center}

\subsubsection*{Midge wing lengths}
\label{supp:midge-data}
The nine wing lengths used in Figure~\ref{fig:merge-normal-combined}b, reported by \citet[pp.~72--76]{hoff2009}, in millimeters and in ascending order, are
\[
  1.64,\ 1.70,\ 1.72,\ 1.74,\ 1.82,\ 1.82,\ 1.82,\ 1.90,\ 2.08.
\]

\subsubsection*{Lupus nephritis data}
\label{supp:lupus-data}

The table gives the patient counts used in the logistic regression,
grouped by the observed difference between IgG3 and IgG4 levels
\citep[Table~1]{reimherr2021prior}.

\begin{center}
\setlength{\tabcolsep}{3pt}
\begin{tabular}{@{}lrrrrrr@{}}
\toprule
$\mathrm{IgG3}-\mathrm{IgG4}$ & 0 & 0.5 & 1 & 1.5 & 2 & Total \\
\midrule
Without class V lupus nephritis & 31 & 2 & 2 & 0 & 2 & 37 \\
With class V lupus nephritis    &  5 & 0 & 2 & 6 & 5 & 18 \\
\bottomrule
\end{tabular}
\end{center}

The simulations retain all 55 predictor values with their observed
multiplicities and generate new binary outcomes.

\subsection*{B.2 Prior distributions and pre-data EPSS}

Figure~\ref{fig:draft-priors} shows the priors used in the scale comparison. Figure~\ref{fig:schools-curvature} shows how the parameterization affects pre-data EPSS in the Eight Schools example.

\setcounter{figure}{0}
\renewcommand{\thefigure}{S\arabic{figure}}
\renewcommand{\theHfigure}{suppl.\arabic{figure}}

\begin{figure}[!t]
\centering
\includegraphics[width=\linewidth]{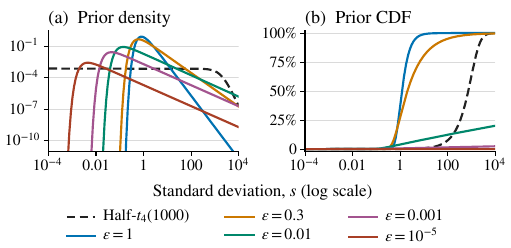}
\caption{Prior distributions used in the scale comparison in Section~\ref{sec:merge-ig}. Panels (a) and (b) show the prior density and cumulative probability of the standard deviation $s$, respectively, with $s$ on a logarithmic horizontal scale. As $\epsilon$ decreases, the mode induced by the inverse-gamma prior on $s^2$ moves toward zero.}
\label{fig:draft-priors}
\end{figure}

\begin{figure}[!b]
\centering
\includegraphics[width=\linewidth]{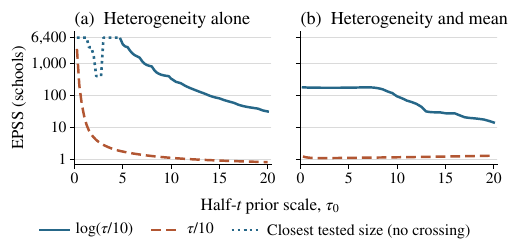}
\caption{Pre-data EPSS for Eight Schools using our adaptation of the hierarchical approach of \citet{morita2012} (Case~2). For each half-$t_4$ prior scale $\tau_0$, we compare $\log(\tau/10)$ and $\tau/10$ for heterogeneity alone (a) and jointly with $\mu/10$ (b). For each parameterization, the $\varepsilon$-information prior preserves the prior means of the parameters of interest and inflates their variances by a factor of $10^4$. EPSS is determined by matching the determinant of the target prior precision matrix to the expected determinant of the posterior precision matrix under the $\varepsilon$-information prior. The vertical axis is logarithmic. The dotted segment in (a) indicates the closest tested sample sizes where no crossing occurs within the search grid of up to 6,400 schools.}
\label{fig:schools-curvature}
\end{figure}

\begin{figure*}[!t]
\centering
\includegraphics[width=.91\linewidth]{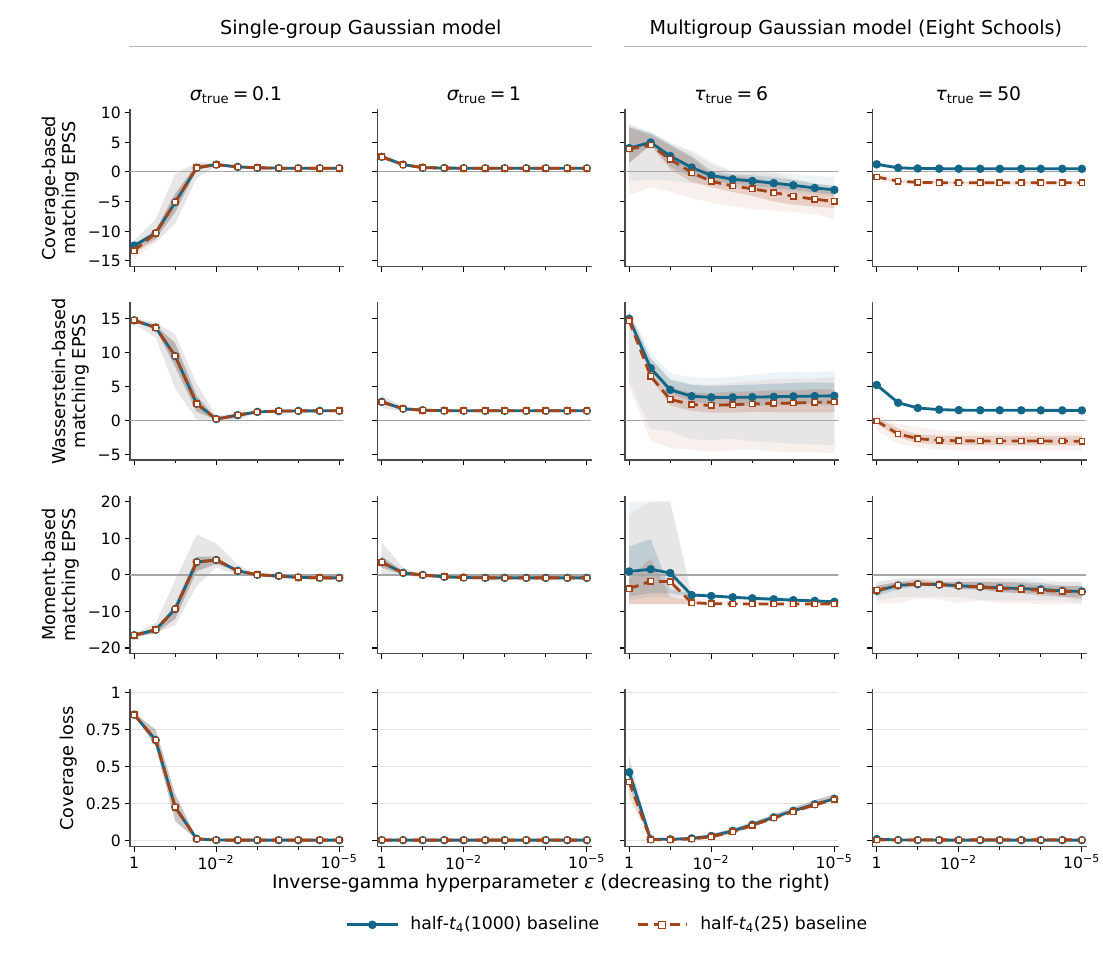}
\caption{Sensitivity of the inverse-gamma prior comparison to the baseline scale. Solid and dashed lines show means over 50 datasets for half-$t_4$ baselines with scales 1000 and 25, respectively. The top three rows show signed EPSS. Dark and light bands give the interquartile and central 95\% empirical ranges across datasets. The bottom row shows the minimum coverage loss with its interquartile range. The inverse-gamma hyperparameter $\epsilon$ decreases from left to right.}
\label{fig:ig-baseline-sensitivity}
\end{figure*}

\newpage
\subsection*{B.3 Sensitivity to the baseline prior}
How much does the choice of baseline affect the comparison in Section~\ref{sec:merge-ig}? Figure~\ref{fig:ig-baseline-sensitivity} compares two half-$t_4$ baselines for the standard deviation. In the single-group Gaussian model, the curves for the two baselines nearly coincide. In Eight Schools, changing the baseline can reverse the sign of EPSS. For example, at $\tau_{\rm true}=50$ and $\epsilon=10^{-5}$, reducing the baseline scale from 1000 to 25 changes the mean coverage-based EPSS from $+0.51$ to $-1.85$ schools and the mean Wasserstein-based EPSS from $+1.50$ to $-3.02$ schools. At this level of heterogeneity, EPSS estimates still level off as $\epsilon$ decreases, but the plateau values depend on the baseline.

Despite these differences in magnitude and sign, cov\-er\-age-based EPSS exhibits similar overall trends and patterns of between-dataset variability under both baselines. The minimum coverage loss is particularly insensitive to the choice of baseline. Under both baselines, the coverage match deteriorates as $\epsilon$ decreases in the low-heterogeneity setting, supporting the same qualitative conclusion as in Section~\ref{sec:merge-ig}.

\bibliographystyle{spr-ims-nameyear}
\bibliography{references}

\begin{thebibliography}{39}

\bibitem[\protect\citeauthoryear{Arjovsky, Chintala and
  Bottou}{2017}]{arjovsky2017wasserstein}
\begin{bchapter}
\bauthor{\bsnm{Arjovsky}, \binits{M.}},
\bauthor{\bsnm{Chintala}, \binits{S.}} and
\bauthor{\bsnm{Bottou}, \binits{L.}}
(\byear{2017}).
\bctitle{{Wasserstein} Generative Adversarial Networks}.
In \bbtitle{Proceedings of the 34th International Conference on Machine
  Learning}.
\bsertitle{Proceedings of Machine Learning Research}
\bseriesno{70}
\bfpage{214}--\blpage{223}.
\bpublisher{PMLR}.
\url{https://proceedings.mlr.press/v70/arjovsky17a.html}
\end{bchapter}
\endbibitem

\bibitem[\protect\citeauthoryear{Bayarri and
  Castellanos}{2007}]{bayarri2007rejoinder}
\begin{barticle}
\bauthor{\bsnm{Bayarri}, \binits{M. J.}} and
\bauthor{\bsnm{Castellanos}, \binits{M. E.}}
(\byear{2007}).
\batitle{Rejoinder: {Bayesian} Checking of the Second Levels of Hierarchical
  Models}.
\bjtitle{Statistical Science}
\bvolume{22}
\bfpage{363}--\blpage{367}.
\bdoi{10.1214/07-STS235REJ}
\end{barticle}
\endbibitem

\bibitem[\protect\citeauthoryear{Berger}{1990}]{berger1990robust}
\begin{barticle}
\bauthor{\bsnm{Berger}, \binits{J. O.}}
(\byear{1990}).
\batitle{Robust {Bayesian} Analysis: Sensitivity to the Prior}.
\bjtitle{Journal of Statistical Planning and Inference}
\bvolume{25}
\bfpage{303}--\blpage{328}.
\bdoi{10.1016/0378-3758(90)90079-a}
\end{barticle}
\endbibitem

\bibitem[\protect\citeauthoryear{Bernardo}{1979}]{bernardo1979reference}
\begin{barticle}
\bauthor{\bsnm{Bernardo}, \binits{J. M.}}
(\byear{1979}).
\batitle{Reference Posterior Distributions for {Bayesian} Inference}.
\bjtitle{Journal of the Royal Statistical Society: Series B (Methodological)}
\bvolume{41}
\bfpage{113}--\blpage{128}.
\bdoi{10.1111/j.2517-6161.1979.tb01066.x}
\end{barticle}
\endbibitem

\bibitem[\protect\citeauthoryear{Betancourt and
  Girolami}{2015}]{betancourt2013hierarchical}
\begin{bchapter}
\bauthor{\bsnm{Betancourt}, \binits{M.}} and
\bauthor{\bsnm{Girolami}, \binits{M.}}
(\byear{2015}).
\bctitle{{Hamiltonian Monte Carlo} for Hierarchical Models}.
In \bbtitle{Current Trends in {Bayesian} Methodology with Applications}
(\beditor{\binits{S. K.} \bsnm{Upadhyay}},
\beditor{\binits{U.} \bsnm{Singh}},
\beditor{\binits{D. K.} \bsnm{Dey}} and
\beditor{\binits{A.} \bsnm{Loganathan}}, eds.)
\bfpage{119}--\blpage{142}.
\bpublisher{Chapman and Hall/CRC}.
\bdoi{10.1201/b18502-11}
\end{bchapter}
\endbibitem

\bibitem[\protect\citeauthoryear{Clarke}{1996}]{clarke1996implications}
\begin{barticle}
\bauthor{\bsnm{Clarke}, \binits{B.}}
(\byear{1996}).
\batitle{Implications of Reference Priors for Prior Information and for Sample
  Size}.
\bjtitle{Journal of the American Statistical Association}
\bvolume{91}
\bfpage{173}--\blpage{184}.
\bdoi{10.1080/01621459.1996.10476674}
\end{barticle}
\endbibitem

\bibitem[\protect\citeauthoryear{Clarke and Barron}{1994}]{clarke1994jeffreys}
\begin{barticle}
\bauthor{\bsnm{Clarke}, \binits{B. S.}} and
\bauthor{\bsnm{Barron}, \binits{A. R.}}
(\byear{1994}).
\batitle{{Jeffreys'} prior is asymptotically least favorable under entropy
  risk}.
\bjtitle{Journal of Statistical Planning and Inference}
\bvolume{41}
\bfpage{37}--\blpage{60}.
\bdoi{10.1016/0378-3758(94)90153-8}
\end{barticle}
\endbibitem

\bibitem[\protect\citeauthoryear{Consonni et~al.}{2018}]{consonni2018objective}
\begin{barticle}
\bauthor{\bsnm{Consonni}, \binits{G.}},
\bauthor{\bsnm{Fouskakis}, \binits{D.}},
\bauthor{\bsnm{Liseo}, \binits{B.}} and
\bauthor{\bsnm{Ntzoufras}, \binits{I.}}
(\byear{2018}).
\batitle{Prior Distributions for Objective {Bayesian} Analysis}.
\bjtitle{Bayesian Analysis}
\bvolume{13}
\bfpage{627}--\blpage{679}.
\bdoi{10.1214/18-ba1103}
\end{barticle}
\endbibitem

\bibitem[\protect\citeauthoryear{Das et~al.}{2026}]{das2026calibration}
\begin{botherref}
\oauthor{\bsnm{Das}, \binits{S.}},
\oauthor{\bsnm{Chen}, \binits{Y.}},
\oauthor{\bparticle{van} \bsnm{Dyk}, \binits{D. A.}},
\oauthor{\bsnm{Marshall}, \binits{H. L.}},
\oauthor{\bsnm{Kashyap}, \binits{V. L.}} and
\oauthor{\bsnm{Smith}, \binits{M.}}
(\byear{2026}).
Extended {Bayesian} Estimation for In-flight Calibration of Space-based
  Instruments.
arXiv preprint arXiv:2611.18241.
\url{https://arxiv.org/abs/2611.18241}
\end{botherref}
\endbibitem

\bibitem[\protect\citeauthoryear{Evans and Jang}{2010}]{evans2010invariant}
\begin{barticle}
\bauthor{\bsnm{Evans}, \binits{M.}} and
\bauthor{\bsnm{Jang}, \binits{G. H.}}
(\byear{2010}).
\batitle{Invariant {P}-values for Model Checking}.
\bjtitle{The Annals of Statistics}
\bvolume{38}
\bfpage{512}--\blpage{525}.
\bdoi{10.1214/09-aos727}
\end{barticle}
\endbibitem

\bibitem[\protect\citeauthoryear{Evans and Moshonov}{2006}]{evans2006}
\begin{barticle}
\bauthor{\bsnm{Evans}, \binits{M.}} and
\bauthor{\bsnm{Moshonov}, \binits{H.}}
(\byear{2006}).
\batitle{Checking for Prior-Data Conflict}.
\bjtitle{Bayesian Analysis}
\bvolume{1}
\bfpage{893}--\blpage{914}.
\bdoi{10.1214/06-ba129}
\end{barticle}
\endbibitem

\bibitem[\protect\citeauthoryear{Garthwaite, Kadane and
  O'Hagan}{2005}]{garthwaite2005eliciting}
\begin{barticle}
\bauthor{\bsnm{Garthwaite}, \binits{P. H.}},
\bauthor{\bsnm{Kadane}, \binits{J. B.}} and
\bauthor{\bsnm{O'Hagan}, \binits{A.}}
(\byear{2005}).
\batitle{Statistical Methods for Eliciting Probability Distributions}.
\bjtitle{Journal of the American Statistical Association}
\bvolume{100}
\bfpage{680}--\blpage{701}.
\bdoi{10.1198/016214505000000105}
\end{barticle}
\endbibitem

\bibitem[\protect\citeauthoryear{Gelman}{2006}]{gelman2006prior}
\begin{barticle}
\bauthor{\bsnm{Gelman}, \binits{A.}}
(\byear{2006}).
\batitle{Prior Distributions for Variance Parameters in Hierarchical Models
  (Comment on Article by Browne and Draper)}.
\bjtitle{Bayesian Analysis}
\bvolume{1}
\bfpage{515}--\blpage{534}.
\bdoi{10.1214/06-ba117a}
\end{barticle}
\endbibitem

\bibitem[\protect\citeauthoryear{Gelman, Simpson and
  Betancourt}{2017}]{gelman2017prior}
\begin{barticle}
\bauthor{\bsnm{Gelman}, \binits{A.}},
\bauthor{\bsnm{Simpson}, \binits{D.}} and
\bauthor{\bsnm{Betancourt}, \binits{M.}}
(\byear{2017}).
\batitle{The Prior Can Often Only Be Understood in the Context of the
  Likelihood}.
\bjtitle{Entropy}
\bvolume{19}
\bfpage{555}.
\bdoi{10.3390/e19100555}
\end{barticle}
\endbibitem

\bibitem[\protect\citeauthoryear{Ghaderinezhad and
  Ley}{2019}]{ghaderinezhad2019stein}
\begin{barticle}
\bauthor{\bsnm{Ghaderinezhad}, \binits{F.}} and
\bauthor{\bsnm{Ley}, \binits{C.}}
(\byear{2019}).
\batitle{Quantification of the Impact of Priors in {Bayesian} Statistics via
  {Stein's} Method}.
\bjtitle{Statistics \& Probability Letters}
\bvolume{146}
\bfpage{206}--\blpage{212}.
\bdoi{10.1016/j.spl.2018.11.012}
\end{barticle}
\endbibitem

\bibitem[\protect\citeauthoryear{Ghaderinezhad, Ley and
  Serrien}{2022}]{ghaderinezhad2022}
\begin{barticle}
\bauthor{\bsnm{Ghaderinezhad}, \binits{F.}},
\bauthor{\bsnm{Ley}, \binits{C.}} and
\bauthor{\bsnm{Serrien}, \binits{B.}}
(\byear{2022}).
\batitle{The {Wasserstein Impact Measure (WIM)}: A Practical Tool for
  Quantifying Prior Impact in {Bayesian} Statistics}.
\bjtitle{Computational Statistics \& Data Analysis}
\bvolume{174}
\bfpage{107352}.
\bdoi{10.1016/j.csda.2021.107352}
\end{barticle}
\endbibitem

\bibitem[\protect\citeauthoryear{Goel}{1983}]{goel1983information}
\begin{barticle}
\bauthor{\bsnm{Goel}, \binits{P. K.}}
(\byear{1983}).
\batitle{Information Measures and {Bayesian} Hierarchical Models}.
\bjtitle{Journal of the American Statistical Association}
\bvolume{78}
\bfpage{408}--\blpage{410}.
\bdoi{10.1080/01621459.1983.10477985}
\end{barticle}
\endbibitem

\bibitem[\protect\citeauthoryear{Hoff}{2009}]{hoff2009}
\begin{bbook}
\bauthor{\bsnm{Hoff}, \binits{P. D.}}
(\byear{2009}).
\bbtitle{A First Course in {Bayesian} Statistical Methods}.
\bpublisher{Springer}.
\bdoi{10.1007/978-0-387-92407-6}
\end{bbook}
\endbibitem

\bibitem[\protect\citeauthoryear{Jones, Trangucci and Chen}{2022}]{jones2022}
\begin{barticle}
\bauthor{\bsnm{Jones}, \binits{D. E.}},
\bauthor{\bsnm{Trangucci}, \binits{R. N.}} and
\bauthor{\bsnm{Chen}, \binits{Y.}}
(\byear{2022}).
\batitle{Quantifying Observed Prior Impact}.
\bjtitle{Bayesian Analysis}
\bvolume{17}
\bfpage{737}--\blpage{764}.
\bdoi{10.1214/21-ba1271}
\end{barticle}
\endbibitem

\bibitem[\protect\citeauthoryear{Kallioinen
  et~al.}{2024}]{kallioinen2024sensitivity}
\begin{barticle}
\bauthor{\bsnm{Kallioinen}, \binits{N.}},
\bauthor{\bsnm{Paananen}, \binits{T.}},
\bauthor{\bsnm{B{\"u}rkner}, \binits{P. C.}} and
\bauthor{\bsnm{Vehtari}, \binits{A.}}
(\byear{2024}).
\batitle{Detecting and Diagnosing Prior and Likelihood Sensitivity with
  Power-Scaling}.
\bjtitle{Statistics and Computing}
\bvolume{34}
\bfpage{57}.
\bdoi{10.1007/s11222-023-10366-5}
\end{barticle}
\endbibitem

\bibitem[\protect\citeauthoryear{Kass and Wasserman}{1996}]{kass1996selection}
\begin{barticle}
\bauthor{\bsnm{Kass}, \binits{R. E.}} and
\bauthor{\bsnm{Wasserman}, \binits{L.}}
(\byear{1996}).
\batitle{The Selection of Prior Distributions by Formal Rules}.
\bjtitle{Journal of the American Statistical Association}
\bvolume{91}
\bfpage{1343}--\blpage{1370}.
\bdoi{10.1080/01621459.1996.10477003}
\end{barticle}
\endbibitem

\bibitem[\protect\citeauthoryear{Kerman}{2011}]{kerman2011neutral}
\begin{barticle}
\bauthor{\bsnm{Kerman}, \binits{J.}}
(\byear{2011}).
\batitle{Neutral Noninformative and Informative Conjugate Beta and Gamma Prior
  Distributions}.
\bjtitle{Electronic Journal of Statistics}
\bvolume{5}
\bfpage{1450}--\blpage{1470}.
\bdoi{10.1214/11-ejs648}
\end{barticle}
\endbibitem

\bibitem[\protect\citeauthoryear{Kurtek and
  Bharath}{2015}]{kurtek2015sensitivity}
\begin{barticle}
\bauthor{\bsnm{Kurtek}, \binits{S.}} and
\bauthor{\bsnm{Bharath}, \binits{K.}}
(\byear{2015}).
\batitle{{Bayesian} Sensitivity Analysis with the {Fisher--Rao} Metric}.
\bjtitle{Biometrika}
\bvolume{102}
\bfpage{601}--\blpage{616}.
\bdoi{10.1093/biomet/asv026}
\end{barticle}
\endbibitem

\bibitem[\protect\citeauthoryear{Ley, Reinert and
  Swan}{2017}]{ley2017distances}
\begin{barticle}
\bauthor{\bsnm{Ley}, \binits{C.}},
\bauthor{\bsnm{Reinert}, \binits{G.}} and
\bauthor{\bsnm{Swan}, \binits{Y.}}
(\byear{2017}).
\batitle{Distances between Nested Densities and a Measure of the Impact of the
  Prior in {Bayesian} Statistics}.
\bjtitle{The Annals of Applied Probability}
\bvolume{27}
\bfpage{216}--\blpage{241}.
\bdoi{10.1214/16-aap1202}
\end{barticle}
\endbibitem

\bibitem[\protect\citeauthoryear{Lin, Pittman and
  Clarke}{2007}]{lin2007information}
\begin{barticle}
\bauthor{\bsnm{Lin}, \binits{X.}},
\bauthor{\bsnm{Pittman}, \binits{J.}} and
\bauthor{\bsnm{Clarke}, \binits{B.}}
(\byear{2007}).
\batitle{Information Conversion, Effective Samples, and Parameter Size}.
\bjtitle{IEEE Transactions on Information Theory}
\bvolume{53}
\bfpage{4438}--\blpage{4456}.
\bdoi{10.1109/tit.2007.909168}
\end{barticle}
\endbibitem

\bibitem[\protect\citeauthoryear{Morita, Thall and
  M{\"u}ller}{2008}]{morita2008determining}
\begin{barticle}
\bauthor{\bsnm{Morita}, \binits{S.}},
\bauthor{\bsnm{Thall}, \binits{P. F.}} and
\bauthor{\bsnm{M{\"u}ller}, \binits{P.}}
(\byear{2008}).
\batitle{Determining the Effective Sample Size of a Parametric Prior}.
\bjtitle{Biometrics}
\bvolume{64}
\bfpage{595}--\blpage{602}.
\bdoi{10.1111/j.1541-0420.2007.00888.x}
\end{barticle}
\endbibitem

\bibitem[\protect\citeauthoryear{Morita, Thall and
  M{\"u}ller}{2010}]{morita2010}
\begin{barticle}
\bauthor{\bsnm{Morita}, \binits{S.}},
\bauthor{\bsnm{Thall}, \binits{P. F.}} and
\bauthor{\bsnm{M{\"u}ller}, \binits{P.}}
(\byear{2010}).
\batitle{Evaluating the Impact of Prior Assumptions in {Bayesian}
  Biostatistics}.
\bjtitle{Statistics in Biosciences}
\bvolume{2}
\bfpage{1}--\blpage{17}.
\bdoi{10.1007/s12561-010-9018-x}
\end{barticle}
\endbibitem

\bibitem[\protect\citeauthoryear{Morita, Thall and
  M{\"u}ller}{2012}]{morita2012}
\begin{barticle}
\bauthor{\bsnm{Morita}, \binits{S.}},
\bauthor{\bsnm{Thall}, \binits{P. F.}} and
\bauthor{\bsnm{M{\"u}ller}, \binits{P.}}
(\byear{2012}).
\batitle{Prior Effective Sample Size in Conditionally Independent Hierarchical
  Models}.
\bjtitle{Bayesian Analysis}
\bvolume{7}
\bfpage{591}--\blpage{614}.
\bdoi{10.1214/12-ba720}
\end{barticle}
\endbibitem

\bibitem[\protect\citeauthoryear{M{\"u}ller}{2012}]{muller2012prior}
\begin{barticle}
\bauthor{\bsnm{M{\"u}ller}, \binits{U. K.}}
(\byear{2012}).
\batitle{Measuring Prior Sensitivity and Prior Informativeness in Large
  {Bayesian} Models}.
\bjtitle{Journal of Monetary Economics}
\bvolume{59}
\bfpage{581}--\blpage{597}.
\bdoi{10.1016/j.jmoneco.2012.09.003}
\end{barticle}
\endbibitem

\bibitem[\protect\citeauthoryear{Neuenschwander
  et~al.}{2020}]{neuenschwander2020predictively}
\begin{barticle}
\bauthor{\bsnm{Neuenschwander}, \binits{B.}},
\bauthor{\bsnm{Weber}, \binits{S.}},
\bauthor{\bsnm{Schmidli}, \binits{H.}} and
\bauthor{\bsnm{O'Hagan}, \binits{A.}}
(\byear{2020}).
\batitle{Predictively Consistent Prior Effective Sample Sizes}.
\bjtitle{Biometrics}
\bvolume{76}
\bfpage{578}--\blpage{587}.
\bdoi{10.1111/biom.13252}
\end{barticle}
\endbibitem

\bibitem[\protect\citeauthoryear{Nott et~al.}{2020}]{nott2020conflict}
\begin{barticle}
\bauthor{\bsnm{Nott}, \binits{D. J.}},
\bauthor{\bsnm{Wang}, \binits{X.}},
\bauthor{\bsnm{Evans}, \binits{M.}} and
\bauthor{\bsnm{Englert}, \binits{B. G.}}
(\byear{2020}).
\batitle{Checking for Prior-Data Conflict Using Prior-to-Posterior
  Divergences}.
\bjtitle{Statistical Science}
\bvolume{35}
\bfpage{234}--\blpage{253}.
\bdoi{10.1214/19-sts731}
\end{barticle}
\endbibitem

\bibitem[\protect\citeauthoryear{Nott et~al.}{2021}]{nott2021expansions}
\begin{barticle}
\bauthor{\bsnm{Nott}, \binits{D. J.}},
\bauthor{\bsnm{Seah}, \binits{M.}},
\bauthor{\bsnm{Al-Labadi}, \binits{L.}},
\bauthor{\bsnm{Evans}, \binits{M.}},
\bauthor{\bsnm{Ng}, \binits{H. K.}} and
\bauthor{\bsnm{Englert}, \binits{B. G.}}
(\byear{2021}).
\batitle{Using Prior Expansions for Prior-Data Conflict Checking}.
\bjtitle{Bayesian Analysis}
\bvolume{16}
\bfpage{203}--\blpage{231}.
\bdoi{10.1214/20-ba1204}
\end{barticle}
\endbibitem

\bibitem[\protect\citeauthoryear{Peyr{\'e} and
  Cuturi}{2019}]{peyre2019computational}
\begin{barticle}
\bauthor{\bsnm{Peyr{\'e}}, \binits{G.}} and
\bauthor{\bsnm{Cuturi}, \binits{M.}}
(\byear{2019}).
\batitle{Computational Optimal Transport: With Applications to Data Science}.
\bjtitle{Foundations and Trends in Machine Learning}
\bvolume{11}
\bfpage{355}--\blpage{607}.
\bdoi{10.1561/2200000073}
\end{barticle}
\endbibitem

\bibitem[\protect\citeauthoryear{Reimherr, Meng and
  Nicolae}{2021}]{reimherr2021prior}
\begin{barticle}
\bauthor{\bsnm{Reimherr}, \binits{M.}},
\bauthor{\bsnm{Meng}, \binits{X. L.}} and
\bauthor{\bsnm{Nicolae}, \binits{D. L.}}
(\byear{2021}).
\batitle{Prior Sample Size Extensions for Assessing Prior Impact and
  Prior-Likelihood Discordance}.
\bjtitle{Journal of the Royal Statistical Society: Series B (Statistical
  Methodology)}
\bvolume{83}
\bfpage{413}--\blpage{437}.
\bdoi{10.1111/rssb.12414}
\end{barticle}
\endbibitem

\bibitem[\protect\citeauthoryear{Roos et~al.}{2015}]{roos2015sensitivity}
\begin{barticle}
\bauthor{\bsnm{Roos}, \binits{M.}},
\bauthor{\bsnm{Martins}, \binits{T. G.}},
\bauthor{\bsnm{Held}, \binits{L.}} and
\bauthor{\bsnm{Rue}, \binits{H.}}
(\byear{2015}).
\batitle{Sensitivity Analysis for {Bayesian} Hierarchical Models}.
\bjtitle{Bayesian Analysis}
\bvolume{10}
\bfpage{321}--\blpage{349}.
\bdoi{10.1214/14-ba909}
\end{barticle}
\endbibitem

\bibitem[\protect\citeauthoryear{Rubin}{1981}]{rubin1981schools}
\begin{barticle}
\bauthor{\bsnm{Rubin}, \binits{D. B.}}
(\byear{1981}).
\batitle{Estimation in parallel randomized experiments}.
\bjtitle{Journal of Educational Statistics}
\bvolume{6}
\bfpage{377}--\blpage{401}.
\bdoi{10.3102/10769986006004377}
\end{barticle}
\endbibitem

\bibitem[\protect\citeauthoryear{Weiss}{1996}]{weiss1996sensitivity}
\begin{barticle}
\bauthor{\bsnm{Weiss}, \binits{R.}}
(\byear{1996}).
\batitle{An Approach to {Bayesian} Sensitivity Analysis}.
\bjtitle{Journal of the Royal Statistical Society: Series B (Methodological)}
\bvolume{58}
\bfpage{739}--\blpage{750}.
\bdoi{10.1111/j.2517-6161.1996.tb02112.x}
\end{barticle}
\endbibitem

\bibitem[\protect\citeauthoryear{Wiesenfarth and
  Calderazzo}{2020}]{wiesenfarth2020quantification}
\begin{barticle}
\bauthor{\bsnm{Wiesenfarth}, \binits{M.}} and
\bauthor{\bsnm{Calderazzo}, \binits{S.}}
(\byear{2020}).
\batitle{Quantification of Prior Impact in Terms of Effective Current Sample
  Size}.
\bjtitle{Biometrics}
\bvolume{76}
\bfpage{326}--\blpage{336}.
\bdoi{10.1111/biom.13124}
\end{barticle}
\endbibitem

\bibitem[\protect\citeauthoryear{Xie and Carlin}{2006}]{xie2006learning}
\begin{barticle}
\bauthor{\bsnm{Xie}, \binits{Y.}} and
\bauthor{\bsnm{Carlin}, \binits{B. P.}}
(\byear{2006}).
\batitle{Measures of {Bayesian} Learning and Identifiability in Hierarchical
  Models}.
\bjtitle{Journal of Statistical Planning and Inference}
\bvolume{136}
\bfpage{3458}--\blpage{3477}.
\bdoi{10.1016/j.jspi.2005.04.003}
\end{barticle}
\endbibitem

\end{thebibliography}

\end{document}